\documentclass[aps,prl,twocolumn,superscriptaddress,nofootinbib]{revtex4-2}
\newcommand{\ArxivVersion}{}
\usepackage{xcolor}
\usepackage{amsmath,amssymb,amsthm,mathtools}
\usepackage{enumitem}
\usepackage{booktabs}
\usepackage{tikz}
\usetikzlibrary{positioning,arrows.meta,fit,backgrounds}
\ifdefined\ArxivVersion\else
  \usepackage{xr-hyper}
\fi
\usepackage[hidelinks]{hyperref}

\newtheorem*{maintheorem}{Main theorem}

\newcommand{\R}{\mathbb{R}}
\newcommand{\C}{\mathbb{C}}
\newcommand{\M}{\mathfrak{M}}
\newcommand{\Ad}{\mathrm{Ad}}
\newcommand{\Aut}{\mathrm{Aut}}
\newcommand{\tr}{\operatorname{tr}}
\newcommand{\Dom}{\mathcal{D}}
\newcommand{\CPTP}{\mathrm{CPTP}}
\newcommand{\Herm}{\mathrm{Herm}}
\newcommand{\inter}[1]{#1^{\circ}}
\newcommand{\para}[1]{\textit{#1.}---}
\ifdefined\ArxivVersion
  \newcommand{\SMref}[1]{\ref{#1}}
\else
  \newcommand{\SMref}[1]{\ref{SM-#1}}
\fi
\newcommand{\SM}[1]{SM~\SMref{#1}}

\newtheoremstyle{plainup}{0.8em}{0.8em}{\normalfont}{}{\bfseries}{.}{0.6em}{}
\theoremstyle{plainup}
\newtheorem{definition}{Definition}[section]
\newtheorem{postulate}{Postulate}
\newtheorem*{framework}{Framework}
\newtheorem{lemma}[definition]{Lemma}
\newtheorem{proposition}[definition]{Proposition}
\newtheorem{theorem}[definition]{Theorem}
\newtheorem{corollary}[definition]{Corollary}
\newtheorem{fact}[definition]{Fact}
\newtheorem{remark}[definition]{Remark}
\theoremstyle{plain}

\newcommand{\Hq}{\mathbb{H}}
\newcommand{\Oc}{\mathbb{O}}
\newcommand{\K}{\mathbb{K}}
\newcommand{\cone}{\operatorname{cone}}

\newcommand{\supp}{\operatorname{supp}}
\newcommand{\id}{\mathrm{id}}
\newcommand{\cA}{\mathcal{A}}
\newcommand{\cB}{\mathcal{B}}

\begin{document}
\title{Bayesian retrodiction singles out quantum theory}

\author{Koki Ono}
\affiliation{Department of Basic Science, The University of Tokyo, 3-8-1 Komaba, Meguro-ku, Tokyo 153-8902, Japan}
\author{Shun Umekawa}
\affiliation{Department of Physics, The University of Tokyo, 5-1-5 Kashiwanoha, Kashiwa, Chiba 277-8574, Japan}

\begin{abstract}
Deriving the formalism of quantum theory from physically meaningful principles is a central problem in quantum foundations. We take as such a principle retrodiction, the inference of causes from observed outcomes, given by the Bayes rule in classical theory and by the Petz map in quantum theory. Surace et al.\ recently showed that, within quantum theory, the Petz map is the only retrodiction rule satisfying natural conditions such as recovery of the prior and compatibility with composition. We ask the reverse question: in which theories is such retrodiction possible? Among finite-dimensional operational probabilistic theories with classical systems and local tomography, the answer is exactly quantum theory with superselection rules. Retrodiction forces the state spaces to be highly symmetric, and, once local tomography has selected complex quantum systems, it also determines which processes exist: all completely positive trace-preserving maps. Quantum theory and retrodiction thus determine each other: given quantum theory, retrodiction is the Petz map; given retrodiction, the theory is quantum. Physical reverse processes, such as those underlying recovery maps and fluctuation theorems, can therefore be assigned consistently to all processes only in quantum theory.
\end{abstract}

\maketitle

\para{Introduction}
Why does quantum theory have the form it has? Quantum theory describes nature with unparalleled accuracy, from the properties of atoms and matter to quantum information technologies. Yet why its mathematical formalism---complex Hilbert spaces, density matrices, completely positive maps---must take this form is still not well understood. This is in contrast to special relativity, whose mathematical structure follows from two physical principles, the principle of relativity and the constancy of the speed of light. If the formalism of quantum theory could likewise be derived from physically meaningful principles, our understanding of quantum theory would advance considerably.

Finding principles that characterize quantum theory, however, is not easy, because many properties once thought to be peculiar to quantum theory are in fact not unique to it. Every nonclassical probabilistic theory has incompatible measurements \cite{Plavala2016,Kuramochi2020b} and forbids broadcasting unknown states \cite{Barnum2007,Kuramochi2020a}, and two nonclassical systems can always be composed so as to admit entanglement \cite{Aubrun2021,Aubrun2022}. One might hope that quantum correlations, like classical ones bounded by Bell inequalities, are characterized by a simple principle. Yet there are theories that respect causality, forbidding superluminal signaling, while allowing correlations stronger than quantum ones \cite{Popescu1994}. Imposing a single plausible principle is not enough to single out quantum theory.

In response to this difficulty, reconstructions of quantum theory from several operational axioms have made great progress over the past two decades \cite{Hardy2001,Dakic2011,Masanes2011,Chiribella2010,Chiribella2011,Barnum2013,Barnum2014a,Barnum2014b,Wilce2018,Wilce2019,Selby2021,vandeWetering2019,vandeWetering2019b,Niestegge2020,Westerbaan2022,Nakahira2020,Barnum2023,Nakahira2026,Arai2026}. Many recent reconstructions proceed in two steps. First, they show that the state space of each system is highly symmetric, namely self-dual and homogeneous; this symmetry alone leaves only quantum theory over the real numbers, complex numbers, or quaternions and a few exceptions \cite{Faraut1994}. Second, local tomography (the state of a composite system is determined by the statistics of measurements on its subsystems), an axiom shared by many reconstructions \cite{Hardy2001,Dakic2011,Masanes2011,Chiribella2010,Chiribella2011}, selects ordinary complex quantum theory \cite{Barnum2014a}. The choice of principles diverges in the first step. This symmetry has no clear operational meaning by itself, and each reconstruction has derived it from a principle of its own, such as steering \cite{Barnum2013}, conjugate systems \cite{Wilce2019}, sequential measurements \cite{vandeWetering2019}, absence of higher-order interference \cite{Barnum2014b}, transitivity on pure states \cite{Barnum2023}, or conditions on entropy \cite{Arai2026}. The operational or physical meaning of these principles, however, is not always clear, and the search for better axioms continues.

Moreover, in many previous works these two steps determine only states and measurements. Which processes are possible---in particular, whether every completely positive trace-preserving (CPTP) map, the general form of a quantum channel, is physically realizable---is not fixed by state spaces, measurements, and composite systems, since a theory may share these with quantum theory while allowing fewer operations. Determining all processes has required principles that postulate particular states or processes, most notably purification, which asserts that every state is the marginal of a pure state of a larger system, unique up to reversible transformations of the purifying system \cite{Chiribella2010,Chiribella2011,Nakahira2026}. Purification, however, concerns a hypothetical larger system rather than the data an experimenter records, and it excludes classical theory, whose mixed states have no purification. Yet a physical theory should contain classical systems: experimental outcomes are kept as classical records, and quantum systems are always handled together with classical records and control. Including classical systems requires modifications of purification \cite{Selby2021}. Can a single principle with a clear operational meaning, shared by quantum and classical theory, determine both the symmetry of the state space and the set of all processes?

In this Letter we seek such a principle in inference about processes. Probability theory is, at its origin, a theory of reasoning under uncertainty. At its core lies retrodiction, the inference of causes from observed outcomes, which in classical probability theory is given by the Bayes rule. Retrodiction by the Bayes rule is a stochastic map from observed outcomes to probabilities of causes, and can itself be carried out as a process. Unlike purification, it refers only to the systems and records at hand, not to a hypothetical larger system. Retrodiction traces a process backward using prior knowledge; it applies to irreversible processes and simply coincides with the inverse for reversible ones. In this sense, retrodiction extends reversibility, emphasized in reconstructions, to irreversible processes at the level of inference.

Inferring causes from recorded data is what experimental science does, so a physical theory used for such inference should provide a retrodiction rule playing the role of the Bayes rule \cite{Leifer2013}. For quantum theory the question is what this rule is. The most compelling answer is the Petz map \cite{Petz1986}, which reduces to the Bayes rule in the classical case. Whenever a process has been traced backward using prior knowledge, the Petz map has appeared, independently in different fields. In quantum statistics, a process preserves the Umegaki relative entropy of two states exactly when the Petz map recovers them; this characterizes sufficiency \cite{Petz1986,Jencova2006} and extends to approximate recoverability \cite{Fawzi2015,Junge2018}. In quantum error correction the Petz map is a near-optimal recovery \cite{Barnum2002}. In equilibrium statistical mechanics, quantum detailed balance in the Kubo--Martin--Schwinger sense means that a process coincides with its Petz map \cite{Alhambra2017}. In nonequilibrium thermodynamics, the reverse process of fluctuation theorems is retrodiction by the Petz map, and entropy production measures the discrepancy between a process and its retrodiction \cite{Kwon2019,Buscemi2021,Aw2021}. Variants of the Petz map also reconstruct bulk information in holography \cite{Penington2022} and establish the stability of, and distinguish, mixed-state quantum phases \cite{Sang2025,Hu2024}.

Moreover, the Petz map is not just an algebraic analogue of the Bayes rule. Deriving a quantum Bayes rule from the principle of minimal change of prior beliefs yields the Petz map in many cases \cite{Bai2025}, and applying it to the retrodiction of measurements gives entropic uncertainty relations tighter than previous ones \cite{Kuang2026}. Against this background, axioms for retrodiction were proposed \cite{Parzygnat2023}, and recently Surace, Li, and Buscemi showed that, within quantum theory, the Petz map is the only retrodiction rule satisfying natural conditions: recovery of the prior, involutivity, compatibility with sequential and parallel composition, and agreement with the inverse for reversible processes \cite{Surace2026}. Retrodiction in quantum theory is meaningful both information-theoretically and thermodynamically, and its form is uniquely determined.

Retrodiction is thus a useful and arguably indispensable tool, and it is desirable that a physical theory allows it. What we require is more than computing conditional probabilities from recorded data: the result of inference should be a process of the theory that can be built into subsequent experiments as a device. This is how the Petz map is used in quantum information and thermodynamics, as a recovery operation or as a reverse protocol. We therefore reverse the question of \cite{Surace2026} and ask which operational probabilistic theories admit retrodiction satisfying its conditions. The answer is that, among finite-dimensional theories that have classical systems and satisfy local tomography, the theories admitting such retrodiction are exactly quantum theory with superselection rules (Main theorem).

The key to the proof is that retrodicting measurements defines a linear correspondence between measurements and states, from which the symmetry of the state space follows without local tomography. Thus, of the two steps of reconstructions, retrodiction carries the first step, where the choice of principles has diverged, and local tomography carries the second. After local tomography selects complex quantum systems, using retrodiction again determines even the set of all processes (channels in quantum-information terminology, i.e., CPTP maps). For instance, a theory that shares all states, measurements, and composites with quantum theory but cannot realize even the single-qubit Hadamard gate admits no such retrodiction, even without involutivity. We also show that the rule is the Petz map, extending the result of \cite{Surace2026} to direct-sum systems.

This characterization has three features. First, the principle concerns inference and holds equally in classical probability theory. Indeed, between classical systems the conditions we impose on retrodiction force the rule to be the Bayes rule, which answers affirmatively Parzygnat's question of whether the Bayes rule is the unique retrodiction rule in classical probability theory \cite{Parzygnat2024}. Classical and quantum theory are understood in a unified way as theories admitting Bayesian retrodiction, and quantum theory emerges as the most general such theory satisfying local tomography. Second, quantum theory including classical systems and superselection rules is obtained directly, without assuming irreducibility of systems or the existence of a qubit. Third, not only states and measurements but also the structure of composite systems and the set of all processes (CPTP maps) are determined by a single principle.

This result is the counterpart of \cite{Surace2026}, and together they show that quantum theory and retrodiction determine each other. Given quantum theory, the retrodiction rule is the Petz map; given retrodiction, the theory is quantum theory. This offers an answer to why the Petz map has appeared again and again in such different contexts as quantum statistics, error correction, and thermodynamics. It is not a coincidence: retrodiction is a concept fundamental enough to characterize quantum theory. Conversely, in a locally tomographic theory other than quantum theory, physical reverse processes cannot be assigned consistently to all processes, so frameworks built on such reverse processes, such as detailed balance and fluctuation theorems, cannot take the same form there. The information-theoretic and thermodynamic richness of quantum theory is inseparable from the structure of quantum theory itself.

\para{Operational probabilistic theories}
Definitions and proofs are detailed in the Supplemental Material (SM) \cite{SM}. We work in the framework of operational probabilistic theories (OPTs) \cite{Chiribella2010,Chiribella2011}, in which processes, including preparations, act on systems and can be composed in sequence and in parallel. Probabilities enter through classical systems, which record one of finitely many values and whose states are probability distributions; a measurement on a system is a process into a classical system. Preparations that no experiment can distinguish are identified, and their equivalence classes are called states. We take the theory to be finite-dimensional, causal, and convex, with classical systems: the state space is finite-dimensional, discarding a system is unique, probabilistic mixtures are processes, records can be rewritten by deterministic maps, and the state of a composite of a classical system and another system is determined by the probability of each recorded value and the state left in the other system. This formulation, which includes classical systems as systems of the theory, follows \cite{Selby2021,Gogioso2018}; in the usual language of OPTs, it amounts to assuming that measurement outcomes can be recorded in classical systems. As a postulate, we impose local tomography:
\begin{enumerate}[label=(LT),nosep,leftmargin=2.6em]
  \item Local tomography \cite{Hardy2001,Barrett2007}: the state of a composite system is determined by the joint probabilities of measurement outcomes on its subsystems.
\end{enumerate}

Mathematically, the framework and postulates give the following structure. The unnormalized states of a system $A$ form a proper cone $C_A$ in a finite-dimensional real vector space $V_A$, and discarding the system gives the unit effect $u_A$. A process $T:A\to B$ defines a linear map with $T(C_A)\subset C_B$ and $u_B\circ T=u_A$. For a classical system $X$, $\delta_x$ denotes the distribution concentrated at $x$. The probability of each outcome $x$ of a measurement is given by a positive linear functional $e_x$ on states (an effect), and a measurement is the process $\rho\mapsto\sum_xe_x(\rho)\,\delta_x$. Local tomography means $V_{AB}=V_A\otimes V_B$.

\para{Postulate of retrodiction}
As the second postulate, we impose on the retrodiction rule the conditions that \cite{Surace2026} imposed in quantum theory, stated in the language of OPTs. Let $\Dom$ be the set of pairs of an interior state $\rho$, i.e., a state in the relative interior of the state space (a faithful state in quantum theory), and a process $T:A\to B$ such that $T\rho$ is also an interior state. As with the Bayes rule, retrodiction is given by processes of the theory: a retrodiction rule assigns to each $(\rho,T)\in\Dom$ a process $R_\rho(T):B\to A$ such that, with $\sigma:=T\rho$,
\begin{enumerate}[label=(R\arabic*),start=0,nosep,leftmargin=2.6em]
  \item Prior recovery: $R_\rho(T)\,\sigma=\rho$.
  \item Involution: $R_\sigma(R_\rho(T))=T$.
  \item Sequential composition: $R_\rho(T'T)=R_\rho(T)\,R_\sigma(T')$.
  \item Parallel composition: $R_{\rho\otimes\eta}(T\otimes T')=R_\rho(T)\otimes R_\eta(T')$.
  \item Reversible processes: if $U$ is reversible, $R_\rho(U)=U^{-1}$.
\end{enumerate}
Among the conditions, (R0), (R2), and (R3) express the consistency of inference with prior knowledge and with the composition of processes. (R4) expresses that for reversible processes retrodiction is simply the inverse process, and (R1) expresses the time-reversal symmetry of inference. These conditions are partly redundant: (R0) follows from (R1) and (R2) applied to state preparations, and it suffices to impose (R4) only for reversible processes preserving the prior (\SM{rem:axioms}).

\para{Quantum theory}
Quantum theory is the theory whose systems are finite-dimensional von Neumann algebras, i.e., algebras of block-diagonal matrices $\M=\bigoplus_kM_{n_k}(\C)$, and whose processes are CPTP maps; several blocks are allowed in order to include classical systems and superselection rules. This theory satisfies the framework and local tomography, and the Petz map
\begin{equation}
  R^{\rm P}_\rho(T)(a)=\rho^{1/2}\,T^\dagger\!\left(\sigma^{-1/2}a\,\sigma^{-1/2}\right)\rho^{1/2},\quad \sigma:=T(\rho)\label{eq:petz}
\end{equation}
satisfies (R0)--(R4) \cite{Parzygnat2023}, where $T^\dagger$ is the adjoint of $T$ with respect to the trace inner product.

\para{Main result}
Our main theorem states that the converse holds: theories admitting retrodiction are exactly quantum theories.
\begin{maintheorem}
Suppose that a finite-dimensional, causal, convex OPT with classical systems satisfies local tomography and has a retrodiction rule satisfying (R0)--(R4). Then the state space of each system $A$ can be identified with the self-adjoint part of a finite-dimensional von Neumann algebra $\M_A$ so that:
\begin{enumerate}[label=(\roman*),nosep,leftmargin=2em]
  \item states are the density matrices of $\M_A$, effects are exactly the maps $\tr(e\,\cdot)$ with $0\le e\le1$, and every positive operator-valued measure is a measurement;
  \item $\M_{AB}=\M_A\otimes\M_B$;
  \item the set of processes from $A$ to $B$ is $\CPTP(\M_A,\M_B)$;
  \item the retrodiction rule is the Petz map \eqref{eq:petz}.
\end{enumerate}
Conversely, every subtheory of quantum theory that contains all classical systems, is closed under tensor products, and allows all CPTP maps between its systems satisfies the framework, local tomography, and (R0)--(R4) with the Petz map as its rule.
\end{maintheorem}

The conclusions of the main theorem cover every element of the theory. (i) and (ii) determine the static structure of states, measurements, and composite systems, (iii) the set of all possible dynamics, and (iv) the rule of inference itself. Together with the converse, among theories satisfying the framework and local tomography, those admitting retrodiction satisfying (R0)--(R4) are exactly quantum theories with superselection rules, and their rule is the Petz map. Freedom remains in which systems exist, but not in which channels between them are allowed.

The roles of the postulates show up in what survives when each is dropped. Without local tomography, retrodiction still makes effects unrestricted and gives every system the state space of a direct sum of real, complex, and quaternionic quantum systems (SM Sec.~\SMref{sec:noLT}). Quantum theory, however, is not singled out: quantum theories restricted by a symmetry, such as real quantum theory \cite{Hardy2012}, a theory that also contains quaternionic systems \cite{Barnum2020}, fermionic quantum theory \cite{DAriano2014}, and quantum theories with a unitary symmetry \cite{Centeno2025}, violate local tomography but satisfy (R0)--(R4) with the Petz map, the only such rule there (SM Secs.~\SMref{ssec:noLTexamples} and~\SMref{ssec:symunique}). On the other hand, local tomography and (R0), (R2)--(R4) alone already derive quantum theory, i.e., items (i)--(iii); involutivity (R1) only fixes the retrodiction rule. Indeed, the rotated Petz maps \cite{Junge2018}, obtained by composing the Petz map with unitary dynamics before and after it, satisfy all the conditions except (R1) \cite{Parzygnat2023}, and if the rule depends continuously on the prior, it is one of them (\cite{Surace2026} for single-block systems and \SM{cor:rotated} in general).

\begin{figure}[t]
\centering
\begin{tikzpicture}[
  font=\sffamily\footnotesize,
  box/.style={draw, rounded corners=2pt, align=center, text width=43mm, inner sep=2.5pt, fill=white},
  note/.style={align=left, text width=22mm, font=\sffamily\scriptsize, text=black!60},
  ax/.style={font=\sffamily\scriptsize\bfseries, text=blue!55!black, align=left},
  stg/.style={font=\sffamily\scriptsize\bfseries, text=black!50},
  >={Stealth[length=1.7mm]}, node distance=6mm]
\node[box] (R) {Retrodiction rule};
\node[box, below=of R] (E) {Euclidean Jordan algebras};
\node[box, below=of E] (Q) {Quantum systems};
\node[box, below=of Q] (C) {All CPTP maps};
\node[box, below=of C] (P) {Petz map};
\draw[->] (R) -- node[ax, right=1mm]{R0, R2--R4} (E);
\draw[->] (E) -- node[ax, right=1mm]{local tomography} (Q);
\draw[->] (Q) -- node[ax, right=1mm]{R0, R2--R4 again} (C);
\draw[->] (C) -- node[ax, right=1mm]{involution R1} (P);
\node[note, right=2.5mm of Q.east, anchor=west] {without LT:\\real, complex,\\quaternionic};
\node[note, right=2.5mm of P.east, anchor=west] {without R1:\\rotated Petz maps};
\node[stg, left=2.5mm of E.west, anchor=east] {I};
\node[stg, left=2.5mm of Q.west, anchor=east] {II};
\node[stg, left=2.5mm of C.west, anchor=east] {III};
\node[stg, left=2.5mm of P.west, anchor=east] {IV};
\end{tikzpicture}
\caption{Structure of the derivation: what each stage determines (state spaces, systems and composites, processes, and the retrodiction rule) and the postulates it uses (blue). Gray notes show what occurs when local tomography (LT) or involution (R1) is dropped.}
\label{fig:flow}
\end{figure}
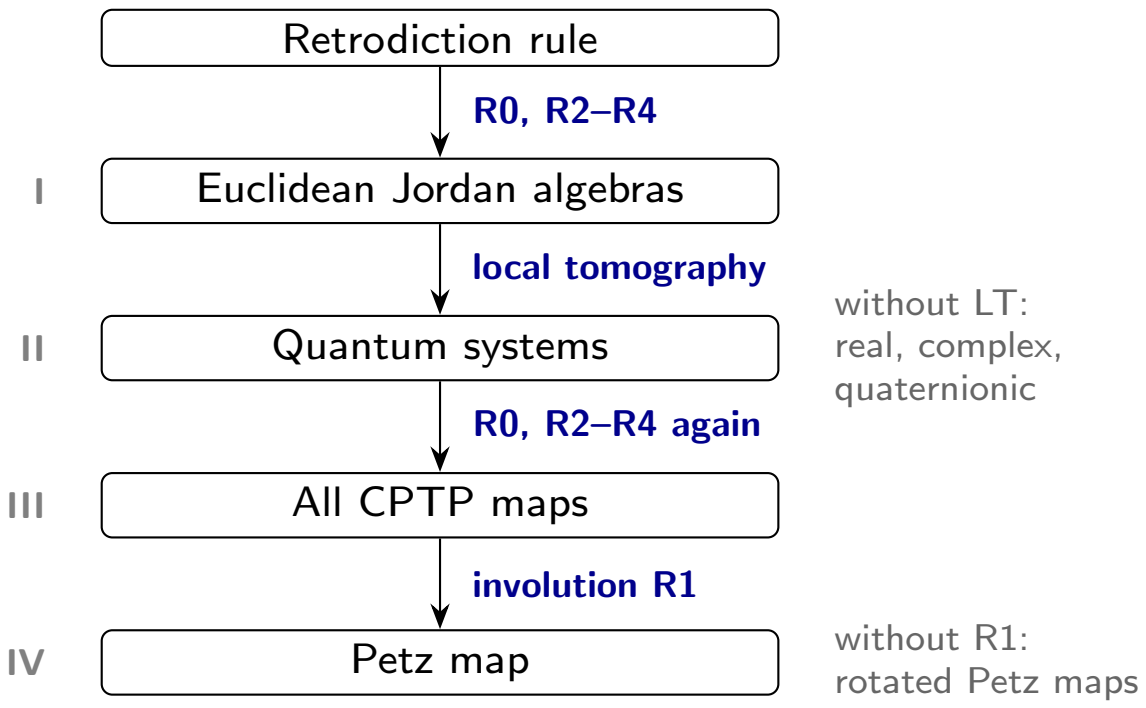

\para{Strategy of the proof}
The proof follows the strategy used in many recent reconstructions \cite{Barnum2013,Wilce2019,vandeWetering2019,Barnum2023,Arai2026}: first show that the state space of each system is a Euclidean Jordan algebra, then narrow it down to complex quantum systems by local tomography. The novelty of this work lies in where retrodiction enters this strategy, which we summarize in four steps (Fig.~\ref{fig:flow}).

First, we derive Jordan structure from a principle of inference. The starting point is that retrodicting a measurement turns measurement outcomes into states. Retrodicting an outcome with effect $e$ under the prior $\rho$ yields the unnormalized state $J_\rho(e)$, ``the part of $\rho$ corresponding to $e$'', which defines a linear isomorphism $J_\rho$ from effects to states. In quantum theory it is $J_\rho(e)=\rho^{1/2}e\rho^{1/2}$, and it underlies the feature of quantum theory that states and effects can be treated on the same footing. Physically, the most important point is the one-to-one correspondence between retrodictions of measurements and decompositions of states. The consistency of the retrodiction rule implies that every way of splitting $\rho$ into parts arises as the retrodiction of some measurement, and conversely the retrodiction of any measurement gives a splitting of $\rho$. Thus $J_\rho$ maps the effects onto the parts of $\rho$. Comparing different priors, the map $J_\sigma J_\rho^{-1}$ is an automorphism of the state cone sending $\rho$ to $\sigma$. Hence the state cone is homogeneous and, by the same correspondence, self-dual (End Matter), i.e., it has the high symmetry mentioned in the introduction; by the Koecher--Vinberg theorem it is the positive cone of a Euclidean Jordan algebra \cite{Faraut1994}.

Second, we prove the step of narrowing down by local tomography as a general theorem that does not use retrodiction (\SM{thm:composite}). The previous step deriving Jordan structure does not use local tomography, so the roles of retrodiction and local tomography are clearly separated. The theorem derives complex quantum systems with the standard composition from symmetric state cones, unrestricted effects, and local tomography alone. Previous works established this step separately, each under its own additional assumption, such as the existence of a qubit, irreducibility of systems, or a structure of products on composites. Our theorem assumes none of them and thus gives this step in a unified way, applicable directly to previous reconstructions that pass through Jordan algebras.

Third, we determine the set of all processes by retrodiction. As noted above, state spaces, measurements, composite systems, and classical systems alone do not determine all processes. The theory without the Hadamard gate mentioned in the introduction is an example (\SM{rem:QT0}). At this point every bipartite density matrix is available as a state, so the Choi state of any CPTP map can be prepared before the map is known to be a process, and measuring it with the input realizes the map by postselection. Retrodiction turns such postselected operations into deterministic processes, which makes every CPTP map a physically realizable process.

Finally, involutivity, the time-reversal symmetry of inference, fixes the rule to be the Petz map. We also prove this step as an independent theorem (\SM{thm:petz}). An outline of the proof is given in the End Matter.

\para{Discussion}
The significance of the main theorem is that the mathematical structure of quantum theory is determined by a single principle: inference about processes can be carried out consistently within the theory. Reconstructions have derived self-duality and homogeneity of the state space from various physical principles. In this work these properties are not assumed but derived from conditions on retrodiction that have a clear operational reading, because the retrodiction rule defines the map $J_\rho$ connecting effects and states, and its properties force the symmetry of the state space. Once local tomography has selected complex quantum systems and the structure of composite systems, the same principle also determines the set of all processes and the rule of inference. Many concepts of quantum information theory, such as sufficiency, recoverability, and fluctuation theorems, rest on retrodiction by the Petz map. The theorem suggests that an information theory based on such retrodiction can be developed in the same form, under local tomography, only in quantum theory.

Each assumption is either indispensable or mild. Of classical systems we require only that records can be rewritten and that the state of a composite with a classical system is determined by the probabilities of the records and the states left in the other system. Classical systems are used essentially in connecting the retrodiction rule with the state space through the retrodiction of measurements. Local tomography is indispensable for singling out quantum theory, while (R1) serves only to single out the Petz map.

Quantum theory with superselection rules has also been derived from other operational principles \cite{Nakahira2020}, diagrammatic postulates \cite{Selby2021}, postulates of effectus theory \cite{vandeWetering2019b,Westerbaan2022}, and conditions on the entropy of locally tomographic composites \cite{Arai2026}. Along the route through Jordan algebras, the narrowing down by local tomography has been shown in various ways since Hanche-Olsen's theorem \cite{HancheOlsen1985}, but with additional assumptions, such as the existence of a qubit, whose removal had been posed as an open problem \cite{Barnum2014a}, transitivity on pure states \cite{Barnum2023}, sequential products on composites \cite{vandeWetering2019}, or products of projections being projections of the composite \cite{Niestegge2020}. We have obtained a proof that requires none of them (\SM{thm:composite}). In our previous work \cite{Arai2026}, the composition rule was determined only up to local transposition. Here we align the orientations of transposition using tripartite composites, thereby fixing the composition rule completely and deriving complete positivity of processes (\SM{prop:standard}).

Uniqueness of the Petz map was shown for quantum theory consisting of single-block systems \cite{Surace2026}. We extend it to direct-sum systems (\SM{thm:petz}), so that uniqueness covers classical systems and superselection rules, and hence situations involving classical records of measurement outcomes. This theorem proves the uniqueness conjectured for von Neumann algebras \cite{Karmakar2026} in finite dimensions.

By our main theorem, a locally tomographic nonquantum theory admits no retrodiction rule satisfying (R0)--(R4). For example, the retrodiction map constructed in \cite{Goswami2026} for the square bit of boxworld \cite{Barrett2007} may return a map that is not a physical process and is undefined for some priors and processes.

Our result provides a starting point for examining where information-theoretic concepts built on retrodiction break down in theories other than quantum theory. Another open question is whether retrodiction characterizes quantum theory also for systems with infinitely many degrees of freedom, such as quantum field theory.

\para{Acknowledgments}
K.O. was supported by the Advanced Basic Science Course, a World-leading Innovative Graduate Study Program, the University of Tokyo. S.U. was supported by the Forefront Physics and Mathematics Program to Drive Transformation, a World-leading Innovative Graduate Study Program, the University of Tokyo. Large language models were used in this work. GPT-6.2 Astra was used to produce notes containing proofs. Claude Opus 5.5 was used to organize and verify these proofs, to survey prior work, and to prepare the manuscript. All content generated by these models was checked and revised by the authors, who take full responsibility for the accuracy of this Letter.

\nocite{Benoist2008,Bargmann1964,DAriano2020,Alfsen2003,Folland2016,Connes1974}
\bibliography{refs}

\section*{End Matter: Outline of the proof}

The proof has the four stages of Fig.~\ref{fig:flow} (SM Secs.~\SMref{ssec:stage1}--\SMref{ssec:stage4}), and the result of each stage is stated as a theorem under only the assumptions used in that stage (\SM{thm:stage1}, \SMref{thm:composite}, \SMref{thm:allCPTP}, and \SMref{thm:petz}). Stage~I does not use local tomography, Stage~II does not use retrodiction, and only Stage~IV uses involutivity (R1).

\para{Stage I: Jordan structure}
From the framework and (R0), (R2)--(R4), we show that the state cone of each system is the positive cone of a Euclidean Jordan algebra and that effects are unrestricted (\SM{thm:stage1}). First, between classical systems the retrodiction rule is the Bayes rule (\SM{prop:bayes}). Reversible relabelings, retrodicted by (R4), constrain the retrodiction of deterministic maps through (R2) and (R3), and factoring a stochastic map through its joint distribution then gives the Bayes rule. This answers affirmatively Parzygnat's question of whether the Bayes rule is the unique retrodiction rule in classical probability theory \cite{Parzygnat2024}. Consequently, under an interior prior $\rho$, the state retrodicted from a measurement outcome depends only on the effect $e$ of that outcome, not on the other outcomes of the measurement, and multiplying it by the probability $e(\rho)$ defines $J_\rho(e)$, ``the part of $\rho$ corresponding to $e$''. In quantum theory the Petz map gives $J_\rho(e)=\rho^{1/2}e\rho^{1/2}$; for example, under the maximally mixed prior the state retrodicted from an outcome with effect $e$ is $e/\tr e$. Next, measurements and decompositions of $\rho$ are dual to each other: retrodicting a measurement decomposes $\rho$, and retrodicting a decomposition of $\rho$ gives a measurement. Applied to a decomposition of $\rho$ into linearly independent states, this shows that $J_\rho$ is a linear isomorphism from effects to states (\SM{prop:J}). The retrodiction of a general process $T$ is then expressed as $R_\rho(T)=J_\rho T^*J_\sigma^{-1}$ with the transpose $T^*$ acting on effects (\SM{prop:RJ}). The duality also shows that $J_\rho$ maps the closure of the set of effects onto the set $\{\xi\in C_A:\rho-\xi\in C_A\}$ of parts of $\rho$ (\SM{prop:interval}). Using this, for two priors $\rho$ and $\sigma$, $J_\sigma J_\rho^{-1}$ is an automorphism of the state cone sending $\rho$ to $\sigma$, so the state cone is homogeneous (\SM{prop:norestriction}). Comparing $J_\rho$ with its transpose shows moreover that the automorphism group is unimodular, so by Vinberg's criterion \cite{Benoist2008} the state cone is the positive cone of a Euclidean Jordan algebra (\SM{prop:symcone}, \SMref{cor:EJA}). In this language, $J_\rho$ agrees with $Q_{\rho^{1/2}}$, the Jordan-algebraic form of $e\mapsto\rho^{1/2}e\rho^{1/2}$, up to a Jordan automorphism fixing $\rho$ (\SM{prop:polar}). Finally, retrodiction turns operations realizable only by postselection into deterministic processes: if the record of a probabilistic operation is uncorrelated with its output under some prior, the branch of an outcome can be realized without postselection, up to a transformation (\SM{lem:branch}). Using this, every family of states can be prepared conditionally on a classical record, and it follows that effects are unrestricted (\SM{prop:effects}). Local tomography is not used in this stage.

\para{Stage II: Composite systems}
From the conclusions of Stage~I and local tomography, without retrodiction, we show that every system is a finite-dimensional von Neumann algebra and that composition is the standard tensor product (\SM{thm:composite}). Since effects are unrestricted, the cone of a composite lies between the minimal and maximal tensor products of the cones of its parts. A composite then splits into simple Jordan components, one for each pair of simple components of its parts, with multiplicative rank and dimension (\SM{lem:block}). Comparing ranks and dimensions in composites of many copies of a system with the classification of simple Euclidean Jordan algebras \cite{Faraut1994} leaves only complex matrix algebras (\SM{prop:complex}). For example, the states of two real qubits span the 10-dimensional space of real symmetric $4\times4$ matrices, whereas the states of each real qubit span only the 3-dimensional space of real symmetric $2\times2$ matrices; local measurements thus distinguish only $3\times3=9$ dimensions, and local tomography fails. By Wigner's theorem \cite{Bargmann1964}, each part embeds into a composite either preserving or reversing products (\SM{prop:bipartite}). Transposing some blocks, chosen consistently through three-party composites, makes all embeddings preserve products and leaves the standard tensor product (\SM{prop:standard}).

\para{Stage III: All CPTP maps}
From the conclusions of Stages~I and II and (R0), (R2)--(R4) again, we show that every CPTP map is a process (\SM{thm:allCPTP}). By Stage~II every bipartite density matrix is a state, so the Choi state of any CPTP map can be prepared, whether or not the map itself is a process. Measuring the input together with half of the Choi state and postselecting on one outcome then realizes any CPTP map probabilistically, as in teleportation. Extracting this branch as a deterministic process as in Stage~I (\SM{lem:branch}) shows that every CPTP map is a process.

\para{Stage IV: The Petz map}
From the systems and processes of quantum theory alone and (R0)--(R4), we show that the retrodiction rule is the Petz map (\SM{thm:petz}). By $R_\rho(T)=J_\rho T^\dagger J_\sigma^{-1}$, it suffices to show $J_\rho(a)=\rho^{1/2}a\rho^{1/2}$. First, retrodicting a controlled unitary with (R0) and (R2)--(R4) gives $J_\rho(a)=\rho a$ for every $a$ commuting with $\rho$ (\SM{lem:commutant}). Applying this to $\rho\otimes\tau$ with another state $\tau$ and using $J_{\rho\otimes\tau}=J_\rho\otimes J_\tau$, we find that $J_\rho$ multiplies each matrix unit $|i\rangle\langle j|$ of eigenvectors of $\rho$ with eigenvalues $\lambda_i,\lambda_j$ by $\gamma(\lambda_i/\lambda_j)\sqrt{\lambda_i\lambda_j}$, where $\gamma$ is a group homomorphism from $(0,\infty)$ to $U(1)$ common to all systems and states (\SM{prop:rotated}). Involutivity (R1) gives $\tr(b\,J_\rho(a))=\tr(a\,J_\rho(b))$ (\SM{lem:symmetric}), hence $\gamma$ real, so $\gamma(r)=\gamma(\sqrt r)^2=1$, and the rule is the Petz map \eqref{eq:petz}. Without (R1) the argument stops at $\gamma$: every such $\gamma$ gives a rule satisfying the other conditions, and continuous ones give the rotated Petz maps (\SM{cor:rotated}).

\clearpage
\onecolumngrid
\setcounter{page}{1}
\setcounter{secnumdepth}{3}
\setcounter{section}{0}
\setcounter{subsection}{0}
\setcounter{equation}{0}
\setcounter{table}{0}
\setcounter{figure}{0}
\setcounter{definition}{0}
\setcounter{postulate}{0}

\renewcommand{\thepage}{S\arabic{page}}
\renewcommand{\thesection}{S\arabic{section}}
\renewcommand{\thesubsection}{\thesection.\arabic{subsection}}
\renewcommand{\thesubsubsection}{\thesubsection.\arabic{subsubsection}}
\renewcommand{\theequation}{S\arabic{equation}}
\renewcommand{\thetable}{S\arabic{table}}
\renewcommand{\thefigure}{S\arabic{figure}}

\makeatletter
\renewcommand{\p@subsection}{}
\renewcommand{\p@subsubsection}{}
\makeatother

\renewcommand{\theHsection}{SM.\arabic{section}}
\renewcommand{\theHsubsection}{\theHsection.\arabic{subsection}}
\renewcommand{\theHsubsubsection}{\theHsubsection.\arabic{subsubsection}}
\renewcommand{\theHequation}{SM.\arabic{equation}}
\renewcommand{\theHtable}{SM.\arabic{table}}
\renewcommand{\theHfigure}{SM.\arabic{figure}}

\setlength{\parskip}{0.2em}
\setlength{\emergencystretch}{3em}

\phantomsection
\pdfbookmark[0]{Supplemental Material}{SM.start}
\begin{center}
  {\Large\bfseries Supplemental Material:\\[0.5em]
  Bayesian retrodiction singles out quantum theory\par}
  \vspace{1em}
  Koki Ono, Shun Umekawa
\end{center}

We state and prove the main theorem of the Letter. Sections~\ref{sec:axioms}--\ref{sec:retro} introduce the framework, quantum theory, and the two postulates. Section~\ref{sec:main} states the theorem and outlines its proof, which we give in Sec.~\ref{sec:proof}. Section~\ref{sec:noLT} examines what remains true without local tomography (LT), and gives conditions under which the Petz map is the unique retrodiction rule.

\section{Framework and postulates for operational probabilistic theories}\label{sec:axioms}

We work in the framework of operational probabilistic theories (OPTs) \cite{Chiribella2010}. A theory consists of \emph{systems} and \emph{processes}. A process turns a system into another one; processes include \emph{preparations}, which produce a system. Processes can be connected in sequence (sequential composition) and placed side by side (parallel composition). Probabilities enter the theory through \emph{classical systems}. A classical system records one of finitely many values, and its states are probability distributions of the value (item~\ref{ax:classical} of the framework). A \emph{measurement} on a system is a process from that system to a classical system, and its outcome is the recorded value. Reading out a classical record is nothing but regarding the identity process of the classical system as a measurement. A circuit that starts with preparations and ends in classical systems assigns a probability distribution to the recorded values, i.e., a probability to each outcome. Two processes with the same input and output are identified if they give the same outcome probabilities in every experiment, including those with arbitrary ancillas attached in parallel. The equivalence classes of preparations are called \emph{states}. Representing each state by the tuple of probabilities of all measurement outcomes, the real vector space spanned by the states is called the \emph{state space}. In quantum theory, processes from a system to a system correspond to channels, i.e., completely positive trace-preserving (CPTP) maps.

\begin{framework}[Finite-dimensional, causal, convex OPT with classical systems]\label{ax:OPT}
\leavevmode
\begin{enumerate}[label=(\alph*),nosep]
  \item (Composition) Parallel composition of processes does not depend on the order in which they are placed side by side or on bracketing. Placing two systems $A,B$ side by side gives the composite system $AB$.
  \item (Causality) There is a unique way of discarding a system. This expresses that the choice of later operations does not affect earlier probabilities \cite{Chiribella2010}.
  \item (Convexity) Mixing two processes of the same kind with probabilities $t$ and $1-t$ yields a process.
  \item (Finite dimension) The state space is finite-dimensional. Limits of states are states.
  \item\label{ax:classical} (Classical systems) For every finite set $X$ there is a system that records a value in $X$ (the classical system $X$). Its states are all the probability distributions on $X$, and every rewriting of the record by a map $\kappa:X\to Y$ is a process. The composite of classical systems $X$ and $Y$ is the classical system $X\times Y$, so every rewriting of its values is also a process.
  \item\label{ax:classLT} (Composites with classical systems) The state of a composite of a classical system $X$ and a system $A$ is uniquely determined by the probability of each recorded value $x$ and the state left in $A$ given that value.
\end{enumerate}
\end{framework}

In mathematical terms, items (a)--(d) of the framework give the following structure. We first fix terminology. A subset $K$ of a real vector space $V$ is a \emph{cone} if it is closed under addition and multiplication by nonnegative reals. A cone $K$ is \emph{pointed} if $K\cap(-K)=\{0\}$ and \emph{generating} if $K-K=V$. The cone $K^*:=\{f\in V^*:f(\xi)\ge0\text{ for all }\xi\in K\}$ in the dual space $V^*$ is the \emph{dual cone} of $K$. For a subset $S$ of a vector space, we write $S^\circ$ for the set of its interior points.
\begin{itemize}[nosep]
  \item Nonnegative multiples of states are called \emph{unnormalized states}. By (c) and (d), the unnormalized states of a system $A$ form a closed, pointed, generating cone $C_A$ in the state space $V_A$.
  \item The probability of each measurement outcome is a linear functional of the state, called an \emph{effect}. The set $E_A$ of effects is a convex subset of $C_A^*$ and spans $V_A^*$. By (b), discarding a system gives the unit effect $u_A\in\inter{(C_A^*)}$.
  \item A process $T:A\to B$ defines a linear map satisfying $T(C_A)\subset C_B$ and $u_B\circ T=u_A$; different processes may define the same map. Its transpose $T^*:V_B^*\to V_A^*$ is $T^*f:=f\circ T$. We use the same notation for the transpose of any linear map, and identify each finite-dimensional vector space with its double dual.
  \item By (a), systems and processes form a symmetric monoidal category. Sequential compositions $T'T$ and parallel compositions $T\otimes T'$ of processes are processes, products of states are states, products of effects are effects, and $u_{AB}=u_A\otimes u_B$.
\end{itemize}

We write $\Omega_A:=\{\rho\in C_A:u_A(\rho)=1\}$ for the set of normalized states and $\Omega_A^\circ:=\Omega_A\cap\inter{C_A}$ for the set of \emph{interior states}. A process $T:A\to B$ is called \emph{reversible} if there is a process $T':B\to A$ with $T'T=\id_A$ and $TT'=\id_B$ as processes.

In mathematical terms, items \ref{ax:classical}--\ref{ax:classLT} of the framework give the following.
\begin{itemize}[nosep]
  \item By \ref{ax:classical}, a classical system $X$ has $V_X=\R^X$, $C_X=\R^X_+$, and $u_X=\sum_x$; we write $\delta_x$ for the distribution concentrated at $x$. The effects of the readout, i.e., of the identity process $\id_X$ as a measurement, are the indicator functions $e_x$ ($e_x(\delta_{x'})=\delta_{xx'}$). The rewriting $\delta_x\mapsto\delta_{\kappa(x)}$ by a map $\kappa$ is a process.
  \item Writing $e_x$ for the effect of outcome $x$ of a measurement $M:A\to X$, we have $M(\rho)=\sum_xe_x(\rho)\,\delta_x$ and $\sum_xe_x=u_A$. In what follows we also denote a measurement by its family of effects, $M=(e_x)_{x\in X}$.
  \item By \ref{ax:classLT}, for a classical system $X$ and a system $A$, $V_{XA}=V_X\otimes V_A=\bigoplus_{x\in X}V_A$.
\end{itemize}

By \ref{ax:classical}, for every $e\in E_A$, $(e,u_A-e)$ is a measurement. Indeed, perform a measurement having $e$ as the effect of an outcome and rewrite the record as ``$e$ or not''.

A measurement is determined as a process by its effects, although before (LT) is imposed a general process need not be determined by its linear map. Indeed, let $M,M':A\to X$ have the same effects $e_x$, and let $\omega$ be a state of $AQ$ for a system $Q$. Performing a measurement $N:Q\to Y$ on $Q$ leaves, by \ref{ax:classLT}, a state $\sum_y\xi_y\otimes\delta_y$ of $AY$ with unnormalized states $\xi_y$ of $A$, so the joint probability of $x$ and $y$ is $e_x(\xi_y)$ for both $M$ and $M'$. By \ref{ax:classLT}, the state of $XQ$ is determined by the probability of each $x$ and the state left in $Q$, which in turn is determined by the statistics of all measurements $N$. Hence $(M\otimes\id_Q)\omega=(M'\otimes\id_Q)\omega$ for every $Q$ and $\omega$, i.e., $M=M'$ as processes. This is why measurements can be denoted by their families of effects.

Including classical systems in the framework as systems of the theory, and treating probabilities as states of classical systems, follows \cite{Selby2021,Gogioso2018}. The usual formulation of OPTs \cite{Chiribella2010}, which takes experiments with outcomes as primitive, is equivalent to this framework once outcomes of measurements can be recorded in classical systems. The composition of classical systems (the last sentence of \ref{ax:classical}) and \ref{ax:classLT} are not trivial properties: there are OPTs in which composites of classical systems violate local tomography \cite{DAriano2020}.

\begin{postulate}[Local tomography]\label{ax:LT}
Composite systems satisfy the following \cite{Hardy2001,Barrett2007}.
\begin{enumerate}[label=(LT),nosep]
  \item The state of a composite system is uniquely determined by the joint probabilities of measurements performed separately on its subsystems alone.
\end{enumerate}
\end{postulate}

Mathematically, (LT) means $V_{AB}=V_A\otimes V_B$, and products of states, effects, and processes are given by tensor products. In particular, since product states span $V_{AB}$, processes correspond one-to-one to the linear maps they define. Associativity and symmetry of composition are the canonical identifications of tensor factors.

\begin{remark}\label{rem:notassumed}
The framework, Postulate~\ref{ax:LT}, and Postulate~\ref{ax:retro} in Sec.~\ref{sec:retro} do not assume the following.
\begin{enumerate}[label=(\alph*),nosep]
  \item That all mathematically allowed effects, measurements, and processes are realizable (the no-restriction hypothesis) \cite{Masanes2011}. These follow as items (i) and (iii) of the main theorem.
  \item Symmetries of the state space, such as self-duality, homogeneity, or transitivity on pure states \cite{Masanes2011,Barnum2013,Barnum2014b,Barnum2023}. Self-duality and homogeneity are derived.
  \item Irreducibility of systems or the existence of a qubit \cite{Masanes2011,Barnum2014a,Barnum2023}. The framework includes classical systems and systems with superselection rules.
  \item The form of the state cones of composites or the structure of products in composites \cite{vandeWetering2019,Niestegge2020}. Local tomography only fixes the state spaces as tensor products, and the cones are derived as item (ii) of the main theorem.
  \item Purification \cite{Chiribella2010,Chiribella2011} or the existence of continuous reversible transformations \cite{Hardy2001,Dakic2011,Masanes2011}.
\end{enumerate}
\end{remark}

\section{Quantum theory}\label{sec:QT}

In this section we define the quantum theory characterized by the main theorem and check that it satisfies the framework and Postulate~\ref{ax:LT}.

\begin{definition}[Quantum theory]\label{def:QT}
\emph{Quantum theory} $\mathbf{QT}$ is defined as follows.
\begin{itemize}[nosep]
  \item Systems are finite-dimensional von Neumann algebras (equivalently, finite-dimensional C*-algebras), i.e., direct sums of matrix algebras $\M=\bigoplus_kM_{n_k}(\C)$; the summands $M_{n_k}(\C)$ are called \emph{blocks}. The state space is the self-adjoint part $\M_{\rm sa}=\bigoplus_k\Herm_{n_k}(\C)$, the state cone is the cone $\M_+$ of positive elements, and the unit effect is $\tr$. Effects are the maps $\rho\mapsto\tr(e\rho)$ with $0\le e\le1$.
  \item The processes are exactly the CPTP maps.
  \item The composite system is $\M\otimes\M'=\bigoplus_{k,l}M_{n_km_l}(\C)$ (Kronecker product), and parallel composition of processes is the tensor product.
\end{itemize}
\end{definition}

Several blocks are allowed in order to include classical systems and superselection rules. Indeed, the classical system $X$ is included as the commutative von Neumann algebra $\bigoplus_{x\in X}M_1(\C)=\C^X$. A CPTP map from $\M$ to a classical system $X$ can be written as $\rho\mapsto\sum_x\tr(e_x\rho)\delta_x$ with a family $(e_x)_{x\in X}$ of positive elements of $\M$ summing to $1$; identifying it with this family, we call it a \emph{positive operator-valued measure} (POVM). For a matrix $K$ we write $\Ad_K(a):=KaK^\dagger$.

\begin{proposition}\label{prop:QTaxioms}
Quantum theory satisfies the framework and Postulate~\ref{ax:LT}. So does every full subcategory of quantum theory that contains all classical systems and is closed under tensor products.
\end{proposition}
\begin{proof}
Framework: CPTP maps are closed under composition and tensor products and form a symmetric monoidal category. The cone $\M_+$ is closed, pointed, and generating, and the effects $\tr(e\,\cdot)$ span $\M_{\rm sa}^*$. The only effect taking the value $1$ on all states is $e=1$, so causality holds. Convexity is clear.
Framework \ref{ax:classical}: the states of $\C^X$ are probability distributions, $\delta_x\mapsto\delta_{\kappa(x)}$ is CPTP, and $\C^X\otimes\C^Y=\C^{X\times Y}$. Measurements, i.e., CPTP maps from $\M$ to $\C^X$, are the POVMs, and the effects are $\tr(e\,\cdot)$ with $0\le e\le1$.
Framework \ref{ax:classLT} and (LT): $\dim(\M\otimes\M')_{\rm sa}=\dim\M_{\rm sa}\cdot\dim\M'_{\rm sa}$.
For subcategories, all arguments take place among their own systems.
\end{proof}

A complex-linear isomorphism $\phi$ between finite-dimensional von Neumann algebras $\M,\M'$ with $\phi(a^\dagger)=\phi(a)^\dagger$ is called a \emph{$*$-isomorphism} if $\phi(ab)=\phi(a)\phi(b)$ for all $a,b$, and a \emph{$*$-anti-isomorphism} if $\phi(ab)=\phi(b)\phi(a)$ for all $a,b$. A linear map $\M_{\rm sa}\to\M'_{\rm sa}$ between self-adjoint parts is also called a $*$-isomorphism or $*$-anti-isomorphism if it is the restriction of one.

\begin{lemma}\label{lem:revQT}
A reversible process of quantum theory, i.e., a CPTP map whose inverse is also CPTP, is a trace-preserving $*$-isomorphism, i.e., a composition of a permutation of blocks and unitary conjugations. Conversely, every trace-preserving $*$-isomorphism is a reversible process.
\end{lemma}
\begin{proof}
The converse is clear, so we show the first claim. A reversible CPTP map $\Phi$ is an order isomorphism of the positive cones, so it permutes the irreducible components of the cone, i.e., the blocks, and maps each block onto a block of the same size. The restriction $\Phi_k$ to block $k$ and its inverse are completely positive, so with Kraus representations $\Phi_k=\sum_i\Ad_{A_i}$ and $\Phi_k^{-1}=\sum_j\Ad_{B_j}$ we have $\sum_{i,j}\Ad_{B_jA_i}=\id$. Since the Choi matrix of the identity has rank one, each $B_jA_i$ is a scalar multiple of the identity, and at least one of them is nonzero. If $B_jA_i=c\,1$ with $c\ne0$, then $B_j$ is invertible, and $A_{i'}=B_j^{-1}(B_jA_{i'})$ is a scalar multiple of $B_j^{-1}$ for every $i'$. Hence $\Phi_k=\Ad_K$ with an invertible matrix $K$, and trace preservation gives $K^\dagger K=1$, i.e., $K$ is unitary.
\end{proof}

\section{Retrodiction}\label{sec:retro}

In this section we introduce the Petz map, which is retrodiction in quantum theory, and state the conditions on the retrodiction rule in the language of OPTs as Postulate~\ref{ax:retro}.

\subsection{Retrodiction in quantum theory}

For an interior state $\rho\in\M_A$ (positive definite with unit trace) and a CPTP map $T$ such that $\sigma:=T(\rho)$ is positive definite, the \emph{Petz map} \cite{Petz1986} is defined by
\[
  R^{\rm P}_\rho(T)(a):=\rho^{1/2}\,T^\dagger\bigl(\sigma^{-1/2}a\,\sigma^{-1/2}\bigr)\,\rho^{1/2},
\]
where $T^\dagger$ is the adjoint with respect to the trace inner product.

Surace, Li, and Buscemi \cite{Surace2026} imposed conditions corresponding to (R0)--(R4) below on rules that assign a process in the opposite direction to a prior state and a process, and showed that, for processes between matrix algebras, the only such rule is the Petz map.

\subsection{The postulate of retrodiction}

We state these conditions in the language of OPTs, replacing unitary processes by reversible processes.

\begin{postulate}[Retrodiction]\label{ax:retro}
Let $\Dom$ be the set of pairs $(\rho,T)$ of a state $\rho\in\Omega_A^\circ$ and a process $T:A\to B$ with $T\rho\in\Omega_B^\circ$, where $A,B$ range over all systems. To each $(\rho,T)\in\Dom$ there is assigned a process $R_\rho(T):B\to A$ such that, with $\sigma:=T\rho$,
\begin{enumerate}[label=(R\arabic*),start=0,nosep]
  \item (Prior recovery) $R_\rho(T)\,\sigma=\rho$;
  \item (Involution) $R_\sigma(R_\rho(T))=T$;
  \item (Sequential composition) if $(\sigma,T')\in\Dom$, then $R_\rho(T'T)=R_\rho(T)\,R_\sigma(T')$;
  \item (Parallel composition) if $(\eta,T')\in\Dom$ and $(\rho\otimes\eta,T\otimes T')\in\Dom$, then $R_{\rho\otimes\eta}(T\otimes T')=R_\rho(T)\otimes R_\eta(T')$;
  \item (Reversible processes) if $U$ is reversible, then $R_\rho(U)=U^{-1}$.
\end{enumerate}
\end{postulate}

The assignment $(\rho,T)\mapsto R_\rho(T)$ is called the \emph{retrodiction rule}. The process $R_\rho(T)$, the retrodiction of $T$, infers the input from the output, assuming the prior state $\rho$.

\begin{remark}\label{rem:axioms}
These conditions are partly redundant. (R0) follows from (R1) and (R2). Indeed, regard the preparation $P_\rho$ of $\rho$ as a process from the trivial system. By causality $R_1(P_\rho)=u_A$, so (R1) gives $R_\rho(u_A)=P_\rho$, and applying (R2) to $u_BT=u_A$ gives $P_\rho=R_\rho(T)P_\sigma$. Moreover, in the proof below, which assumes (R0), (R4) is used only for reversible processes with $U\rho=\rho$, and (R1) only for binary measurements (Lemma~\ref{lem:symmetric}). In the proof of the main theorem, this lemma is used only for item (iv), so items (i)--(iii) hold without (R1). Without (R1), the rule is not unique even in quantum theory. For real $t$, the rotated Petz map \cite{Junge2018,Parzygnat2023}
\[
  R^t_\rho(T)(a):=\rho^{1/2+it}\,T^\dagger\!\left(\sigma^{-1/2-it}a\,\sigma^{-1/2+it}\right)\rho^{1/2-it}
\]
is CPTP, being the Petz map composed with the unitary processes $\Ad_{\rho^{it}}$ and $\Ad_{\sigma^{-it}}$. It satisfies (R0) and (R2)--(R4), but for $t\ne0$ it violates (R1) in general (Sec.~\ref{ssec:stage4}). Conversely, a rule that satisfies the conditions other than (R1) and for which $\rho\mapsto R_\rho(M)$ is continuous for each binary measurement $M$ is a rotated Petz map (Corollary~\ref{cor:rotated}; cf.\ \cite[Proposition~1]{Surace2026} for single-block systems).
\end{remark}

\begin{proposition}\label{prop:QTretro}
Quantum theory (and every full subcategory of it that contains all classical systems and is closed under tensor products) satisfies Postulate~\ref{ax:retro} with $R_\rho:=R^{\rm P}_\rho$.
\end{proposition}
\begin{proof}
In the category of finite-dimensional C*-algebras with faithful states and state-preserving CPTP maps, the Petz map satisfies (R0), (R2), (R3) by \cite[Definition~3.1, Theorem~3.3]{Parzygnat2023}, (R1) by \cite[Lemma~6.1, Theorem~6.5]{Parzygnat2023}, and (R4) by \cite[Proposition~5.2, Lemma~5.3]{Parzygnat2023}. Here, by Lemma~\ref{lem:revQT}, the reversible processes are the isomorphisms of this category (state-preserving $*$-isomorphisms). In a subcategory, $R^{\rm P}_\rho(T)$ is a CPTP map between systems of the subcategory and hence belongs to it.
\end{proof}

\section{Main theorem}\label{sec:main}

\begin{maintheorem}
For an OPT satisfying the framework and Postulates~\ref{ax:LT} and \ref{ax:retro}, there exists an assignment $(\M_A,\iota_A)_A$ satisfying (i)--(iii) below, where $\M_A$ is a finite-dimensional von Neumann algebra and $\iota_A:V_A\to\M_{A,{\rm sa}}$ is a linear isomorphism.
\begin{enumerate}[label=(\roman*),nosep]
  \item (States and effects) $\iota_A(\Omega_A)$ is the set of all density matrices of $\M_A$. The effects are exactly the maps $\tr(e\,\iota_A(\cdot))$ with $0\le e\le1$, and every POVM is a measurement.
  \item (Composite systems) $(\iota_A\otimes\iota_B)(C_{AB})=(\M_A\otimes\M_B)_+$, and $m_{A,B}:=\iota_{AB}(\iota_A\otimes\iota_B)^{-1}$ is a $*$-isomorphism from $\M_A\otimes\M_B$ onto $\M_{AB}$; a classical system $X$ corresponds to $\M_X=\C^X$.
  \item (Processes) The map $T\mapsto\iota_BT\iota_A^{-1}$ is a bijection from the set of processes $A\to B$ onto $\CPTP(\M_A,\M_B)$.
\end{enumerate}
Any other assignment $(\M'_A,\iota'_A)_A$ satisfying (i)--(iii) is related to it as follows: either $\iota'_A\iota_A^{-1}$ is the restriction of a $*$-isomorphism $\M_A\to\M'_A$ for all systems, or it is the restriction of a $*$-anti-isomorphism for all systems. Moreover, under this assignment the following holds.
\begin{enumerate}[label=(\roman*),nosep,start=4]
  \item (Retrodiction rule) The retrodiction rule is the Petz map: for $(\rho,T)\in\Dom$,
  \[
    \iota_A\,R_\rho(T)\,\iota_B^{-1}=R^{\rm P}_{\iota_A\rho}(\iota_BT\iota_A^{-1}).
  \]
\end{enumerate}
That is, the OPT is equivalent, as a symmetric monoidal category with structure maps $m_{A,B}$, to a full subcategory of quantum theory $\mathbf{QT}$. Conversely, every full subcategory of quantum theory that contains all classical systems and is closed under tensor products satisfies the framework and Postulates~\ref{ax:LT} and \ref{ax:retro} with the Petz map as its retrodiction rule (Propositions~\ref{prop:QTaxioms} and \ref{prop:QTretro}).
\end{maintheorem}

\subsection*{Structure of the proof}

We divide the proof into four stages to isolate the role of each postulate. In Stage~I we use (R0) and (R2)--(R4) to identify each state cone with the positive cone of a Euclidean Jordan algebra, prove that effects are unrestricted, and determine the retrodiction rule up to Jordan automorphisms (Theorem~\ref{thm:stage1}). Stage~II uses (LT) and the cone properties established in Stage~I to obtain complex matrix algebras and their standard tensor products (Theorem~\ref{thm:composite}). Stage~III uses retrodiction again to show that every CPTP map between these algebras is a process (Theorem~\ref{thm:allCPTP}). Stage~IV identifies the rule as the Petz map (Theorem~\ref{thm:petz}). Section~\ref{ssec:final} combines the four results.

Only Stage~IV uses (R1). Thus (LT) and (R0), (R2)--(R4) already give quantum theory, i.e., items~(i)--(iii) of the main theorem. Without (R1), continuity restricts the rule to a rotated Petz map (\cite[Proposition~1]{Surace2026} for single-block systems and Corollary~\ref{cor:rotated} in general). Stage~I does not use (LT), so it also provides the starting point for Sec.~\ref{sec:noLT}.

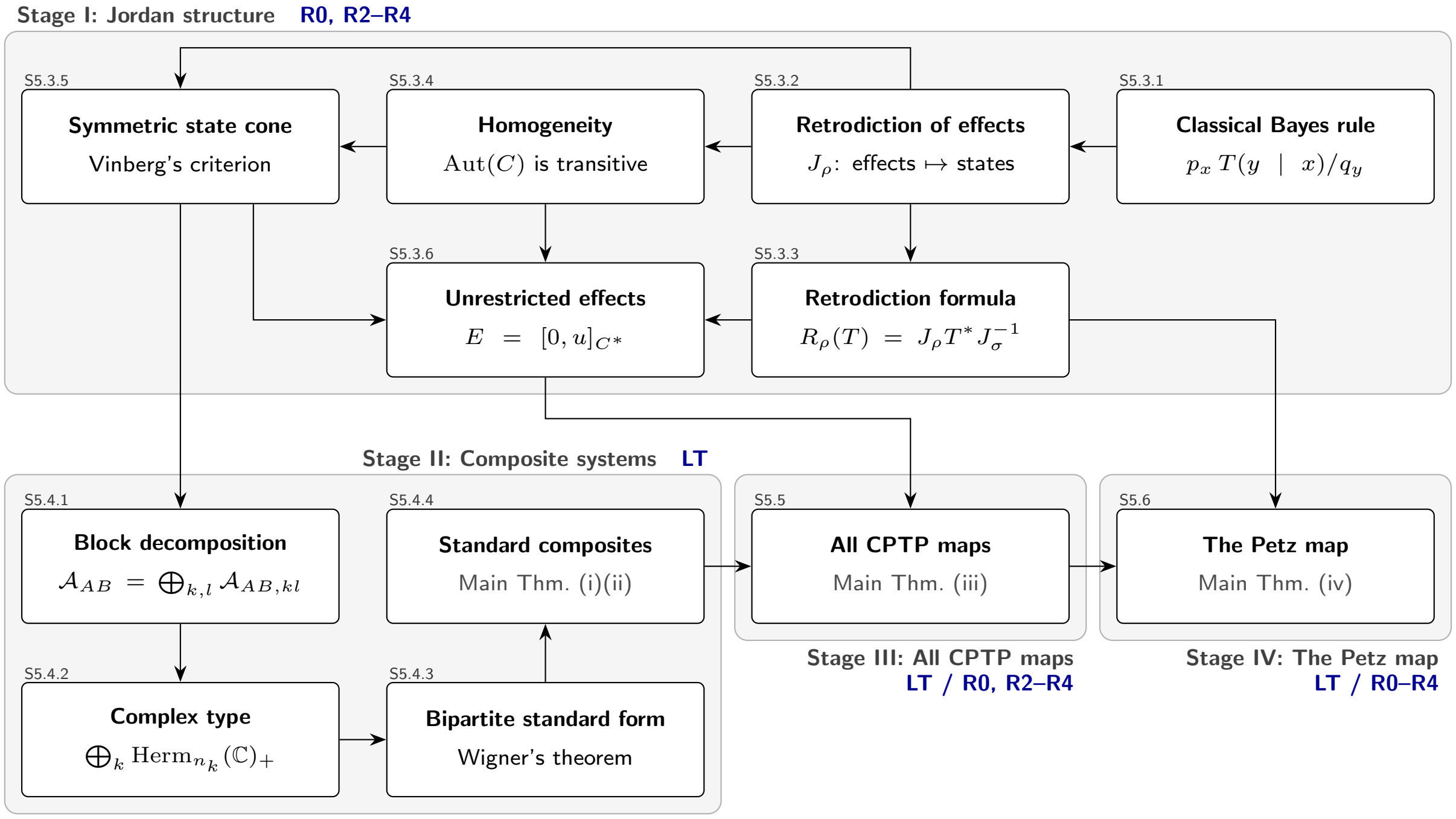
\begin{center}
\begin{tikzpicture}[
  every node/.style={font=\sffamily\scriptsize},
  box/.style={draw, rounded corners=2pt, align=center, inner sep=2.5pt, text width=33mm, minimum height=12.5mm, fill=white},
  stage/.style={draw=gray!60, fill=gray!8, rounded corners=4pt, inner sep=1.8mm},
  lab/.style={font=\sffamily\bfseries\scriptsize, text=gray!50!black, inner sep=1pt},
  ax/.style={color=blue!55!black},
  tag/.style={font=\sffamily\tiny, text=gray!45!black, anchor=south west, inner sep=0.8pt},
  >={Stealth[length=1.8mm]}, x=1cm, y=1cm]
\node[box] (sym)   at (0,0)    {\textbf{Symmetric state cone}\\[4pt]Vinberg's criterion};
\node[box] (hom)   at (4,0)    {\textbf{Homogeneity}\\[4pt]$\Aut(C)$ is transitive};
\node[box] (J)     at (8,0)    {\textbf{Retrodiction of effects}\\[4pt]$J_\rho$: effects $\mapsto$ states};
\node[box] (bayes) at (12,0)    {\textbf{Classical Bayes rule}\\[4pt]$p_x\,T(y\mid x)/q_y$};
\node[box] (meas)  at (4,-1.9) {\textbf{Unrestricted effects}\\[4pt]$E=[0,u]_{C^*}$};
\node[box] (RJ)    at (8,-1.9) {\textbf{Retrodiction formula}\\[4pt]$R_\rho(T)=J_\rho T^*J_\sigma^{-1}$};
\node[box] (block) at (0,-4.6) {\textbf{Block decomposition}\\[4pt]$\cA_{AB}=\bigoplus_{k,l}\cA_{AB,kl}$};
\node[box] (cx)    at (0,-6.5) {\textbf{Complex type}\\[4pt]$\bigoplus_k\Herm_{n_k}(\C)_+$};
\node[box] (bip)   at (4,-6.5) {\textbf{Bipartite standard form}\\[4pt]Wigner's theorem};
\node[box] (std)   at (4,-4.6) {\textbf{Standard composites}\\[4pt]{\color{black!70}Main Thm.\ (i)(ii)}};
\node[box] (all)   at (8,-4.6) {\textbf{All CPTP maps}\\[4pt]{\color{black!70}Main Thm.\ (iii)}};
\node[box] (petz)  at (12,-4.6) {\textbf{The Petz map}\\[4pt]{\color{black!70}Main Thm.\ (iv)}};
\node[tag] (t-bayes) at (bayes.north west) {\ref{ssec:bayes}};
\node[tag] (t-J) at (J.north west) {\ref{ssec:J}};
\node[tag] (t-hom) at (hom.north west) {\ref{ssec:homog}};
\node[tag] (t-sym) at (sym.north west) {\ref{ssec:sym}};
\node[tag] (t-meas) at (meas.north west) {\ref{ssec:unrestricted}};
\node[tag] (t-RJ) at (RJ.north west) {\ref{ssec:RJ}};
\node[tag] (t-block) at (block.north west) {\ref{ssec:block}};
\node[tag] (t-cx) at (cx.north west) {\ref{ssec:complex}};
\node[tag] (t-bip) at (bip.north west) {\ref{ssec:bipartite}};
\node[tag] (t-std) at (std.north west) {\ref{ssec:standard}};
\node[tag] (t-all) at (all.north west) {\ref{ssec:stage3}};
\node[tag] (t-petz) at (petz.north west) {\ref{ssec:stage4}};
\coordinate (apex) at ([yshift=4.5mm]J.north);
\draw[->] (J.north) -- (apex) -| (sym.north);
\begin{scope}[on background layer]
\node[stage, fit=(sym)(bayes)(meas)(RJ)(t-bayes)(t-J)(t-hom)(t-sym)(apex)] (S1) {};
\node[stage, fit=(block)(cx)(bip)(std)(t-block)(t-std)] (S2) {};
\node[stage, fit=(all)(t-all)] (S3) {};
\node[stage, fit=(petz)(t-petz)] (S4) {};
\end{scope}
\node[lab, anchor=south west] at ([xshift=1mm]S1.north west) {Stage I: Jordan structure\quad{\color{blue!55!black}R0, R2--R4}};
\node[lab, anchor=south east] at ([xshift=-1mm]S2.north east) {Stage II: Composite systems\quad{\color{blue!55!black}LT}};
\node[lab, anchor=north east, align=right] at ([xshift=-1mm,yshift=-0.5mm]S3.south east) {Stage III: All CPTP maps\\{\color{blue!55!black}LT / R0, R2--R4}};
\node[lab, anchor=north east, align=right] at ([xshift=-1mm,yshift=-0.5mm]S4.south east) {Stage IV: The Petz map\\{\color{blue!55!black}LT / R0--R4}};
\draw[->] (bayes) -- (J);
\draw[->] (J) -- (hom);
\draw[->] (hom) -- (sym);
\draw[->] (J) -- (RJ);
\draw[->] (RJ) -- (meas);
\draw[->] (hom) -- (meas);
\draw[->] (sym.south) -- (block.north);
\draw[->] ([xshift=8mm]sym.south) |- (meas.west);
\draw[->] (block) -- (cx);
\draw[->] (cx) -- (bip);
\draw[->] (bip) -- (std);
\draw[->] (meas.south) -- ++(0,-0.45) -| (all.north);
\draw[->] (RJ.east) -| (petz.north);
\draw[->] (all) -- (petz);
\draw[->] (std) -- (all);
\end{tikzpicture}
\end{center}
The diagram shows how the arguments depend on one another. Each box gives the corresponding subsection number. The labels next to the stage names indicate which conditions of Postulates~\ref{ax:LT} and~\ref{ax:retro} each stage uses. In particular, Stage~II uses no retrodiction, whereas Stage~III uses branch extraction from Sec.~\ref{ssec:unrestricted}.

\section{Proof of the main theorem}\label{sec:proof}

Throughout this section we assume the framework of Sec.~\ref{sec:axioms}.

\subsection{Preliminaries}\label{ssec:prelim}

\begin{lemma}\label{lem:positive}
For a system $A$, if $\rho\in\inter{C_A}$ and $e\in C_A^*\setminus\{0\}$, then $e(\rho)>0$. Likewise, if $\xi\in C_A\setminus\{0\}$, then $u_A(\xi)>0$.
\end{lemma}
\begin{proof}
For the first claim, suppose $e(\rho)=0$. For every $\zeta\in V_A$, since $\rho$ is an interior point, both $\rho+\varepsilon\zeta$ and $\rho-\varepsilon\zeta$ lie in $C_A$ for small $\varepsilon>0$. Since $e\in C_A^*$,
\[
  0\le e(\rho\pm\varepsilon\zeta)=\pm\varepsilon\,e(\zeta),
\]
so $e(\zeta)=0$. As $\zeta$ is arbitrary, $e=0$, a contradiction.

The second claim is the same argument with the roles exchanged: $u_A$ is an interior point of $C_A^*$, so $u_A(\xi)=0$ implies $f(\xi)=0$ for every $f\in V_A^*$, i.e., $\xi=0$.
\end{proof}

By this lemma, an outcome with probability $0$ under an interior state has probability $0$ under every state. Indeed, if $T$ is a process to a classical system $X$ and $(T\rho)(x)=0$ for an interior state $\rho$, then the functional $\xi\mapsto(T\xi)(x)$ is an element of $C_A^*$ vanishing at $\rho$, hence identically zero. In what follows we therefore remove from $X$ the points outside the support of $T\rho$, and assume that output distributions on classical systems have full support (are positive at every point). For the same reason we drop zero effects from measurements.

\begin{lemma}\label{lem:interior}
Suppose that one of the systems $A,B$ is classical or that (LT) holds. For interior states $\rho\in\Omega_A^\circ$ and $\sigma\in\Omega_B^\circ$, we have $\rho\otimes\sigma\in\Omega_{AB}^\circ$.
\end{lemma}
\begin{proof}
If $\rho\otimes\sigma$ were not an interior point of $C_{AB}$, a supporting functional at this boundary point of the closed convex cone would give $f\in C_{AB}^*\setminus\{0\}$ with $f(\rho\otimes\sigma)=0$. We show that this leads to a contradiction.

For fixed $\xi\in C_A$, the functional $\zeta\mapsto f(\xi\otimes\zeta)$ lies in $C_B^*$, since $\xi\otimes\zeta\in C_{AB}$. Likewise, for fixed $\zeta\in C_B$ the functional $\xi\mapsto f(\xi\otimes\zeta)$ lies in $C_A^*$.

Taking $\zeta=\sigma$, the functional $\xi\mapsto f(\xi\otimes\sigma)$ is an element of $C_A^*$ vanishing at the interior state $\rho$, so it is identically zero by Lemma~\ref{lem:positive}. Hence, for every $\xi\in C_A$, the functional $\zeta\mapsto f(\xi\otimes\zeta)$ is an element of $C_B^*$ vanishing at the interior state $\sigma$, and is again identically zero. Thus $f$ vanishes on all products $\xi\otimes\zeta$ with $\xi\in C_A$, $\zeta\in C_B$. Since $C_A$ and $C_B$ span $V_A$ and $V_B$ and $V_{AB}=V_A\otimes V_B$ by (LT), or by item~\ref{ax:classLT} of the framework if $A$ or $B$ is classical, these products span $V_{AB}$. Hence $f=0$, a contradiction.
\end{proof}

\subsection{Cones and Euclidean Jordan algebras}\label{ssec:EJA}

We collect the terminology and facts on cones and Euclidean Jordan algebras used in the theorem of Stage~I and in Stage~II. We write $\Aut(C)$ for the group of linear isomorphisms mapping a cone $C$ onto itself. The cone $C$ is called \emph{homogeneous} if $\Aut(C)$ acts transitively on the interior of $C$ \cite{Faraut1994}. For a cone $K$ in $V$ and $a,b\in V$ we write $[a,b]_K:=\{\xi\in V:\xi-a\in K,\ b-\xi\in K\}$ for the order interval, and for a set $S$ we write $\cone S$ for the set of nonnegative linear combinations of finitely many elements of $S$; for convex $S$ it is $\{\lambda\xi:\lambda\ge0,\ \xi\in S\}$. A homogeneous cone $C$ is called \emph{symmetric} if it is self-dual with respect to some inner product $\langle\cdot,\cdot\rangle$ on $V$, i.e., $C=\{\xi\in V:\langle\xi,\zeta\rangle\ge0\ (\zeta\in C)\}$ \cite{Faraut1994}.

Symmetric cones are characterized as the positive cones of Euclidean Jordan algebras. A Jordan algebra is a finite-dimensional real vector space $\cA$ with a commutative bilinear product $\circ$ with unit $1$ satisfying $a^2\circ(a\circ b)=a\circ(a^2\circ b)$, where $a^2:=a\circ a$. It is a \emph{Euclidean Jordan algebra} (EJA) if it has an inner product with $\langle a\circ b,a'\rangle=\langle b,a\circ a'\rangle$. We write $\cA_+:=\{a^2:a\in\cA\}$ for its positive cone \cite{Faraut1994}. For example, the self-adjoint part $\M_{\rm sa}$ of a finite-dimensional von Neumann algebra $\M$ is an EJA with the symmetrized product $a\circ b:=(ab+ba)/2$ and the inner product $\langle a,b\rangle:=\tr(ab)$, and its positive cone is the cone of positive elements.

\begin{fact}[Koecher--Vinberg \cite{Faraut1994}]\label{fact:KV}
A cone is symmetric if and only if it is isomorphic to the positive cone of an EJA.
\end{fact}

An idempotent $c$ ($c^2=c$) is called a \emph{primitive idempotent} if it is not the sum of two nonzero idempotents $c',c''$ with $c'\circ c''=0$. A family $(c_i)_i$ of primitive idempotents with $c_i\circ c_j=0$ for $i\ne j$ and summing to $1$ is called a \emph{Jordan frame}.

\begin{fact}[\cite{Faraut1994}]\label{fact:EJA}
\leavevmode
\begin{enumerate}[label=(\roman*),nosep]
  \item (Spectral decomposition) All Jordan frames have the same number $r$ of elements, called the rank of $\cA$. Every $a\in\cA$ can be written as $a=\sum_i\lambda_ic_i$ with a Jordan frame $(c_i)_{i=1}^r$ and real $\lambda_1,\dots,\lambda_r$, and the $\lambda_i$ are determined by $a$ up to order. For a real function $f$ we write $f(a):=\sum_if(\lambda_i)c_i$, and $a$ is called invertible if all $\lambda_i$ are nonzero. With $\tr a:=\sum_i\lambda_i$, $\langle a,b\rangle:=\tr(a\circ b)$ is an inner product satisfying $\langle a\circ b,a'\rangle=\langle b,a\circ a'\rangle$. Henceforth we use this inner product on EJAs.
  \item An EJA decomposes uniquely into a direct sum of simple EJAs, and the simple EJAs are exhausted by Table~\ref{tab:simple}. To avoid repetition, the table restricts $\Herm_r(\R)$, $\Herm_r(\C)$, $\Herm_r(\Hq)$ to $r\ge3$. These are simple EJAs also for $r=1,2$; for $r=1$ they all coincide with $\R$, and for $r=2$ they coincide with the spin factors $V_2$, $V_3$, $V_5$, respectively.
  \item The extreme rays of the positive cone are $\R_+c$ with $c$ a primitive idempotent; $\tr c=1$, and $\tr1$ equals the rank. For primitive idempotents $c,c'$, $\langle c,c'\rangle\le1$, with equality only if $c=c'$.
  \item The set of primitive idempotents of a simple EJA is connected. In a direct sum, each primitive idempotent belongs to exactly one summand.
  \item (Quadratic representation) With $L_ab:=a\circ b$, let $Q_a:=2L_a^2-L_{a^2}$. For invertible $a$, $Q_a$ is an element of $\Aut(\cA_+)$ that is self-adjoint with respect to the inner product, $Q_a1=a^2$, and $Q_{a^2}=Q_a^2$. On $\Herm_n(\C)$, $Q_ab=aba$.
  \item (Peirce space) For a nonzero idempotent $e$, $\cA(e):=\{a\in\cA:e\circ a=a\}$ is an EJA with unit $e$ whose positive cone equals the face $\{a\in\cA_+:\langle 1-e,a\rangle=0\}$, and $Q_e$ is the orthogonal projection onto $\cA(e)$.
\end{enumerate}
\end{fact}

\begin{table}[h]
\centering
\caption{Simple Euclidean Jordan algebras.}\label{tab:simple}
\begin{tabular}{lcc}
\toprule
Type & Rank $r$ & Dimension $d$\\
\midrule
$\R$ & $1$ & $1$\\
Spin factor $V_n$ ($n\ge2$) & $2$ & $n+1$\\
$\Herm_r(\R)$ ($r\ge3$) & $r$ & $r(r+1)/2$\\
$\Herm_r(\C)$ ($r\ge3$) & $r$ & $r^2$\\
$\Herm_r(\Hq)$ ($r\ge3$) & $r$ & $r(2r-1)$\\
$\Herm_3(\Oc)$ & $3$ & $27$\\
\bottomrule
\end{tabular}
\end{table}

\begin{lemma}\label{lem:unit}
For a symmetric cone $C$ in a finite-dimensional real vector space $V$ and $u\in\inter{(C^*)}$ there are an EJA $\cA$ and a linear isomorphism $\iota:V\to\cA$ with $\iota(C)=\cA_+$ and $u=\tr\circ\iota$.
\end{lemma}
\begin{proof}
By Fact~\ref{fact:KV} there are an EJA $\cA$ and an isomorphism $\psi$ with $\psi(C)=\cA_+$. Since $\cA_+$ is self-dual with respect to $\langle\cdot,\cdot\rangle$, there is $c\in\inter{\cA_+}$ with $u\circ\psi^{-1}=\langle c,\cdot\rangle$. Let $\iota:=Q_{c^{1/2}}\psi$. By Fact~\ref{fact:EJA}(v), $\iota(C)=\cA_+$, and for $\xi\in V$,
\[
  \tr\iota(\xi)=\langle1,Q_{c^{1/2}}\psi\xi\rangle=\langle Q_{c^{1/2}}1,\psi\xi\rangle=\langle c,\psi\xi\rangle=u(\xi).
\]
\end{proof}

A linear isomorphism $g$ of an EJA $\cA$ with $g(a\circ b)=g(a)\circ g(b)$ is called a \emph{Jordan automorphism}. A Jordan automorphism preserves the product $\circ$, hence primitive idempotents and spectral decompositions, and therefore the trace and the inner product. It also satisfies $g(f(a))=f(g(a))$ and $gQ_ag^{-1}=Q_{g(a)}$. Moreover, an automorphism of the positive cone preserving the unit is a Jordan automorphism \cite[Theorem~2.80]{Alfsen2003}.

\subsection{Stage I: Jordan structure}\label{ssec:stage1}

We first use retrodiction to determine the state cone and effects of each system without assuming (LT).

\begin{theorem}\label{thm:stage1}
Consider an OPT satisfying the framework with a retrodiction rule satisfying (R0) and (R2)--(R4). For every system $A$ the following hold.
\begin{enumerate}[label=(\alph*),nosep]
  \item There are an EJA $\cA_A$ and a linear isomorphism $\iota_A:V_A\to\cA_A$ with $\iota_A(C_A)=\cA_{A,+}$ and $u_A=\tr\circ\iota_A$. In particular, $C_A$ is a symmetric cone.
  \item $E_A=[0,u_A]_{C_A^*}$, and every finite family in $E_A$ summing to $u_A$ is a measurement.
  \item Identify $V_A$ with $\cA_A$ via $\iota_A$, and effects with elements of $\cA_A$ via the trace inner product. For each interior state $\rho$ there is a Jordan automorphism $\Psi_\rho$ fixing $\rho$ such that, for $(\rho,T)\in\Dom$ and $\sigma=T\rho$, the linear map defined by $R_\rho(T)$ satisfies
  \[
    R_\rho(T)=Q_{\rho^{1/2}}\Psi_\rho\,T^*\,\Psi_\sigma^{-1}Q_{\sigma^{1/2}}^{-1}.
  \]
\end{enumerate}
\end{theorem}

\begin{remark}\label{rem:polarEJA}
Theorem~\ref{thm:stage1} does not assume (LT). The proof uses composites only with classical systems (item~\ref{ax:classLT} of the framework; Lemmas~\ref{lem:interior} and \ref{lem:Jproduct}). Hence Theorem~\ref{thm:stage1} applies to every system, including composites, also in theories that violate (LT), such as those of Sec.~\ref{sec:noLT}. In quantum theory $Q_{\rho^{1/2}}a=\rho^{1/2}a\rho^{1/2}$, so (c) says that the retrodiction rule coincides with the Petz map up to the Jordan automorphisms $\Psi_\rho$. If the rule depends continuously on the prior and also satisfies (R1), then $\Psi_\rho=\id$ (Proposition~\ref{prop:EJApetz}).
\end{remark}

Sections~\ref{ssec:bayes} through \ref{ssec:unrestricted} prove Theorem~\ref{thm:stage1}.

\subsubsection{Classical Bayes rule}\label{ssec:bayes}

We first show that between classical systems a retrodiction rule satisfying (R0) and (R2)--(R4) coincides with the Bayes rule. The subsequent arguments proceed by reducing retrodiction on general systems to this classical case.

\begin{lemma}\label{lem:stochastic}
Every stochastic map between classical systems is a process.
\end{lemma}
\begin{proof}
We realize a stochastic map $T:X\to Y$ by preparing a classical system and rewriting records. Let $Y^X$ be the set of maps $\kappa:X\to Y$ and consider the probability distribution
\[
  r_\kappa:=\prod_{x\in X}T(\kappa(x)\mid x)
\]
on it. Preparing this state of the classical system $Y^X$ and applying the rewriting $(x,\kappa)\mapsto\kappa(x)$ to the pair of the input $x$ and $\kappa$ is a process by items (a) and \ref{ax:classical} of the framework. The input $x$ is mapped to $y$ with probability
\[
  \sum_{\kappa:\,\kappa(x)=y}r_\kappa=T(y\mid x)\prod_{x'\ne x}\sum_{y'}T(y'\mid x')=T(y\mid x),
\]
so this process equals $T$.
\end{proof}

The following lemma is used three times: for classical processes (Lemma~\ref{lem:deterministic}), for discarding a system (Lemma~\ref{lem:condprepint}), and for projective measurements (Lemma~\ref{lem:commutant}). It says that if a reversible operation conditioned on the outcome can be applied equally before or after the measurement, then measuring again after retrodiction reproduces the outcome with certainty.

\begin{lemma}\label{lem:certain}
Let $M:A\to X$ be a process to a classical system $X$, $\rho$ an interior state of $A$ such that $p:=M\rho$ has full support, and $\hat M:=R_\rho(M)$. Suppose that for every pair $i\ne j$ in $X$ there are
\begin{enumerate}[label=(\roman*),nosep]
  \item a system $Z$ with an interior state $\nu$ such that $\rho\otimes\nu$ is interior,
  \item reversible processes $W_k$ of $Z$ ($k\in X$) with $W_i\zeta\ne W_j\zeta$ for some state $\zeta$, and
  \item reversible processes $U$ of $AZ$ and $U'$ of $XZ$ preserving $\rho\otimes\nu$ and $p\otimes\nu$, respectively, with
  \[
    (M\otimes\id_Z)\,U=U'\,(M\otimes\id_Z),\qquad U'(\delta_k\otimes\xi)=\delta_k\otimes W_k\xi\quad(\xi\in V_Z).
  \]
\end{enumerate}
Then $M\hat M=\id_X$.
\end{lemma}
\begin{proof}
Fix $i\ne j$ and $Z,\nu,U,U',W_k$ as above. By (R2), (R3), and (R4), with $R_\nu(\id_Z)=\id_Z$, the retrodiction of the left-hand side with prior $\rho\otimes\nu$ is $U^{-1}(\hat M\otimes\id_Z)$ and that of the right-hand side is $(\hat M\otimes\id_Z)U'^{-1}$. Hence $(\hat M\otimes\id_Z)U'=U(\hat M\otimes\id_Z)$, and the stochastic map $K:=M\hat M$ satisfies
\[
  (K\otimes\id_Z)\,U'=(M\otimes\id_Z)\,U\,(\hat M\otimes\id_Z)=U'\,(K\otimes\id_Z).
\]
Applying both sides to $\delta_i\otimes\zeta$ gives $\sum_kK(k\mid i)\,\delta_k\otimes W_i\zeta=\sum_kK(k\mid i)\,\delta_k\otimes W_k\zeta$, and comparing the components $\delta_j\otimes(\cdot)$ gives $K(j\mid i)=0$. Since this holds for all $i\ne j$, $K=\id_X$.
\end{proof}

\begin{lemma}\label{lem:deterministic}
Let $p$ be a full-support distribution on $X$, $\kappa:X\to Y$ a surjection, and $q:=\kappa p$. Then
\[
  R_p(\kappa)(x\mid y)=\begin{cases}p_x/q_y & (\kappa(x)=y),\\ 0 & (\kappa(x)\ne y).\end{cases}
\]
\end{lemma}
\begin{proof}
Let $\hat\kappa:=R_p(\kappa)$. We first show $\kappa\,\hat\kappa=\id_Y$ by Lemma~\ref{lem:certain} with $M:=\kappa$. For $y\ne y'$ let $Z$ be a classical bit with the uniform distribution, let $U$ flip the bit when $\kappa(x)=y$ and $U'$ flip it when the record is $y$, and let $W_y$ be the flip and $W_k:=\id$ for $k\ne y$. These are rewritings of classical records, hence reversible processes, and they preserve $p\otimes\nu$ and $q\otimes\nu$. Flipping the bit when $\kappa(x)=y$ and then applying $\kappa$ is the same as applying $\kappa$ and then flipping the bit when the record is $y$, so $(\kappa\otimes\id_Z)U=U'(\kappa\otimes\id_Z)$. Hence $\kappa\,\hat\kappa=\id_Y$, i.e., $\hat\kappa$ maps $y$ into the fiber $\kappa^{-1}(y)$.

By (R0), $\hat\kappa\,q=p$, i.e., $\sum_y\hat\kappa(x\mid y)\,q_y=p_x$. By what we have just shown, only the term $y=\kappa(x)$ survives on the left-hand side, so $\hat\kappa(x\mid\kappa(x))=p_x/q_{\kappa(x)}$.
\end{proof}

\begin{proposition}\label{prop:bayes}
For a full-support distribution $p$ and a stochastic map $T$, let $q:=Tp$. Then
\[
  q_y\,R_p(T)(x\mid y)=p_x\,T(y\mid x).
\]
\end{proposition}
\begin{proof}
We decompose a general stochastic map $T$ into deterministic maps and reduce to Lemma~\ref{lem:deterministic}.

Regard the support $\Gamma\subset X\times Y$ of the joint distribution $r_{xy}:=p_x\,T(y\mid x)$ as a classical system, and $r$ as a full-support distribution on it. Since $p$ and $q$ have full support, the projections $\kappa_X:\Gamma\to X$ and $\kappa_Y:\Gamma\to Y$ are surjective, they are processes by Lemma~\ref{lem:stochastic}, and they satisfy $\kappa_Xr=p$ and $\kappa_Yr=q$. Let $\hat\kappa_X:=R_r(\kappa_X)$ and $\hat\kappa_Y:=R_r(\kappa_Y)$. By Lemma~\ref{lem:deterministic}, $\hat\kappa_X:X\to\Gamma$ maps $x$ to $(x,y)$ with probability $r_{xy}/p_x=T(y\mid x)$. Hence
\[
  T=\kappa_Y\hat\kappa_X,\qquad\kappa_X\hat\kappa_X=\id_X.
\]

We apply the retrodiction rule to both sides of $\kappa_X\hat\kappa_X=\id_X$. Since $\hat\kappa_Xp=r$ by (R0), (R2) and (R4) give
\[
  \id_X=R_p(\id_X)=R_p(\hat\kappa_X)\,R_r(\kappa_X)=R_p(\hat\kappa_X)\,\hat\kappa_X.
\]
Applying this to $\delta_x$ shows that $R_p(\hat\kappa_X)$ sends the distribution $\hat\kappa_X\delta_x$ to the point distribution $\delta_x$. Since $\hat\kappa_X\delta_x$ has positive weight on every point of the fiber $\kappa_X^{-1}(x)$ and a point distribution is not a nontrivial convex combination of probability distributions, every point of the fiber is sent to $\delta_x$ by $R_p(\hat\kappa_X)$. That is, $R_p(\hat\kappa_X)=\kappa_X$.\footnote{This identity also follows immediately from (R1), but here we have shown it without (R1).}

Applying the retrodiction rule to $T=\kappa_Y\hat\kappa_X$ and using (R2) and $\hat\kappa_Xp=r$ gives
\[
  R_p(T)=R_p(\hat\kappa_X)\,R_r(\kappa_Y)=\kappa_X\,\hat\kappa_Y.
\]
By Lemma~\ref{lem:deterministic}, $\hat\kappa_Y$ maps $y$ to $(x,y)\in\Gamma$ with probability $r_{xy}/q_y$, so $R_p(T)(x\mid y)=r_{xy}/q_y=p_xT(y\mid x)/q_y$.
\end{proof}

Proposition~\ref{prop:bayes} answers affirmatively the question of whether the Bayes rule is the unique retrodiction rule in classical probability theory \cite[Question~2.14]{Parzygnat2024}.

\subsubsection{Retrodiction of effects}\label{ssec:J}

Retrodicting a measurement assigns to each outcome ``the part of the prior state corresponding to that outcome.'' In this subsection we show that this correspondence extends to a linear isomorphism $J_\rho:V_A^*\to V_A$. In quantum theory $J_\rho(e)=\rho^{1/2}e\rho^{1/2}$.

We first construct conditional preparations of interior states. A process from a classical system $X$ to $A$ is called a \emph{conditional preparation}. A family of states $(\omega_x)_{x\in X}$ is \emph{conditionally preparable} if $\delta_x\mapsto\omega_x$ is a process. Families of interior states are conditionally preparable, by retrodicting the process that discards $A$ and keeps only the record. General families are treated in Sec.~\ref{ssec:unrestricted}.

\begin{lemma}\label{lem:condprepint}
Every finite family $(\omega_x)_{x\in X}$ of interior states is conditionally preparable.
\end{lemma}
\begin{proof}
Let $p$ be the uniform distribution on $X$ and take the state
\[
  \eta:=\sum_xp_x\,\delta_x\otimes\omega_x\in\Omega_{XA}.
\]
By item~\ref{ax:classLT} of the framework, $V_{XA}=V_X\otimes V_A=\bigoplus_{x\in X}V_A$, and since product states $\delta_x\otimes\xi$ ($\xi\in C_A$) belong to $C_{XA}$, the full-dimensional cone $\bigoplus_xC_A$ is contained in $C_{XA}$. Each component $p_x\omega_x$ of $\eta$ is an interior point of $C_A$, so $\eta$ is an interior point of $\bigoplus_xC_A$ and hence of $C_{XA}$. The process $\pi:=\id_X\otimes u_A$ discarding $A$ satisfies $\pi\eta=p$, so $(\eta,\pi)\in\Dom$. Let $\hat\pi:=R_\eta(\pi):X\to XA$. We apply Lemma~\ref{lem:certain} to $M:=\pi$. For $x\ne x'$ let $Z$ be a classical bit with the uniform distribution $\nu$, let $U'$ flip the bit when the record of $X$ is $x$, and let $U$ be the parallel composition of $U'$ with $\id_A$; let $W_x$ be the flip and $W_k:=\id$ for $k\ne x$. They preserve $\eta\otimes\nu$ and $p\otimes\nu$, and since discarding $A$ does not touch the record, $(\pi\otimes\id_Z)U=U'(\pi\otimes\id_Z)$. By Lemma~\ref{lem:interior}, $\eta\otimes\nu$ is interior. Hence $\pi\hat\pi=\id_X$. By item~\ref{ax:classLT} of the framework, $\hat\pi\delta_x=\sum_{x'}\delta_{x'}\otimes\xi_{x'x}$ with $\xi_{x'x}\in C$, and $\pi\hat\pi\delta_x=\delta_x$ gives $u(\xi_{x'x})=0$, i.e., $\xi_{x'x}=0$, for $x'\ne x$.

Thus $\hat\pi\delta_x=\delta_x\otimes\xi_{xx}$. By (R0), $\hat\pi p=\eta$, and comparing components gives $\xi_{xx}=\omega_x$. Therefore, with the process $u_X\otimes\id_A$ discarding $X$, the process $(u_X\otimes\id_A)\,\hat\pi:X\to A$ gives $\delta_x\mapsto\omega_x$.
\end{proof}

Until the end of Stage I (Sec.~\ref{ssec:unrestricted}), we fix a system $A$ and drop the subscript $A$, writing subscripts only when other systems appear; $\rho$ always denotes an interior state of $A$.

We regard a measurement $M:A\to Y$ and a conditional preparation $P:X\to A$ as linear maps $V\to V_Y$ and $V_X\to V$; then $M^*:V_Y^*\to V^*$ maps the indicator $e_y$ of $y$ to the effect of outcome $y$. For a distribution $p$ on $X$ let $D_p:V_X^*\to V_X$ be the linear map $e_x\mapsto p_x\delta_x$. By the convention following Lemma~\ref{lem:positive}, $M\rho$ has full support.

\begin{proposition}\label{prop:J}
For each interior state $\rho$ there is a unique linear isomorphism $J_\rho:V^*\to V$ such that, for every measurement $M$ with $q:=M\rho$,
\begin{equation}
  R_\rho(M)\,D_q=J_\rho\,M^*,\label{eq:JM}
\end{equation}
i.e., $J_\rho(e)=q_y\,R_\rho(M)\delta_y$ for the effect $e$ of each outcome $y$ of $M$. Moreover, for every conditional preparation $P:X\to A$ and full-support distribution $p$ with $Pp=\rho$,
\begin{equation}
  R_p(P)\,J_\rho=D_p\,P^*,\qquad J_\rho^*\,R_p(P)^*=P\,D_p.\label{eq:JP}
\end{equation}
That is, the effects $h_x$ of the measurement $R_p(P)$ satisfy $J_\rho^*h_x=p_x\,P\delta_x$. Finally, $J_\rho u=J_\rho^*u=\rho$.
\end{proposition}
\begin{proof}
Let $P$ and $p$ be as above and $M$ a measurement with $q:=M\rho$. Then $MP$ is a stochastic map between classical systems with $MPp=q$, both of full support. By (R2), $R_p(MP)=R_p(P)R_\rho(M)$, and by Proposition~\ref{prop:bayes}, $R_p(MP)\,D_q=D_p\,(MP)^*$. Hence
\begin{equation}
  R_p(P)\,R_\rho(M)\,D_q=D_p\,P^*M^*.\label{eq:PM}
\end{equation}

Let $d:=\dim V$. The interior states form an open subset of the hyperplane $\{u=1\}$, so they contain the vertices $\omega_1,\dots,\omega_d$ of a $(d-1)$-simplex with barycenter $\rho$. These vertices are affinely independent and lie in a hyperplane not containing $0$, so they are linearly independent. By Lemma~\ref{lem:condprepint} there is a conditional preparation $P_0:X_0\to A$ with $X_0:=\{1,\dots,d\}$ and $P_0\delta_k=\omega_k$, and $P_0p_0=\rho$ for the uniform distribution $p_0$. Since $P_0$ is a linear isomorphism, so is $D_{p_0}P_0^*$. As $M$ varies, the effects $M^*e_y$ span $V^*$, so the images of the right-hand side of Eq.~\eqref{eq:PM} for $P=P_0$ span $V_{X_0}$. By the left-hand side they lie in the image of $R_{p_0}(P_0):V\to V_{X_0}$, so $R_{p_0}(P_0)$ is surjective and, as both spaces have dimension $d$, invertible. Let
\[
  J_\rho:=R_{p_0}(P_0)^{-1}D_{p_0}P_0^*,
\]
a linear isomorphism. Then Eq.~\eqref{eq:PM} for $P=P_0$ is Eq.~\eqref{eq:JM}, which determines $J_\rho$ uniquely since effects span $V^*$. Substituting Eq.~\eqref{eq:JM} into Eq.~\eqref{eq:PM} for general $P$ gives $R_p(P)J_\rho M^*=D_pP^*M^*$ for all $M$, hence the first identity of Eq.~\eqref{eq:JP}, and transposing gives the second. Finally, Eq.~\eqref{eq:JM} for the one-outcome measurement $u$ and (R0) give $J_\rho u=\rho$, and $u(J_\rho e)=q_y=e(\rho)$ for every effect $e$ gives $J_\rho^*u=\rho$.
\end{proof}

\begin{lemma}\label{lem:Jproduct}
\leavevmode
\begin{enumerate}[label=(\alph*),nosep]
  \item Suppose that one of the systems $A,B$ is classical or that (LT) holds. For interior states $\rho,\sigma$, $J_{\rho\otimes\sigma}=J_\rho\otimes J_\sigma$.
  \item For a full-support distribution $q$ on a classical system $X$ and the indicator $e_x$ of the point $x$, $J_q(e_x)=q_x\delta_x$.
\end{enumerate}
\end{lemma}
\begin{proof}
(a) By Lemma~\ref{lem:interior}, $\rho\otimes\sigma$ is an interior state. The parallel composition $M\otimes N$ of measurements $M=(e_x)_x$ and $N=(f_y)_y$ is the measurement with effects $e_x\otimes f_y$, and by (R3), $R_{\rho\otimes\sigma}(M\otimes N)=R_\rho(M)\otimes R_\sigma(N)$. By Eq.~\eqref{eq:JM},
\[
  J_{\rho\otimes\sigma}(e_x\otimes f_y)=e_x(\rho)f_y(\sigma)\,R_\rho(M)\delta_x\otimes R_\sigma(N)\delta_y=J_\rho(e_x)\otimes J_\sigma(f_y).
\]
Both sides are linear (Proposition~\ref{prop:J}), and products of effects span $V_{AB}^*=V_A^*\otimes V_B^*$ by (LT), or by item~\ref{ax:classLT} of the framework if one factor is classical, so $J_{\rho\otimes\sigma}=J_\rho\otimes J_\sigma$.

(b) The readout measurement is the identity process $\id_X$, and $R_q(\id_X)=\id_X$ by (R4). Hence, by Eq.~\eqref{eq:JM}, $J_q(e_x)=q_x\,R_q(\id_X)\delta_x=q_x\,\delta_x$.
\end{proof}

\subsubsection{Retrodiction formula}\label{ssec:RJ}

With $J_\rho$, the retrodiction of a general process can be written down explicitly.

\begin{proposition}\label{prop:RJ}
For $(\rho,T)\in\Dom$ and $\sigma:=T\rho$,
\[
  R_\rho(T)=J_\rho\,T^*J_\sigma^{-1}.
\]
\end{proposition}
\begin{proof}
Since $J_\sigma$ is invertible, it suffices to show $R_\rho(T)\,J_\sigma=J_\rho\,T^*$ on $V_B^*$. Both sides are linear, so it suffices to check the identity on effects $f\in E_B$, which span $V_B^*$. For $f=u_B$, the left-hand side equals $\rho$ by (R0), and so does the right-hand side since $T^*u_B=u_A$. For $f\ne0,u_B$ take the binary measurement $N:=(f,u_B-f)$. The first effect of the measurement $NT$ is $T^*f$, with probability $(T^*f)(\rho)=f(\sigma)$. By Eq.~\eqref{eq:JM} and (R2),
\[
  J_\rho(T^*f)=f(\sigma)\,R_\rho(NT)\,\delta_1=f(\sigma)\,R_\rho(T)\,R_\sigma(N)\,\delta_1=R_\rho(T)\,J_\sigma(f).
\]
\end{proof}

\subsubsection{Homogeneity}\label{ssec:homog}

In this subsection we show that $J_\sigma J_\rho^{-1}$ is an automorphism of the state cone for interior states $\rho,\sigma$. It maps $\rho$ to $\sigma$, and since positive scalar multiples are also automorphisms, homogeneity follows. To this end we first show that $J_\rho$ and $J_\rho^*$ map the closure $\overline{E}$ of the set of effects onto the same order interval $[0,\rho]_C$. As a consequence, their ``discrepancy'' $S_\rho=J_\rho(J_\rho^*)^{-1}$ is an automorphism of the state cone. The framework makes the state cone closed, but at this stage the set $E$ of effects may be a proper subset of its closure, so we work with $\overline{E}$; that $E$ itself is closed is shown in Proposition~\ref{prop:effects}.

\begin{proposition}\label{prop:interval}
$J_\rho\overline{E}=J_\rho^*\overline{E}=[0,\rho]_C$. Hence $S_\rho:=J_\rho(J_\rho^*)^{-1}$ belongs to $\Aut(C)$ and satisfies $S_\rho\rho=\rho$ and $u\circ S_\rho=u$. For classical systems $S_q=\id$. Under (LT), $S_{\rho\otimes\sigma}=S_\rho\otimes S_\sigma$ for interior states $\rho,\sigma$.
\end{proposition}
\begin{proof}
We prove the two inclusions $J_\rho\overline{E}\subset[0,\rho]_C\subset J_\rho^*\overline{E}$ and deduce equality from the equality of the volumes of the two ends.

For an effect $e$, $J_\rho e\in C$, and since $u-e$ is an effect or $0$, $\rho-J_\rho e=J_\rho(u-e)\in C$. Hence $J_\rho E\subset[0,\rho]_C$, and since the right-hand side is closed, $J_\rho\overline{E}\subset[0,\rho]_C$.

The interior of $[0,\rho]_C$ is $O:=\{\xi:\xi,\ \rho-\xi\in\inter C\}$. For $\xi\in O$, conditionally prepare the two interior states $\xi/u(\xi)$ and $(\rho-\xi)/u(\rho-\xi)$ by a process $P$ (Lemma~\ref{lem:condprepint}); then $Pp=\rho$ for $p:=(u(\xi),u(\rho-\xi))$, and Eq.~\eqref{eq:JP} gives $J_\rho^*h=\xi$ for the first effect $h$ of $R_p(P)$. Hence $O\subset J_\rho^*E$. A closed convex set with nonempty interior is the closure of its interior, so taking closures gives $[0,\rho]_C\subset J_\rho^*\overline{E}$.

$\overline{E}$ is the closure of a bounded convex set (the framework (c)) that contains $0$ and spans $V^*$, so it is a compact convex set with nonempty interior. With respect to dual bases, the matrix of $J_\rho^*$ is the transpose of that of $J_\rho$, so $|\det J_\rho|=|\det J_\rho^*|$ and $J_\rho\overline{E}$ and $J_\rho^*\overline{E}$ have the same volume. For compact convex sets $K\subsetneq L$ with nonempty interior, $L\setminus K$ contains an interior point of $L$, and since $K$ is closed it also contains a neighborhood of that point, so $L$ has strictly larger volume than $K$. Therefore both inclusions are equalities, and $J_\rho\overline{E}=J_\rho^*\overline{E}=[0,\rho]_C$.

The equality gives $S_\rho[0,\rho]_C=[0,\rho]_C$. Since $\rho$ is an interior point, every element of $C$ has a positive multiple in $[0,\rho]_C$, so $C=\cone[0,\rho]_C$. Hence $S_\rho C=C$, i.e., $S_\rho\in\Aut(C)$. Since $J_\rho^*u=\rho$ by Proposition~\ref{prop:J}, $S_\rho\rho=J_\rho u=\rho$. For $\xi\in V$ and $f:=(J_\rho^*)^{-1}\xi$,
\[
  u(S_\rho\xi)=u(J_\rho f)=f(J_\rho^*u)=f(\rho)=f(J_\rho u)=u(J_\rho^*f)=u(\xi).
\]
For classical systems, by Lemma~\ref{lem:Jproduct}(b), $J_q$ is the diagonal matrix $\mathrm{diag}(q)$ with respect to the standard basis $(\delta_x)_x$ and its dual basis $(e_x)_x$, so $J_q^*=J_q$ and $S_q=\id$. The last claim follows from Lemma~\ref{lem:Jproduct}(a) applied to $J$ and $J^*$.
\end{proof}

For an interior point $\xi$ of $C$ we write $J_\xi:=u(\xi)\,J_{\xi/u(\xi)}$ and $S_\xi:=J_\xi(J_\xi^*)^{-1}=S_{\xi/u(\xi)}$. By Proposition~\ref{prop:interval}, $J_\xi\overline{E}=J_\xi^*\overline{E}=[0,\xi]_C$ and $J_\xi u=J_\xi^*u=\xi$.

\begin{proposition}\label{prop:norestriction}
\leavevmode
\begin{enumerate}[label=(\alph*),nosep]
  \item $\overline{E}=[0,u]_{C^*}$. For every interior state $\sigma$, $J_\sigma(C^*)=J_\sigma^*(C^*)=C$.
  \item For interior states $\rho,\sigma$, $J_\sigma J_\rho^{-1}\in\Aut(C)$, and it maps $\rho$ to $\sigma$. In particular, $C$ is a homogeneous cone.
\end{enumerate}
\end{proposition}
\begin{proof}
Let $K:=\cone\overline{E}\subset C^*$. For an interior point $\xi$ of $C$, taking cones in $J_\xi\overline{E}=J_\xi^*\overline{E}=[0,\xi]_C$ gives $J_\xi K=J_\xi^*K=C$. In particular, $K=J_\xi^{-1}C$ is closed, and $u=J_\xi^{-1}\xi$ is an interior point of $K$.

We show that every boundary point $\zeta$ of $C$ admits a nonzero $e\in K$ with $e(\zeta)=0$. Fix an interior state $\rho$, and for $t>0$ let $\xi_t:=\zeta+t\rho$, an interior point, and $e_t:=J_{\xi_t}^{-1}(t\rho)$. Since $0\le t\rho\le\xi_t$, $e_t\in\overline{E}$, and $e_t(\xi_t)=e_t(J_{\xi_t}^*u)=u(J_{\xi_t}e_t)=t$. Moreover, $J_{\xi_t}(u-2e_t)=\zeta-t\rho\notin C$, since otherwise $\zeta=(\zeta-t\rho)+t\rho$ would be an interior point. Hence $u-2e_t\notin K$. Since $\overline{E}$ is compact, $e_{t_n}\to e\in\overline{E}$ for some sequence $t_n\downarrow0$. Then $e(\zeta)=\lim_ne_{t_n}(\xi_{t_n})=0$, and $e\ne0$, since otherwise $u-2e_{t_n}\to u$, which lies in the interior of $K$.

Now let $\chi\notin C$. The segment from $\rho$ to $\chi$ meets the boundary of $C$ at a point $\zeta=(1-s)\rho+s\chi$ with $0<s<1$. For $e$ as above, $e(\rho)>0$ since $e\in C^*\setminus\{0\}$, so $e(\chi)=-(1-s)e(\rho)/s<0$, and $\chi\notin K^*$. Hence $K^*\subset C$, and since $C\subset K^*$, $K^*=C$. As $K$ is a closed convex cone, $K=C^*$.

Finally, by Proposition~\ref{prop:interval}, $\overline{E}=J_\rho^{-1}[0,\rho]_C=\{e:e,\ u-e\in J_\rho^{-1}C=K\}=[0,u]_{C^*}$, and $J_\sigma C^*=J_\sigma^*C^*=C$ for every interior state $\sigma$. Hence $J_\sigma J_\rho^{-1}\in\Aut(C)$, and it maps $\rho$ to $\sigma$. Since positive scalar multiples are also automorphisms, $C$ is homogeneous.
\end{proof}

\subsubsection{Symmetric state cone}\label{ssec:sym}

For a locally compact group $G$ with left Haar measure $\mu$, the continuous homomorphism $\Delta:G\to\R_{>0}$ defined by $\mu(Bg)=\Delta(g)\,\mu(B)$ is called the \emph{modular function} of $G$, and $G$ is called \emph{unimodular} if $\Delta\equiv1$ \cite[\S2.4]{Folland2016}. The modular function has the following properties. For a compact subgroup $K$, $\Delta(K)$ is a compact subgroup of $\R_{>0}$ and hence equals $\{1\}$. For a continuous group automorphism $\theta$, $\mu\circ\theta$ is also a left Haar measure, so $\mu\circ\theta=c\mu$ with $c>0$ by uniqueness of Haar measure \cite[\S2.2]{Folland2016}, and $\Delta\circ\theta=\Delta$ follows.

In this subsection we show that the state cone is symmetric, using Vinberg's criterion below. The key is that the discrepancy $S_\rho$ between $J_\rho$ and $J_\rho^*$ lies in a compact stabilizer. We then deduce that the state cone is the positive cone of a Euclidean Jordan algebra.

\begin{fact}[Vinberg's criterion {\cite[\S2.4]{Benoist2008}}]\label{fact:vinberg}
A homogeneous cone $C$ is symmetric if and only if $\Aut(C)$ is unimodular.
\end{fact}

\begin{proposition}\label{prop:symcone}
For every system $A$, $C_A$ is a symmetric cone.
\end{proposition}
\begin{proof}
Since $C$ is homogeneous (Proposition~\ref{prop:norestriction}(b)), by Fact~\ref{fact:vinberg} it suffices to show that the modular function $\Delta$ of $G:=\Aut(C)$ is identically $1$. The idea is that the automorphism $\theta$ of $G$ below sends $g_\xi:=J_\xi J_\rho^{-1}$ to $g_\xi^{-1}$ up to factors in compact stabilizers; since $\Delta$ is invariant under $\theta$ and trivial on compact subgroups, this forces $\Delta(g_\sigma)=1$.

Fix an interior state $\rho$, and for $g\in G$ let
\[
  \theta(g):=J_\rho\,(g^{-1})^*\,J_\rho^{-1}.
\]
If $g\in\Aut(C)$, then $(g^{-1})^*\in\Aut(C^*)$, and $J_\rho$ maps $C^*$ onto $C$ by Proposition~\ref{prop:norestriction}(a), so $\theta(g)\in G$, and $\theta$ is a continuous homomorphism. Moreover, with $S_\rho=J_\rho(J_\rho^*)^{-1}$ we have $\theta^2(g)=S_\rho gS_\rho^{-1}$, and $S_\rho\in G$ by Proposition~\ref{prop:interval}, so $\theta$ is bijective. Hence $\theta$ is a continuous group automorphism. For an interior point $\xi$ of $C$ let $g_\xi:=J_\xi J_\rho^{-1}\in G$ (Proposition~\ref{prop:norestriction}(b)), which maps $\rho$ to $\xi$. Since $(g_\xi^{-1})^*=(J_\xi^*)^{-1}J_\rho^*$,
\[
  \theta(g_\xi)=J_\rho(J_\xi^*)^{-1}J_\rho^*J_\rho^{-1}=\bigl(J_\rho J_\xi^{-1}\bigr)\bigl(J_\xi(J_\xi^*)^{-1}\bigr)\bigl(J_\rho^*J_\rho^{-1}\bigr)=g_\xi^{-1}\,S_\xi\,S_\rho^{-1}.
\]

The stabilizer $G_\xi$ of an interior point $\xi$ preserves the bounded order interval $[-\xi,\xi]_C$ with nonempty interior, so it is a bounded closed subgroup, i.e., compact. By Proposition~\ref{prop:interval}, $S_\xi\in G_\xi$ and $S_\rho\in G_\rho$. The modular function equals $1$ on compact subgroups and $\Delta\circ\theta=\Delta$, so the formula above gives
\[
  \Delta(g_\xi)=\Delta(\theta(g_\xi))=\Delta(g_\xi)^{-1},
\]
i.e., $\Delta(g_\xi)=1$.

Finally, for $g\in G$ let $\xi:=g\rho$. Then $k:=g_\xi^{-1}g$ fixes $\rho$, i.e., $k\in G_\rho$, so $\Delta(g)=\Delta(g_\xi)\,\Delta(k)=1$.
\end{proof}

\begin{corollary}\label{cor:EJA}
For every system $A$ there are an EJA $\cA_A$ and a linear isomorphism $\iota_A:V_A\to\cA_A$ with $\iota_A(C_A)=\cA_{A,+}$ and $u_A=\tr\circ\iota_A$. Identifying effects with elements of $\cA_A$ via the trace inner product, $\overline{E_A}=[0,1]$.
\end{corollary}
\begin{proof}
By Proposition~\ref{prop:symcone} and Lemma~\ref{lem:unit} there are such $\cA_A$ and $\iota_A$. Since $\cA_{A,+}$ is self-dual, identifying effects with elements of $\cA_A$ via the trace inner product sends $C^*$ to $\cA_{A,+}$ and $u$ to $1$, and Proposition~\ref{prop:norestriction}(a) gives $\overline{E_A}=[0,1]$.
\end{proof}

Under the identification of Corollary~\ref{cor:EJA}, identify effects with elements of $\cA_A$ via the trace inner product as well, and regard $J_\rho$ and $J_\rho^*$ as linear maps on $\cA_A$. The polar decomposition of $J_\rho$, i.e., its decomposition into a positive definite part and a part preserving the inner product, can then be written in Jordan-algebraic terms.

\begin{proposition}\label{prop:polar}
For an interior state $\rho$ there is a unique Jordan automorphism $\Psi_\rho$ of $\cA_A$ with
\[
  J_\rho=Q_{\rho^{1/2}}\Psi_\rho.
\]
It satisfies $\Psi_\rho(\rho)=\rho$ and commutes with $Q_{\rho^{1/2}}$. In particular, $(J_\rho^*J_\rho)^{1/2}=Q_{\rho^{1/2}}$, so the formula above is the polar decomposition of $J_\rho$. Moreover, $S_\rho=\Psi_\rho^2$.
\end{proposition}
\begin{proof}
Let $\Psi_\rho:=Q_{\rho^{1/2}}^{-1}J_\rho$; we show that it is a Jordan automorphism. Both $J_\rho$ and $Q_{\rho^{1/2}}$ are automorphisms of the positive cone $\cA_{A,+}$. For $J_\rho$ this is Proposition~\ref{prop:norestriction}(a), since under the identification of Corollary~\ref{cor:EJA} both the effect cone $C^*$ and the state cone $C$ correspond to $\cA_{A,+}$. For $Q_{\rho^{1/2}}$ this is Fact~\ref{fact:EJA}(v). Hence $\Psi_\rho$ is also an automorphism of $\cA_{A,+}$. Since $u$ corresponds to $1$, Proposition~\ref{prop:J} gives $J_\rho1=\rho$, and $Q_{\rho^{1/2}}1=\rho$, so $\Psi_\rho1=1$. Therefore $\Psi_\rho$ is a Jordan automorphism. Uniqueness follows from the invertibility of $Q_{\rho^{1/2}}$.

Next we show that $\Psi_\rho$ fixes $\rho$. Since $\Psi_\rho$ preserves the inner product, $\Psi_\rho^*=\Psi_\rho^{-1}$, and since $Q_{\rho^{1/2}}$ is self-adjoint, $J_\rho^*=\Psi_\rho^{-1}Q_{\rho^{1/2}}$. Substituting into $J_\rho^*1=\rho$ from Proposition~\ref{prop:J} gives $\Psi_\rho^{-1}(\rho)=\rho$, i.e., $\Psi_\rho(\rho)=\rho$. Since $\Psi_\rho$ also fixes $\rho^{1/2}$, $\Psi_\rho Q_{\rho^{1/2}}\Psi_\rho^{-1}=Q_{\Psi_\rho(\rho^{1/2})}=Q_{\rho^{1/2}}$.

Finally we show the remaining formulas. By commutativity, $J_\rho^*J_\rho=\Psi_\rho^{-1}Q_{\rho^{1/2}}^2\Psi_\rho=Q_{\rho^{1/2}}^2$. By Fact~\ref{fact:EJA}(v), $Q_{\rho^{1/2}}=Q_{\rho^{1/4}}^2$ is a positive definite self-adjoint operator, so $(J_\rho^*J_\rho)^{1/2}=Q_{\rho^{1/2}}$. Moreover, $(J_\rho^*)^{-1}=Q_{\rho^{1/2}}^{-1}\Psi_\rho$, so $S_\rho=Q_{\rho^{1/2}}\Psi_\rho Q_{\rho^{1/2}}^{-1}\Psi_\rho=\Psi_\rho^2$.
\end{proof}

If the rule also satisfies (R1) and depends continuously on the prior, then $\Psi_\rho=\id$. Since this uses (R1), we prove it in Sec.~\ref{sec:noLT} as Proposition~\ref{prop:EJApetz}.

\subsubsection{Unrestricted effects}\label{ssec:unrestricted}

With the retrodiction rule, a branch of a probabilistic operation, i.e., the part obtained by postselection, can be extracted as a deterministic process. This allows us to conditionally prepare arbitrary families of states and to realize all effects and measurements.

\begin{lemma}\label{lem:branch}
For a process $F:A\to XB$, write $F_x$ for the branch of outcome $x$ ($F(\xi)=\sum_x\delta_x\otimes F_x(\xi)$). Let $\rho\in\Omega_A^\circ$, $\sigma\in\Omega_B^\circ$, $q$ a full-support distribution, and $\Phi:V_A\to V_B$ a linear map with $u_B\circ\Phi=u_A$. If, for some outcome $x$,
\[
  F(\rho)=q\otimes\sigma,\qquad F_x=q_x\,\Phi,
\]
then $S_\sigma\Phi S_\rho^{-1}$ is a process.
\end{lemma}
\begin{proof}
By Lemma~\ref{lem:interior}, $q\otimes\sigma$ is an interior state, so $(\rho,F)\in\Dom$. For $\zeta\in V_B$ let
\[
  \hat F(\zeta):=R_\rho(F)(\delta_x\otimes\zeta).
\]
Then $\hat F:B\to A$ is the process ``prepare the record $\delta_x$ and apply $R_\rho(F)$.'' By Proposition~\ref{prop:RJ}, $R_\rho(F)\,J_{q\otimes\sigma}=J_\rho\,F^*$; evaluate this on $e_x\otimes f$ ($f\in V_B^*$). On the left-hand side, $J_{q\otimes\sigma}(e_x\otimes f)=q_x\,\delta_x\otimes J_\sigma f$ by Lemma~\ref{lem:Jproduct}, giving $q_x\hat F(J_\sigma f)$. On the right-hand side, $F^*(e_x\otimes f)=f\circ F_x=q_x\,\Phi^*f$, giving $q_xJ_\rho\Phi^*f$. Dividing by $q_x>0$,
\[
  \hat F\,J_\sigma=J_\rho\,\Phi^*.
\]
Substituting the unit effect $u_B$ and using $J_\sigma u_B=\sigma$ and $\Phi^*u_B=u_A$ gives $\hat F\sigma=J_\rho u_A=\rho$.

Since $\rho$ is an interior state, $(\sigma,\hat F)\in\Dom$, and Proposition~\ref{prop:RJ} gives $R_\sigma(\hat F)\,J_\rho=J_\sigma\,\hat F^*$. Transposing the identity above gives $J_\sigma^*\hat F^*=\Phi J_\rho^*$, i.e., $\hat F^*=(J_\sigma^*)^{-1}\Phi J_\rho^*$, so
\[
  R_\sigma(\hat F)=J_\sigma(J_\sigma^*)^{-1}\,\Phi\,J_\rho^*J_\rho^{-1}=S_\sigma\,\Phi\,S_\rho^{-1}.
\]
The left-hand side is a process, which proves the claim.
\end{proof}

\begin{proposition}\label{prop:condprep}
Every finite family of states $(\omega_x)_{x\in X}$ is conditionally preparable.
\end{proposition}
\begin{proof}
We first treat the case where the average $\sigma:=n^{-1}\sum_x\omega_x$ with $n:=|X|$ is an interior state, and reduce the general case to it at the end. Identify $X$ with $\mathbb Z/n$ and let $p$ be the uniform distribution.

Let $\tilde\omega_x:=S_\sigma^{-1}\omega_x$. By Proposition~\ref{prop:interval}, $S_\sigma^{-1}\in\Aut(C)$ preserves $u$, so $\tilde\omega_x$ is a state, and $n^{-1}\sum_x\tilde\omega_x=\sigma$ since $S_\sigma\sigma=\sigma$. Let $P':V_X\to V_A$ be the linear map determined by $P'\delta_x:=\tilde\omega_x$.

Take a copy $X'$ of $X$ and prepare the state $n^{-1}\sum_y\delta_y\otimes\tilde\omega_y$ of $X'A$. Replacing the input record $x$ and the record $y$ of $X'$ by the single record $x-y$ gives a process $F:X\to XA$ with
\[
  F(\delta_x)=\frac1n\sum_y\delta_{x-y}\otimes\tilde\omega_y.
\]
Then $F(p)=p\otimes\sigma$, and the branch of the record $0$ is $F_0=n^{-1}P'$. Since $u_A\circ P'=u_X$, Lemma~\ref{lem:branch} applies with $\rho=p$ and $\Phi=P'$, and $S_\sigma P'S_p^{-1}$ is a process. For classical systems $S_p=\id$ (Proposition~\ref{prop:interval}), so this process is $\delta_x\mapsto S_\sigma\tilde\omega_x=\omega_x$.

Take an interior state $\omega_*$ and consider the family $(\omega_x)_{x\in X\cup\{*\}}$. Its average is a positive multiple of an interior state plus an element of $C$, hence an interior state. By the case above this family is conditionally preparable, and precomposing with the rewriting by the inclusion $X\to X\cup\{*\}$ gives the claim.
\end{proof}

\begin{proposition}\label{prop:effects}
$E_A=[0,1]$, and every finite family $(e_x)_{x\in X}\subset\cA_{A,+}$ summing to $1$ is a measurement.
\end{proposition}
\begin{proof}
We first show the second claim. Zero effects $e_x$ can be added afterwards by rewriting the outcomes of the remaining measurement, so assume $e_x\ne0$ for all $x$. Let $\rho_x:=J_\rho^*e_x$. By Proposition~\ref{prop:norestriction}(a), $\rho_x\in C$, and by Proposition~\ref{prop:J}, $\sum_x\rho_x=J_\rho^*u=\rho$ and $p_x:=u(\rho_x)=e_x(J_\rho u)=e_x(\rho)>0$. By Proposition~\ref{prop:condprep} there is a process $P$ preparing $P\delta_x:=\rho_x/p_x$, and $Pp=\rho$. For the effects $h_x$ of the measurement $R_p(P)$, Eq.~\eqref{eq:JP} gives $J_\rho^*h_x=\rho_x=J_\rho^*e_x$, and since $J_\rho^*$ is injective, $h_x=e_x$. Hence $(e_x)_x$ is the measurement $R_p(P)$.

Applying this to $(e,1-e)$ for $e\in[0,1]$ gives $[0,1]\subset E$, and $E\subset\overline{E}=[0,1]$ by Corollary~\ref{cor:EJA}. Hence $E_A=[0,1]$.
\end{proof}

\begin{proof}[Proof of Theorem~\ref{thm:stage1}]
(a) is Corollary~\ref{cor:EJA}, (b) is Proposition~\ref{prop:effects}, and (c) follows from Propositions~\ref{prop:RJ} and \ref{prop:polar}.
\end{proof}

\subsection{Stage II: Composite systems}\label{ssec:stage2}

We now use local tomography to determine the types of systems and the cones of their composites. This stage does not use retrodiction.

For closed, pointed, generating cones $K_1,K_2$, let $K_1\otimes_{\min}K_2$ be the cone generated by the products $a_1\otimes a_2$ ($a_i\in K_i$), and $K_1\otimes_{\max}K_2:=(K_1^*\otimes_{\min}K_2^*)^*$.

\begin{theorem}\label{thm:composite}
Consider an OPT satisfying the framework and Postulate~\ref{ax:LT} in which the state cone $C_A$ of every system $A$, including composite systems, is a symmetric cone, and $C_{AB}\subset C_A\otimes_{\max}C_B$ for all systems $A,B$. Then the following hold.
\begin{enumerate}[label=(\alph*),nosep]
  \item (Existence of isomorphisms) For every system $A$ one can choose a von Neumann algebra $\M_A=\bigoplus_kM_{n_k}(\C)$ and a linear isomorphism $\iota_A:V_A\to\M_{A,{\rm sa}}$ with $\iota_A(C_A)=\M_{A,+}$ and $u_A=\tr\circ\iota_A$ such that $(\iota_A\otimes\iota_B)(C_{AB})=(\M_A\otimes\M_B)_+$ for all systems $A,B$. Moreover, $\iota_BT\iota_A^{-1}$ is CPTP for every process $T:A\to B$, and the comparison map $m_{A,B}:=\iota_{AB}(\iota_A\otimes\iota_B)^{-1}$ is a $*$-isomorphism from $\M_A\otimes\M_B$ to $\M_{AB}$.
  \item (Uniqueness of isomorphisms) Let $\iota'_A:V_A\to\M'_{A,{\rm sa}}$ also satisfy (a), and let $h_A:=\iota'_A\iota_A^{-1}$. Then either $h_A$ is a $*$-isomorphism for all systems, or $h_A$ is a $*$-anti-isomorphism for all systems.
\end{enumerate}
\end{theorem}
Earlier results derived complex matrix algebras from local tomography, starting with Hanche-Olsen's theorem \cite{HancheOlsen1985}, under additional assumptions such as the existence of a qubit \cite{Barnum2014a}, irreducibility of systems \cite{Barnum2023}, or a structure of products on composites \cite{vandeWetering2019,Niestegge2020}. Theorem~\ref{thm:composite} assumes none of them.

Part~(b) gives uniqueness up to monoidal natural isomorphism and simultaneous transposition on all systems. Indeed, after composing all $\iota'_A$ with transposition if necessary, the maps $h_A$ are $*$-isomorphisms. With $m'_{A,B}:=\iota'_{AB}(\iota'_A\otimes\iota'_B)^{-1}$, the definitions give
\[
  h_B(\iota_BT\iota_A^{-1})=(\iota'_BT(\iota'_A)^{-1})h_A,
  \qquad h_{AB}\,m_{A,B}=m'_{A,B}(h_A\otimes h_B).
\]
These identities express naturality and compatibility with tensor products, respectively.

The inclusion $C_{AB}\subset C_A\otimes_{\max}C_B$ holds if the closure of the effects is $[0,u_A]_{C_A^*}$ for every system. Indeed, products of elements of $[0,u_A]_{C_A^*}$ are limits of products of effects and hence nonnegative on states of composite systems, and $[0,u_A]_{C_A^*}$ generates the cone $C_A^*$.

Lemma~\ref{lem:block} through Proposition~\ref{prop:unique} prove Theorem~\ref{thm:composite}.

\subsubsection{Block decomposition}\label{ssec:block}

By Lemma~\ref{lem:unit}, for each system $A$ we take an EJA $\cA_A=\bigoplus_k\cA_{A,k}$ that is the direct sum of simple summands $\cA_{A,k}$, and an isomorphism $\iota_A$ with $\iota_A(C_A)=\cA_{A,+}$ and $u_A=\tr\circ\iota_A$, and identify $V_A$ with $\cA_A$. Effects are identified with elements of $\cA_A$ via the trace inner product. We call the simple summand $\cA_{A,k}$ block $k$ of the system $A$, use $A_k$ as a label for this block, and write $r_k$ and $d_k$ for its rank and dimension. For blocks of a system $B$ we use the index $l$ and write $r_l$ and $d_l$ for their ranks and dimensions.

\begin{fact}[{\cite[Lemma~69]{Barnum2023}}]\label{fact:product}
Let $K_1,K_2$ be closed, pointed, generating cones and $K$ a cone with $K_1\otimes_{\min}K_2\subset K\subset K_1\otimes_{\max}K_2$. If $a_1$ and $a_2$ lie on extreme rays of $K_1$ and $K_2$, then $a_1\otimes a_2$ lies on an extreme ray of $K$. Since $K_1^*\otimes_{\min}K_2^*\subset K^*\subset K_1^*\otimes_{\max}K_2^*$, the same holds for the dual cones.
\end{fact}

\begin{lemma}\label{lem:block}
For systems $A,B$, let $m_{A,B}:=\iota_{AB}(\iota_A\otimes\iota_B)^{-1}:\cA_A\otimes\cA_B\to\cA_{AB}$ be the comparison map.
\begin{enumerate}[label=(\alph*),nosep]
  \item For primitive idempotents $c\in\cA_A$ and $c'\in\cA_B$, $m_{A,B}(c\otimes c')$ is a primitive idempotent. For all $a,a'\in\cA_A$ and $b,b'\in\cA_B$,
  \begin{equation}
    \langle m_{A,B}(a\otimes b),m_{A,B}(a'\otimes b')\rangle=\langle a,a'\rangle\langle b,b'\rangle,\label{eq:productinner}
  \end{equation}
  and $m_{A,B}(1_A\otimes1_B)=1_{AB}$.
  \item $\cA_{AB}$ is the direct sum of the ideals $\cA_{AB,kl}:=m_{A,B}(\cA_{A,k}\otimes\cA_{B,l})$, and each $\cA_{AB,kl}$ is a simple EJA of rank $r_kr_l$ and dimension $d_kd_l$.
\end{enumerate}
\end{lemma}
\begin{proof}
(a) Products of states are states by the framework (a), so $C_A\otimes_{\min}C_B\subset C_{AB}$, and $C_{AB}\subset C_A\otimes_{\max}C_B$ by hypothesis. Primitive idempotents $c,c'$ lie on extreme rays of $C_A,C_B$, so by Fact~\ref{fact:product} $m_{A,B}(c\otimes c')$ lies on an extreme ray of $\cA_{AB,+}$; since its trace is $u_{AB}(c\otimes c')=1$, it is a primitive idempotent (Fact~\ref{fact:EJA}(iii)).

Next consider the product functional $\langle c,\cdot\rangle\otimes\langle c',\cdot\rangle$. Since $\cA_{A,+}$ is self-dual, $\langle c,\cdot\rangle$ lies on an extreme ray of $C_A^*$, and by the dual version of Fact~\ref{fact:product} this product functional lies on an extreme ray of $C_{AB}^*$. The corresponding element of $\cA_{AB}$ lies on an extreme ray of $\cA_{AB,+}$, so it can be written as $\lambda\tilde c$ with $\tilde c$ a primitive idempotent and $\lambda>0$. Since $u_A-\langle c,\cdot\rangle\in C_A^*$ and $u_B-\langle c',\cdot\rangle\in C_B^*$, and $C_{AB}\subset C_A\otimes_{\max}C_B$, the product functional is at most $u_A\otimes u_B=u_{AB}$, so $\lambda\tilde c\le1_{AB}$, i.e., $\lambda\le1$. The value of this functional on the state $c\otimes c'$ is $\langle c,c\rangle\langle c',c'\rangle=1$, so $\lambda\langle\tilde c,m_{A,B}(c\otimes c')\rangle=1$. By Fact~\ref{fact:EJA}(iii), $\langle\tilde c,m_{A,B}(c\otimes c')\rangle\le1$, so $\lambda=1$, and the equality condition gives $\tilde c=m_{A,B}(c\otimes c')$. That is, $m_{A,B}(c\otimes c')$ represents the product functional $\langle c,\cdot\rangle\otimes\langle c',\cdot\rangle$. Evaluating it on the state $d\otimes d'$ for primitive idempotents $d,d'$ gives Eq.~\eqref{eq:productinner} for primitive idempotents, and since primitive idempotents span $\cA_A$ and $\cA_B$, it holds in general. In the same way, $m_{A,B}(a\otimes b)$ represents $\langle a,\cdot\rangle\otimes\langle b,\cdot\rangle$, since products of states span $V_{AB}$; for $a=1_A$, $b=1_B$ this is $u_{AB}$, so $m_{A,B}(1_A\otimes1_B)=1_{AB}$.

(b) Since $V_{AB}=V_A\otimes V_B$, $\cA_{AB}$ is the direct sum of the subspaces $\cA_{AB,kl}$, and they are mutually orthogonal by Eq.~\eqref{eq:productinner}. We show that $\cA_{AB,kl}\circ\cA_{AB,k'l'}=0$ for $(k,l)\ne(k',l')$. These spaces are spanned by the idempotents $e:=m_{A,B}(c_1\otimes c'_1)$ and $e':=m_{A,B}(c_2\otimes c'_2)$ with primitive idempotents $c_1,c_2,c'_1,c'_2$ of the respective blocks, and $\langle e,e'\rangle=0$. By Fact~\ref{fact:EJA}(vi) applied to $1-e$, the face $\{\xi\ge0:\langle e,\xi\rangle=0\}$ is the positive cone of $\cA_{AB}(1-e)$. Since $e'$ lies in it, $(1-e)\circ e'=e'$, i.e., $e\circ e'=0$. Hence for $a,b\in\cA_{AB,kl}$ and $a'\in\cA_{AB,k'l'}$, $\langle a\circ b,a'\rangle=\langle a,b\circ a'\rangle=0$ (Fact~\ref{fact:EJA}(i)), so $a\circ b\in\cA_{AB,kl}$. Thus each $\cA_{AB,kl}$ is an ideal, and $\cA_{AB}=\bigoplus_{k,l}\cA_{AB,kl}$ as EJAs.

For Jordan frames $(c_i)_i$ of $\cA_{A,k}$ and $(c'_j)_j$ of $\cA_{B,l}$, the $m_{A,B}(c_i\otimes c'_j)$ are mutually orthogonal primitive idempotents by (a), and their sum $m_{A,B}(1_k\otimes1_l)$ is the component of $m_{A,B}(1_A\otimes1_B)=1_{AB}$ in $\cA_{AB,kl}$, i.e., the unit of $\cA_{AB,kl}$. Hence they form a Jordan frame of $\cA_{AB,kl}$, whose rank is $r_kr_l$, and its dimension is $d_kd_l$. To prove that $\cA_{AB,kl}$ is simple, note that each $m_{A,B}(c\otimes c')$ with primitive idempotents $c,c'$ of the blocks $k,l$ belongs to exactly one simple summand of $\cA_{AB,kl}$ (Fact~\ref{fact:EJA}(iv)). The map $(c,c')\mapsto m_{A,B}(c\otimes c')$ is continuous and the primitive idempotents of each block form a connected set, so all these images belong to one simple summand. They span $\cA_{AB,kl}$, so $\cA_{AB,kl}$ is simple.
\end{proof}

\subsubsection{Complex type}\label{ssec:complex}

\begin{lemma}\label{lem:rankdim}
A simple EJA of rank $r$ and dimension $d$ is isomorphic to $\Herm_r(\C)$ if and only if $d=r^2$. If $r\ge4$, then $1/2<d/r^2<2$.
\end{lemma}
\begin{proof}
This follows from Table~\ref{tab:simple}.
\end{proof}

\begin{proposition}\label{prop:complex}
$\cA_{A,k}\cong\Herm_{r_k}(\C)$ for every block of every system $A$.
\end{proposition}
\begin{proof}
If $r_k=1$, then $\cA_{A,k}\cong\R\cong\Herm_1(\C)$. Let $r_k\ge2$. Applying Lemma~\ref{lem:block}(b) repeatedly to $A$ and the composites $AA$, $AAA$, \dots, the composite of $j$ copies of $A$ has a simple summand of rank $r_k^j$ and dimension $d_k^j$ for every $j\ge1$. For $j\ge2$, $r_k^j\ge4$, so Lemma~\ref{lem:rankdim} gives $1/2<(d_k/r_k^2)^j<2$ for all $j\ge2$. Hence $d_k=r_k^2$, and $\cA_{A,k}\cong\Herm_{r_k}(\C)$ by Lemma~\ref{lem:rankdim}.
\end{proof}
\subsubsection{Bipartite standard form}\label{ssec:bipartite}

By Proposition~\ref{prop:complex}, writing $n_k:=r_k$ for the size of block $A_k$, there are $\M_A:=\bigoplus_kM_{n_k}(\C)$ and $\iota_A:V_A\to\M_{A,{\rm sa}}$ with $\iota_A(C_A)=\M_{A,+}$ and $u_A=\tr\circ\iota_A$. We choose them for all systems, including composites, and take $\iota_X=\id$ for classical systems $X$. We write $\M_{A,k}:=M_{n_k}(\C)$ for block $k$ of $\M_A$ and $m_l$ for the sizes of the blocks of a system $B$. For systems $A,B$ the comparison map is now
\[
  m_{A,B}:=\iota_{AB}(\iota_A\otimes\iota_B)^{-1}:\ (\M_A\otimes\M_B)_{\rm sa}\to\M_{AB,{\rm sa}}.
\]
We extend this map, and the other real-linear maps between self-adjoint parts below, complex-linearly. By Lemma~\ref{lem:block} applied to these $\iota_A$, $m_{A,B}$ maps each $\M_{A,k}\otimes\M_{B,l}$ onto a block of $\M_{AB}$, distinct blocks for distinct $(k,l)$, maps products of rank-one projections to rank-one projections, and satisfies $\tr\bigl(m_{A,B}(x\otimes y)\,m_{A,B}(x'\otimes y')\bigr)=\tr(xx')\tr(yy')$ and $m_{A,B}(1\otimes1)=1$. We write $\Theta$ for the transposition map of matrices.

\begin{fact}[Wigner's theorem \cite{Bargmann1964}]\label{fact:wigner}
Let $\mathcal P(\C^n)$ denote the set of rank-one projections on $\C^n$. If a map $\mathcal W:\mathcal P(\C^n)\to\mathcal P(\C^N)$ satisfies $\tr(\mathcal W(c)\mathcal W(c'))=\tr(cc')$ for all $c,c'\in\mathcal P(\C^n)$, then there is a linear isometry $V:\C^n\to\C^N$ such that $\mathcal W$ is the restriction of $\Ad_V$ or of $\Ad_V\circ\Theta$ to $\mathcal P(\C^n)$.
\end{fact}

In particular, a Jordan isomorphism $h$ from $\Herm_n(\C)$ onto $\Herm(\mathcal H)$ for an $n$-dimensional Hilbert space $\mathcal H$ maps rank-one projections to rank-one projections and preserves $\tr(cc')$, so $h=\Ad_V$ or $h=\Ad_V\circ\Theta$ with a unitary $V:\C^n\to \mathcal H$. Its complex-linear extension then satisfies $h(ab)=h(a)h(b)$ or $h(ab)=h(b)h(a)$ for all $a,b\in M_n(\C)$, respectively.

For a block $k$ of $A$ and a block $l$ of $B$, let $L$ be the restriction of $m_{A,B}$ to $\M_{A,k}\otimes\M_{B,l}$, a linear isomorphism onto a block $M_{n_km_l}(\C)$ of $\M_{AB}$, and define the \emph{local embeddings}
\[
  j_A(x):=L(x\otimes1),\qquad j_B(y):=L(1\otimes y)\qquad(x\in\M_{A,k},\ y\in\M_{B,l}).
\]
We say that a linear map $j$ between matrix algebras \emph{preserves products} if $j(aa')=j(a)j(a')$ for all $a,a'$, and \emph{reverses products} if $j(aa')=j(a')j(a)$ for all $a,a'$.

\begin{proposition}\label{prop:bipartite}
For each pair of blocks $(k,l)$ of systems $A,B$, the images of $j_A$ and $j_B$ commute and
\[
  L(a\otimes b)=j_A(a)\,j_B(b).
\]
Each of $j_A$ and $j_B$ is injective, unital, preserves the adjoint, and either preserves or reverses products. If its domain has size at least $2$, exactly one of the two holds.
\end{proposition}
\begin{proof}
Take rank-one projections $c$ of $\M_{A,k}$ and $c'$ of $\M_{B,l}$, and extend them to resolutions $(c_i)_{i=1}^{n_k}$ and $(c'_j)_{j=1}^{m_l}$ of the identity by rank-one projections, with $c_1=c$, $c'_1=c'$. The $L(c_i\otimes c'_j)$ are rank-one projections, mutually orthogonal since $\tr(L(c_i\otimes c'_j)L(c_{i'}\otimes c'_{j'}))=\delta_{ii'}\delta_{jj'}$, and they sum to $L(1\otimes1)=1$. Hence the row sums $j_A(c_i)=\sum_jL(c_i\otimes c'_j)$ and the column sums $j_B(c'_j)=\sum_iL(c_i\otimes c'_j)$ are projections that commute, and $j_A(c)\,j_B(c')=L(c\otimes c')$. Since rank-one projections span, this gives the first claim. For $a=\sum_i\lambda_ic_i\in\Herm_{n_k}(\C)$, the $j_A(c_i)$ are mutually orthogonal projections, so $j_A(a^2)=j_A(a)^2$; that is, $j_A$ is a Jordan homomorphism on $\Herm_{n_k}(\C)$.

Fix one rank-one projection $c'$ and let $\Pi:=j_B(c')$, a projection of rank $n_k$ by the column sum above. Since $j_A(a)$ commutes with $\Pi$, its range $\mathcal H:=\Pi\C^{n_km_l}$ is invariant under all $j_A(a)$. The map $a\mapsto j_A(a)|_\mathcal H$ from $\Herm_{n_k}(\C)$ to $\Herm(\mathcal H)$ is a Jordan homomorphism, injective since $j_A(a)\Pi=L(a\otimes c')$, and hence bijective, since both spaces have real dimension $n_k^2$. By the remark after Fact~\ref{fact:wigner}, $a\mapsto j_A(a)|_\mathcal H$ preserves products or reverses products. In the former case let $\Delta:=j_A(a_1a_2)-j_A(a_1)j_A(a_2)$, and in the latter $\Delta:=j_A(a_1a_2)-j_A(a_2)j_A(a_1)$, for $a_1,a_2\in\M_{A,k}$. Then $\Delta$ vanishes on $\mathcal H$ and commutes with every $j_B(b)$. For a nonzero vector $\psi\in \mathcal H$, the vectors $j_B(b)j_A(a)\psi=L(a\otimes b)\psi$ span $\C^{n_km_l}$ since $L$ is onto $M_{n_km_l}(\C)$, and $j_A(a)\psi\in \mathcal H$, so $\Delta j_B(b)j_A(a)\psi=j_B(b)\Delta j_A(a)\psi=0$. Hence $\Delta=0$, and $j_A$ preserves or reverses products on all of $\M_{A,k}$. It is injective since $L$ is, unital since $L(1\otimes1)=1$, and preserves the adjoint since it maps $\Herm_{n_k}(\C)$ into self-adjoint matrices. If $n_k\ge2$, it cannot do both, since $\M_{A,k}$ is not commutative. Exchanging the roles of $A$ and $B$ gives the claims for $j_B$.
\end{proof}

\subsubsection{Standard composites}\label{ssec:standard}

In this subsection we transpose some blocks so that all local embeddings preserve products. Then each $L$ is a $*$-isomorphism, and all composites take the standard form simultaneously. We first record the form of the maps between our matrix algebras that preserve the cones and the trace.

\begin{lemma}\label{lem:coneiso}
Let $h:\M_{\rm sa}\to\M'_{\rm sa}$ be a linear isomorphism between the self-adjoint parts of finite-dimensional von Neumann algebras with $h(\M_+)=\M'_+$ and $\tr\circ h=\tr$. Then $h$ maps each block of $\M$ onto a block of $\M'$ of the same size, and on each block it preserves or reverses products.
\end{lemma}
\begin{proof}
The adjoint $h^\dagger$ with respect to the trace inner products maps $\M'_+$ onto $\M_+$ by self-duality of the positive cones, and maps the unit to the unit since $h$ preserves the trace. An isomorphism of positive cones preserving the unit is a Jordan isomorphism \cite[Theorem~2.80]{Alfsen2003}, so $h^\dagger$ is a Jordan isomorphism and preserves the inner product. Hence $h=(h^\dagger)^{-1}$ is also a Jordan isomorphism. It maps simple summands onto simple summands, and on each block the remark after Fact~\ref{fact:wigner} applies.
\end{proof}

For a block $A_k$ of size at least $2$ of a system $A$ and a block $D$ of a composite into which $A_k$ is embedded by a local embedding $j$, we write $\epsilon(A_k,D):=+1$ if $j$ preserves products and $\epsilon(A_k,D):=-1$ if it reverses products. For a block $B_l$ of a system $B$, we write $A_kB_l$ for the block of $AB$ onto which $L$ maps $\M_{A,k}\otimes\M_{B,l}$; it has size at least $2$. A composition of maps that preserve or reverse products preserves or reverses products, and its sign is the product of the signs.

\begin{lemma}\label{lem:signs}
Suppose that some system $Q$ has a block $Q_1$ of size at least $2$, and for every block $A_k$ of size at least $2$ of every system let $t_{A_k}:=\epsilon(A_k,A_kQ_1)\,\epsilon(Q_1,A_kQ_1)$, where $A_kQ_1$ is a block of $AQ$ and the two factors are distinguished also when $A=Q$. Then $\epsilon(A_k,A_kB_l)=t_{A_k}\,t_{A_kB_l}$ for every block $A_k$ of size at least $2$ of a system $A$ and every block $B_l$ of a system $B$.
\end{lemma}
\begin{proof}
Consider the block $(A_kB_l)Q_1$ of $(AB)Q$. The reversible process that regroups $(AQ)B$ into $(AB)Q$ (the framework (a)) gives, in our coordinates, a map $\Sigma$ satisfying the hypotheses of Lemma~\ref{lem:coneiso}, which maps the block $(A_kQ_1)B_l$ of $(AQ)B$ onto $(A_kB_l)Q_1$. The embedding $A_k\to A_kB_l\to(A_kB_l)Q_1$ and the embedding $A_k\to A_kQ_1\to(A_kQ_1)B_l\xrightarrow{\Sigma}(A_kB_l)Q_1$ coincide, since both map $a$ to the element of $(A_kB_l)Q_1$ corresponding to $a\otimes1\otimes1$. In the same way, the direct embedding $Q_1\to(A_kB_l)Q_1$ coincides with $Q_1\to A_kQ_1\to(A_kQ_1)B_l\xrightarrow{\Sigma}(A_kB_l)Q_1$. Let $s$ be the sign of the common last part $A_kQ_1\to(A_kQ_1)B_l\xrightarrow{\Sigma}(A_kB_l)Q_1$. Then
\[
  \epsilon(A_k,A_kB_l)\,\epsilon(A_kB_l,(A_kB_l)Q_1)=\epsilon(A_k,A_kQ_1)\,s,\qquad\epsilon(Q_1,(A_kB_l)Q_1)=\epsilon(Q_1,A_kQ_1)\,s.
\]
Multiplying the two equations and using $s^2=1$ gives $\epsilon(A_k,A_kB_l)\,t_{A_kB_l}=t_{A_k}$.
\end{proof}

For a block $B_l$ of size at least $2$ of $B$, the same argument with the common map $B_lQ_1\to(B_lQ_1)A_k\to(A_kB_l)Q_1$, where the last arrow regroups $(BQ)A$ into $(AB)Q$, gives $\epsilon(B_l,A_kB_l)=t_{B_l}t_{A_kB_l}$.

\begin{proposition}\label{prop:standard}
The isomorphisms $\iota_A$ can be chosen so that all local embeddings preserve products and $\iota_X=\id$ for classical systems $X$. Then, for all systems $A,B$, the comparison map $m_{A,B}$ is a $*$-isomorphism, $(\iota_A\otimes\iota_B)(C_{AB})=(\M_A\otimes\M_B)_+$, and $\iota_BT\iota_A^{-1}$ is CPTP for every process $T:A\to B$.
\end{proposition}
\begin{proof}
If no system has a block of size at least $2$, every local embedding is defined on $\C$ and preserves products. Otherwise take $Q_1$ and $t_{A_k}$ as in Lemma~\ref{lem:signs}, and compose $\iota_A$ with the transposition of exactly the blocks $A_k$ with $t_{A_k}=-1$, for all systems $A$. Transposing the source or the target of a local embedding changes its sign, so the new sign of the embedding of $A_k$ into $A_kB_l$ is $t_{A_k}t_{A_kB_l}\epsilon(A_k,A_kB_l)=1$ by Lemma~\ref{lem:signs}, and likewise for $B_l$. Local embeddings of blocks of size $1$ preserve products in any case. Classical systems have only blocks of size $1$, so $\iota_X=\id$ is kept.

By Proposition~\ref{prop:bipartite}, on each pair of blocks $L(a\otimes b)=j_A(a)j_B(b)$, where $j_A,j_B$ now preserve products and adjoints and have commuting images. Hence $L$ preserves products and adjoints, and being bijective it is a $*$-isomorphism onto its block. The $L$ for distinct pairs of blocks map onto distinct blocks, so $m_{A,B}$ is a $*$-isomorphism, and $(\iota_A\otimes\iota_B)(C_{AB})=m_{A,B}^{-1}(\M_{AB,+})=(\M_A\otimes\M_B)_+$.

Let $\tilde T:=\iota_BT\iota_A^{-1}$. Trace preservation follows from $u_B\circ T=u_A$ and $u=\tr\circ\iota$. Since $T\otimes\id_A$ is a process, it maps $C_{AA}$ into $C_{BA}$, so $\tilde T\otimes\id$ is positive. Since the ancilla $A$ has blocks of the same sizes as the input, looking at Choi matrices shows that $\tilde T$ is completely positive.
\end{proof}

\begin{proposition}\label{prop:unique}
Let $\iota_A$ and $\iota'_A:V_A\to\M'_{A,{\rm sa}}$ both satisfy Theorem~\ref{thm:composite}(a), and let $h_A:=\iota'_A\iota_A^{-1}$. Then either $h_A$ is a $*$-isomorphism for all systems, or $h_A$ is a $*$-anti-isomorphism for all systems.
\end{proposition}
\begin{proof}
Each $h_A$ satisfies the hypotheses of Lemma~\ref{lem:coneiso}, so on each block $A_k$ of size at least $2$ it preserves or reverses products; let $\eta(A_k)=\pm1$ be its sign. Since both comparison maps are $*$-isomorphisms, the local embeddings $j_A$ and $j'_A$ for $\iota$ and $\iota'$ preserve products. From $h_{AB}\,m_{A,B}=m'_{A,B}(h_A\otimes h_B)$, and since $h_B$ maps the unit of the block $B_l$ to the unit of its image, we get $h_{AB}\,j_A=j'_A\,h_A$ on $\M_{A,k}$, where $h_{AB}$ acts on the block $A_kB_l$. Comparing signs gives $\eta(A_kB_l)=\eta(A_k)$, and likewise $\eta(A_kB_l)=\eta(B_l)$ if $B_l$ has size at least $2$. Since any two such blocks, including two blocks of the same system ($B=A$), occur together in a composite, all $\eta(A_k)$ are equal. If they are $+1$, all $h_A$ are $*$-isomorphisms; if $-1$, all are $*$-anti-isomorphisms. If there is no block of size at least $2$, all $\M_A$ are commutative, and both hold.
\end{proof}

\begin{proof}[Proof of Theorem~\ref{thm:composite}]
(a) is Proposition~\ref{prop:standard}, and (b) is Proposition~\ref{prop:unique}.
\end{proof}

In what follows, for a composite system $AB$ we also use the representation by $\iota_A\otimes\iota_B$ via $m_{A,B}$.

\subsection{Stage III: All CPTP maps}\label{ssec:stage3}

We return to retrodiction to show that every CPTP map between the quantum systems obtained in Stage~II is a process.

\begin{theorem}\label{thm:allCPTP}\label{prop:allCPTP}
Consider an OPT satisfying the framework with a retrodiction rule satisfying (R0) and (R2)--(R4). Suppose that to each system $A$ there are assigned a finite-dimensional von Neumann algebra $\M_A$ and a linear isomorphism $\iota_A:V_A\to\M_{A,{\rm sa}}$ with $\iota_A(C_A)=\M_{A,+}$ and $u_A=\tr\circ\iota_A$, and that $V_{AB}=V_A\otimes V_B$ and $(\iota_A\otimes\iota_B)(C_{AB})=(\M_A\otimes\M_B)_+$ for all systems $A,B$. Then for all systems $A,B$ and every CPTP map $\Phi:\M_A\to\M_B$, the map $\iota_B^{-1}\Phi\,\iota_A$ is a process.
\end{theorem}

We show that every CPTP map appears as a postselected branch built from a Choi state and becomes a process by branch extraction (Lemma~\ref{lem:branch}). Under the hypotheses, Theorem~\ref{thm:stage1} and (LT) are available. We identify $V_A$ with $\M_{A,{\rm sa}}$ via $\iota_A$ and effects with elements of $\M_A$ via the trace inner product. Let $r_A:=\tr 1_A$ and $\mu_A:=1_A/r_A$. For a classical system $Y$, $\M_Y$ is commutative and $\iota_Y(\delta_y)$ are minimal projections.
\begin{proof}[Proof of Theorem~\ref{thm:allCPTP}]
(a) The case where $\sigma:=\Phi(\mu_A)$ is an interior state. Consider
\[
  \Phi_0:=S_\sigma^{-1}\,\Phi\,S_{\mu_A},
\]
where $S$ is the map of Proposition~\ref{prop:interval}. Since $S$ preserves the trace, so does $\Phi_0$, and $\Phi_0(\mu_A)=\sigma$ since $S_{\mu_A}\mu_A=\mu_A$ and $S_\sigma\sigma=\sigma$. For a copy $A'$ of $A$, the product formula of Proposition~\ref{prop:interval} gives
\[
  \id_{A'}\otimes\Phi_0=S_{\mu_{A'}\otimes\sigma}^{-1}\,(\id_{A'}\otimes\Phi)\,S_{\mu_{A'}\otimes\mu_A},
\]
and each factor on the right-hand side is positive, since $S$ is an automorphism of the state cone of the composite, which is the positive semidefinite cone by hypothesis.

For the basis $|k,i\rangle$ ($i=1,\dots,n_k$) of each block $k$, let $|\psi_k\rangle:=\sum_i|k,i\rangle\otimes|k,i\rangle$ and
\[
  \eta_A:=\frac1{r_A}\sum_k|\psi_k\rangle\langle\psi_k|.
\]
$\eta_A$ is a state of $AA'$ supported on the blocks $(k,k)$, and both of its marginals are $\mu_A$. Let $\omega:=(\id_{A'}\otimes\Phi_0)(\eta_A)$, the normalized Choi matrix of $\Phi_0$. By the positivity shown above, $\omega$ is a state of $A'B$, and its marginal on $B$ is $\Phi_0(\mu_A)=\sigma$. So far $\Phi_0$ has been used only as a mathematical map: by the hypotheses on states and composites, every density matrix of $A'B$ is a state, so the fixed state $\omega$ can be prepared without any device realizing $\Phi_0$. Since $\eta_A$ is a density matrix, $e:=\eta_A/2$ satisfies $0\leq e\leq1$, and by Theorem~\ref{thm:stage1}(b) the binary measurement $(e,1-e)$ on $AA'$ is a measurement. Let $F:A\to YB$ be the process that prepares $\omega$ next to the input $A$, performs this measurement on $AA'$, and records the outcome in a classical bit $Y:=\{0,1\}$ (success $1$ for $e$).

Write $a^{(k)}_{ij}$ for the $(i,j)$ entry of block $k$ of $a\in\M_{A,{\rm sa}}$. As in teleportation, the success branch is
\[
  F_1(a)=\tr_{AA'}\bigl[(e\otimes1_B)(a\otimes\omega)\bigr]=\frac1{2r_A^2}\sum_k\sum_{i,j}a^{(k)}_{ij}\,\Phi_0(|k,i\rangle\langle k,j|)=\frac1{2r_A^2}\,\Phi_0(a).
\]
In the middle equality we expanded $e$ and $\omega$ in the basis and took the partial traces over $A$ and $A'$. A term with block $k'$ of $e$ and block $k$ of $\omega$ vanishes unless the indices of $A'$ match, so only the terms with $k'=k$ survive. Discarding the outcome of $F$ leaves the marginal $\sigma$ of $\omega$ on $B$, so with $p:=1/(2r_A^2)$,
\[
  F(\mu_A)=(1-p,\,p)\otimes\sigma.
\]

Applying Lemma~\ref{lem:branch} with $\rho=\mu_A$ and $\Phi_0$, $S_\sigma\Phi_0S_{\mu_A}^{-1}=\Phi$ is a process.

(b) The general case. Take a classical bit $Y:=\{0,1\}$ and an interior state $\tau_B$ of $B$, and represent the system $YA$ by $\iota_Y\otimes\iota_A$, i.e., $\M_{YA}=\M_A\oplus\M_A$. By the framework (f) and (LT), for every system $Q$ the cone $C_{(YA)Q}$ is the direct sum of two copies of $C_{AQ}$, one for each value of $Y$, so this representation also satisfies the hypotheses of the theorem. On it consider the map
\[
  \widehat\Phi(a_0\oplus a_1):=\Phi(a_0)+\tr(a_1)\,\tau_B.
\]
$\widehat\Phi$ is CPTP, and $\widehat\Phi(\mu_{YA})=\frac12\Phi(\mu_A)+\frac12\tau_B$ is an interior state. By (a), $\widehat\Phi$ is a process, and since $\Phi(a)=\widehat\Phi(\delta_0\otimes a)$, preparing the record $\delta_0$ and applying $\widehat\Phi$ gives $\Phi$.
\end{proof}

\begin{remark}\label{rem:QT0}
The hypotheses of Theorem~\ref{thm:composite} do not force the processes to be all CPTP maps. Consider the theory $\mathbf{QT}_0$ that has the systems and composites of quantum theory but whose processes are only those obtained by sequential and parallel composition and probabilistic mixing of the following operations: preparation of an arbitrary state, measurement of an arbitrary POVM, stochastic maps between classical systems, conditional preparation of arbitrary states, discarding a system, and swapping systems. $\mathbf{QT}_0$ is closed under these operations and therefore satisfies the framework and Postulate~\ref{ax:LT}; it has all states and effects, every POVM is a measurement, and its state cones are symmetric.

On the other hand, the qubit-to-qubit processes of $\mathbf{QT}_0$ are only convex combinations of the identity map and entanglement-breaking channels $a\mapsto\sum_x\tr(e_xa)\,\rho_x$, where $(e_x)_x$ is a POVM and $\rho_x$ are states. Indeed, consider a circuit without probabilistic mixing. Since none of the generating operations acts nontrivially on a quantum system while retaining it as an output, the output qubit can be traced back either to the input qubit or to a preparation. In the former case, the input qubit passes through the circuit unchanged, giving the identity channel. In the latter case, even if the qubit is prepared as part of an entangled state, subsequent operations on the other systems do not change its reduced state when their outcomes are discarded. The output state can therefore depend on the input only through the classical record on which the preparation is conditioned. The resulting channel is thus entanglement-breaking. Probabilistic mixing gives convex combinations of these channels. The Hadamard channel, being an extreme point of the set of CPTP maps and neither the identity nor an entanglement-breaking channel, is not such a convex combination. Therefore $\mathbf{QT}_0$ violates (iii) of the main theorem, and by Theorem~\ref{thm:allCPTP} it admits no retrodiction rule satisfying (R0) and (R2)--(R4).
\end{remark}

\subsection{Stage IV: The Petz map}\label{ssec:stage4}

Finally, we show that the retrodiction rule is the Petz map. Only this stage uses (R1).

\begin{theorem}\label{thm:petz}
Consider a full subcategory of quantum theory that contains all classical systems and is closed under tensor products. If its retrodiction rule satisfies (R0)--(R4), then $R_\rho(T)=R^{\rm P}_\rho(T)$ for all $(\rho,T)\in\Dom$.
\end{theorem}

Surace et al.~\cite{Surace2026} proved the same conclusion for quantum theory consisting only of single-block systems and containing matrix algebras of all dimensions. Theorem~\ref{thm:petz} allows direct sums, and the only ancillas used in the proof are the system $A$ itself, its composites, and classical systems. It also establishes the finite-dimensional case of Karmakar and Parzygnat's conjecture on the uniqueness of retrodiction functors for von Neumann algebras~\cite[Conjecture~7.1]{Karmakar2026}.

We now prove Theorem~\ref{thm:petz}. A theory satisfying its hypotheses is an OPT satisfying the framework and Postulate~\ref{ax:LT}, and its retrodiction rule satisfies Postulate~\ref{ax:retro}, so the results of Secs.~\ref{ssec:prelim}--\ref{ssec:stage1} apply. By the retrodiction formula (Proposition~\ref{prop:RJ}), the retrodiction rule is determined by $J_\rho$, so it suffices to show $J_\rho(a)=\rho^{1/2}a\rho^{1/2}$, i.e., that $\Psi_\rho$ of Proposition~\ref{prop:polar} is the identity. Without (R1), we first determine $J_\rho$ up to phases (Lemma~\ref{lem:commutant} and Proposition~\ref{prop:rotated}); then (R1) fixes the phases.

Fix a system $A$ and let $\M:=\M_A$. Identify effects with elements of $\M_{\rm sa}$ via the trace inner product. Then $T^*$ becomes the adjoint $T^\dagger$, and $J_\rho$ and $\Psi_\rho=Q_{\rho^{1/2}}^{-1}J_\rho$ of Proposition~\ref{prop:polar} are real-linear maps on $\M_{\rm sa}$. We extend them to complex-linear maps on $\M$, denoted by the same symbols; then $\Psi_\rho(a)=\rho^{-1/2}J_\rho(a)\rho^{-1/2}$ and $J_\rho(a^\dagger)=J_\rho(a)^\dagger$. By Proposition~\ref{prop:RJ},
\begin{equation}
  R_\rho(T)=Q_{\rho^{1/2}}\Psi_\rho\,T^\dagger \Psi_\sigma^{-1}Q_{\sigma^{1/2}}^{-1},\qquad\sigma=T\rho.\label{eq:KRJ}
\end{equation}
A trace-preserving $*$-isomorphism of $\M$ is a reversible process, since its inverse is also CPTP.

\begin{lemma}\label{lem:commutant}
Suppose that the retrodiction rule of the full subcategory of quantum theory specified in Theorem~\ref{thm:petz} satisfies (R0) and (R2)--(R4). Then $J_\rho(a)=\rho a$ for every interior state $\rho$ and every $a\in\M$ commuting with $\rho$.
\end{lemma}
\begin{proof}
If $\M$ is commutative, all its blocks have size $1$, so $A$ is the classical system $\C^X$ for the set $X$ of blocks, and the claim follows from Lemma~\ref{lem:Jproduct}(b) by linearity.

Assume that $\M$ is not commutative. Elements commuting with $\rho$ are complex linear combinations of projections commuting with $\rho$, so it suffices to show $J_\rho(e)=\rho e$ for such a projection $e\ne0,1$; for $e=0,1$ this follows from $J_\rho(0)=0$ and $J_\rho(1)=\rho$ (Proposition~\ref{prop:J}). Take the measurement $M:=(e_0,e_1)$ with $e_0:=e$, $e_1:=1-e$ to a classical bit $X$, and let $q:=M\rho$, $\hat M:=R_\rho(M)$, and $\sigma_i:=\hat M\delta_i$; by Eq.~\eqref{eq:JM}, $J_\rho(e_i)=q_i\sigma_i$. For a copy $A'$ of $A$, let $W$ be the unitary that exchanges two orthonormal vectors $|\psi_0\rangle,|\psi_1\rangle$ in a block of size at least $2$ and acts as the identity on their orthogonal complement. Then $W^2=1$, and $\Ad_W$ exchanges the states $|\psi_0\rangle\langle \psi_0|$ and $|\psi_1\rangle\langle \psi_1|$. Moreover, a diagonal interior state $\nu$ with equal weights on $|\psi_0\rangle,|\psi_1\rangle$ is preserved by $\Ad_W$. Since $U:=e_0\otimes1+e_1\otimes W$ is a unitary of $\M\otimes\M_{A'}$, $\Ad_U$ is a reversible process, and it preserves $\rho\otimes\nu$ since $e$ commutes with $\rho$ and $W\nu W^\dagger=\nu$. Let $U'$ be the reversible process on $XA'$ that applies $\Ad_{W^i}$ on record $i$; it preserves $q\otimes\nu$. Measuring $e_i$ and then applying $W$ according to the record is the same as applying $U$ and then measuring, since $\tr_A[(e_i\otimes1)U(a\otimes b)U^\dagger]=\tr(e_ia)\,W^ibW^{i\dagger}$. Hence $(M\otimes\id_{A'})\Ad_U=U'(M\otimes\id_{A'})$, and by Lemma~\ref{lem:interior} $\rho\otimes\nu$ is interior. Lemma~\ref{lem:certain} with $Z:=A'$, $W_0:=\id$ and $W_1:=\Ad_W$ gives $M\hat M=\id_X$, i.e., $\tr(e_i\sigma_i)=1$, so $\sigma_i=e_i\sigma_ie_i$. Compressing $\rho=\hat Mq=q_0\sigma_0+q_1\sigma_1$ (by (R0)) by $e_i$ gives $J_\rho(e_i)=q_i\sigma_i=e_i\rho e_i=\rho e_i$.
\end{proof}

\begin{proposition}\label{prop:rotated}
Consider the full subcategory of quantum theory specified in Theorem~\ref{thm:petz}, and suppose that its retrodiction rule satisfies (R0) and (R2)--(R4). Write the spectral decomposition of an interior state as $\rho=\sum_\lambda\lambda\Pi_\lambda$. Then there is a group homomorphism $\gamma:(0,\infty)\to U(1)$ such that, with $U_\rho:=\sum_\lambda\gamma(\lambda)\Pi_\lambda$,
\[
  J_\rho(a)=\rho^{1/2}U_\rho aU_\rho^\dagger\rho^{1/2},\qquad R_\rho(T)=\Ad_{U_\rho}\circ R^{\rm P}_\rho(T)\circ\Ad_{U_\sigma}^{-1}
\]
for every system $A$, interior state $\rho$, and $a\in\M_A$, and for every $(\rho,T)\in\Dom$, where $\sigma=T\rho$.
\end{proposition}
For quantum theory consisting of single-block systems, \cite[Proposition~1]{Surace2026} gives a similar characterization. Proposition~\ref{prop:rotated} allows direct sums.
\begin{proof}
If $\M_B$ is commutative for every system $B$, then $J_\rho(a)=\rho a$ by Lemma~\ref{lem:commutant}, so the claim holds with $\gamma\equiv1$. Assume that $\M_A$ is not commutative for some system $A$.

By Lemma~\ref{lem:Jproduct}(a), $\Psi_{\rho\otimes\sigma}=\Psi_\rho\otimes \Psi_\sigma$, and by Lemma~\ref{lem:commutant}, $\Psi_\rho(a)=a$ if $a$ commutes with $\rho$. Moreover, $\Psi_\rho(a^\dagger)=\Psi_\rho(a)^\dagger$. For $r>0$ we say that a nonzero $a$ has ratio $r$ for $\rho$ if $\rho a=r\,a\rho$. If $a$ has ratio $r$ for $\rho$ and $b$ has ratio $r$ for an interior state $\sigma$ of a system $B$, then $\sigma b^\dagger=r^{-1}b^\dagger\sigma$, so $a\otimes b^\dagger$ commutes with $\rho\otimes\sigma$, and
\begin{equation}
  a\otimes b^\dagger=\Psi_{\rho\otimes\sigma}(a\otimes b^\dagger)=\Psi_\rho(a)\otimes \Psi_\sigma(b)^\dagger.\label{eq:Kratio}
\end{equation}
Taking $B=A$, $\sigma=\rho$, and $b=a$ gives $\Psi_\rho(a)\otimes \Psi_\rho(a)^\dagger=a\otimes a^\dagger$, so $\Psi_\rho(a)=e^{i\theta}a$ for a real number $\theta$; we call $e^{i\theta}$ the phase of $a$ for $\rho$. For general $b$, Eq.~\eqref{eq:Kratio} then shows that the phases of $a$ and $b$ agree. Hence the phase takes a common value $\gamma(r)$ on all elements of ratio $r$, independent of the system and the state. Every $r>0$ occurs as a ratio: for basis vectors $|i\rangle,|j\rangle$ of a block of size at least $2$ and a diagonal interior state $\rho$ with weights $\lambda_i,\lambda_j$ on them, $|i\rangle\langle j|$ has ratio $\lambda_i/\lambda_j$, and the weights can be chosen arbitrarily. If $a$ has ratio $r_1$ for $\rho$ and $b$ has ratio $r_2$ for $\sigma$, then $a\otimes b$ has ratio $r_1r_2$ for $\rho\otimes\sigma$, so $\gamma(r_1r_2)=\gamma(r_1)\gamma(r_2)$.

Finally, each nonzero $\Pi_\lambda a\Pi_{\lambda'}$ has ratio $\lambda/\lambda'$, so $\Psi_\rho(\Pi_\lambda a\Pi_{\lambda'})=\gamma(\lambda/\lambda')\Pi_\lambda a\Pi_{\lambda'}$. Summing over $a=\sum_{\lambda,\lambda'}\Pi_\lambda a\Pi_{\lambda'}$ and using $\gamma(\lambda/\lambda')=\gamma(\lambda)\overline{\gamma(\lambda')}$ gives $\Psi_\rho(a)=U_\rho aU_\rho^\dagger$, i.e., the formula for $J_\rho$. Since $U_\rho$ commutes with $\rho$, Eq.~\eqref{eq:KRJ} gives the formula for $R_\rho(T)$.
\end{proof}

\begin{corollary}\label{cor:rotated}
In the setting of Proposition~\ref{prop:rotated}, if $\rho\mapsto R_\rho(M)$ is continuous on interior states for each binary measurement $M$, then there is a real number $t$ such that, for all $(\rho,T)\in\Dom$,
\[
  R_\rho(T)(a)=\rho^{1/2+it}\,T^\dagger\!\left(\sigma^{-1/2-it}a\,\sigma^{-1/2+it}\right)\rho^{1/2-it}.
\]
\end{corollary}
\begin{proof}
If $\M_B$ is commutative for every system $B$, we may take $\gamma\equiv1$, and the claim holds with $t=0$. Otherwise, take a system with a block of size at least $2$. Since $J_\rho$ is determined by retrodicting binary measurements (Proposition~\ref{prop:J}), $\rho\mapsto J_\rho$ is continuous by assumption. Taking a continuous family of diagonal interior states whose eigenvalues on two basis vectors of this block have ratio $r$, Proposition~\ref{prop:rotated} shows that $\gamma$ is continuous. A continuous group homomorphism from $(0,\infty)$ to $U(1)$ is $\gamma(r)=r^{it}$ for a real number $t$. Then $U_\rho=\rho^{it}$, and Proposition~\ref{prop:rotated} gives the claimed formula.
\end{proof}

\begin{lemma}\label{lem:symmetric}
Consider an OPT satisfying the framework with a retrodiction rule satisfying (R0)--(R4). Then for every system, every interior state $\rho$, and all $e,f\in V^*$, $f(J_\rho e)=e(J_\rho f)$, i.e., $J_\rho^*=J_\rho$.
\end{lemma}
\begin{proof}
For a binary measurement $M$ with $q:=M\rho$, $P:=R_\rho(M)$ is a conditional preparation with $Pq=\rho$ by (R0), and $R_q(P)=M$ by (R1). Hence Eq.~\eqref{eq:JP} and Eq.~\eqref{eq:JM} give $J_\rho^*M^*=R_\rho(M)D_q=J_\rho M^*$. The effects of binary measurements, together with $u$, span $V^*$, and $J_\rho^*u=J_\rho u$ (Proposition~\ref{prop:J}), so $J_\rho^*=J_\rho$.
\end{proof}

\begin{proof}[Proof of Theorem~\ref{thm:petz}]
If all systems are commutative, the claim follows from Proposition~\ref{prop:rotated} with $\gamma\equiv1$. Otherwise, it suffices to show that $\gamma$ is real-valued. The identity of Lemma~\ref{lem:symmetric} is bilinear, so $\tr(bJ_\rho(a))=\tr(aJ_\rho(b))$ also holds for the complex-linear extension to $\M$. For an element $a$ of ratio $r$ for $\rho$, Proposition~\ref{prop:rotated} gives $J_\rho(a)=\gamma(r)\rho^{1/2}a\rho^{1/2}$. Setting $b=a^\dagger$ gives $\gamma(r)=\overline{\gamma(r)}$, since $\tr(a^\dagger\rho^{1/2}a\rho^{1/2})>0$; i.e., $\gamma(r)=\pm1$. Hence $\gamma(r)=\gamma(\sqrt r)^2=1$, so $U_\rho=1$, and Proposition~\ref{prop:rotated} gives $R_\rho(T)=R^{\rm P}_\rho(T)$.
\end{proof}

For any group homomorphism $\gamma$, the formula of Proposition~\ref{prop:rotated} defines a rule satisfying (R0) and (R2)--(R4). Indeed, with $J_\rho(a):=\rho^{1/2}U_\rho aU_\rho^\dagger\rho^{1/2}$ the rule is $R_\rho(T)=J_\rho T^\dagger J_\sigma^{-1}$, and it is a process, being the Petz map composed with the unitary processes $\Ad_{U_\rho}$ and $\Ad_{U_\sigma}^{-1}$. $J_\rho(1)=\rho$ gives (R0), and this form gives (R2). (R3) follows from $U_{\rho\otimes\eta}=U_\rho\otimes U_\eta$, and (R4) from $U_{\Phi(\rho)}=\Phi(U_\rho)$ and $\Phi^\dagger=\Phi^{-1}$ for trace-preserving $*$-isomorphisms $\Phi$. On the other hand, $R_\sigma(R_\rho(T))=\Ad_{U_\sigma^2}\circ T\circ\Ad_{U_\rho^2}^{-1}$. If some system is not commutative, the rule therefore satisfies (R1) if and only if $\gamma\equiv1$, as in the proof of Theorem~\ref{thm:petz}, and the continuous homomorphisms $\gamma(r)=r^{it}$ give the rotated Petz maps of Remark~\ref{rem:axioms}. In this case the continuity in Corollary~\ref{cor:rotated} can be weakened to measurability of $\gamma$, or to continuity of $\gamma$ at $r=1$; without these assumptions, nonmeasurable group homomorphisms $\gamma$ give pathological rules.

\subsection{Completing the proof}\label{ssec:final}

Under the assumptions of the main theorem we apply the four theorems in turn.

Stage~I: by Theorem~\ref{thm:stage1}, for every system $A$, $C_A$ is a symmetric cone and $E_A=[0,u_A]_{C_A^*}$.

Stage~II: as noted in Sec.~\ref{ssec:stage2}, since the effects are all of $[0,u_A]_{C_A^*}$, we have $C_{AB}\subset C_A\otimes_{\max}C_B$. Hence the hypotheses of Theorem~\ref{thm:composite} hold. Take $\iota_A$ as in its part (a).

Stage~III: by (LT) and Theorem~\ref{thm:composite}(a), the hypotheses of Theorem~\ref{thm:allCPTP} hold.

We now prove each item of the main theorem.

(i) Since $\iota_A(C_A)=\M_{A,+}$ and $u_A=\tr\circ\iota_A$, $\iota_A(\Omega_A)$ is the set of density matrices. The claims on effects and measurements are Theorem~\ref{thm:stage1}(b).

(ii) This is Theorem~\ref{thm:composite}(a).

(iii) By (LT) a process is determined by its linear map, so $T\mapsto\iota_BT\iota_A^{-1}$ is injective. Its image is contained in $\CPTP(\M_A,\M_B)$ by Theorem~\ref{thm:composite}(a) and equals it by Theorem~\ref{thm:allCPTP}.

(iv) By (i)--(iii), the OPT is identified via $\iota_A$ with a full subcategory of quantum theory, which contains all classical systems (item~\ref{ax:classical} of the framework) and is closed under tensor products. Hence this follows from Theorem~\ref{thm:petz}.

Uniqueness: an assignment satisfying (i) and (ii) satisfies the conclusion of Theorem~\ref{thm:composite}(a), so uniqueness follows from Theorem~\ref{thm:composite}(b).

Categorical reformulation: since parallel composition is the tensor product by (LT), $\iota_{A'B'}(T\otimes T')\iota_{AB}^{-1}=m_{A',B'}\bigl(\iota_{A'}T\iota_A^{-1}\otimes\iota_{B'}T'\iota_B^{-1}\bigr)m_{A,B}^{-1}$. Compatibility with associativity and symmetry follows by substituting the definition of $m$ and cancelling the intermediate $\iota$'s. Hence $A\mapsto\M_A$, $T\mapsto\iota_BT\iota_A^{-1}$ is a symmetric monoidal functor with structure maps $m$, and by (iii) it is bijective on each hom-set. Its objects are closed under tensor products up to $*$-isomorphism, which gives the equivalence in the main theorem. Moreover, by the uniqueness above, this functor is unique up to monoidal natural isomorphism and a simultaneous transposition of all systems (see the discussion after Theorem~\ref{thm:composite}). The converse is Propositions~\ref{prop:QTaxioms} and \ref{prop:QTretro}. \hfill$\square$

\section{Without local tomography}\label{sec:noLT}

In this section we drop (LT) and ask what the framework and the retrodiction rule alone imply. Theorem~\ref{thm:stage1} does not use (LT) (Remark~\ref{rem:polarEJA}), so it holds for every system, including composites. In Secs.~\ref{ssec:noLTtypes} and \ref{ssec:noLTrule}, we use the identification of Theorem~\ref{thm:stage1}(c): we identify $V_A$ with the EJA $\cA_A$ and effects with elements of $\cA_A$; the unit effect $u_A$ then corresponds to the unit $1_A$ of $\cA_A$. Without (LT) the products of states and of effects of $A$ and $B$ need not span $\cA_{AB}$, and the product of two elements regarded as states differs in general from their product regarded as effects. We therefore write $\xi\boxtimes\zeta\in\cA_{AB}$ for the product of states and $e\odot f\in\cA_{AB}$ for the product of effects, and extend both bilinearly. They satisfy $\langle e\odot f,\xi\boxtimes\zeta\rangle=\langle e,\xi\rangle\langle f,\zeta\rangle$. We also write $\boxtimes$ for parallel composition of processes, so that (R3) reads $R_{\rho\boxtimes\eta}(T\boxtimes T')=R_\rho(T)\boxtimes R_\eta(T')$. For $\omega\in\cA_{AB}$ we define the marginal $\omega_A\in\cA_A$ by $\langle a,\omega_A\rangle=\langle a\odot1_B,\omega\rangle$; for a state $\omega$ it is the state left after discarding $B$, so $\omega\mapsto\omega_A$ is positive. We first show that the types of systems are restricted (Sec.~\ref{ssec:noLTtypes}), then give conditions under which the rule is the Petz map (Sec.~\ref{ssec:noLTrule}), and finally give theories that violate (LT) but satisfy (R0)--(R4) with the Petz map (Sec.~\ref{ssec:noLTexamples}), in which the Petz map is the only such rule (Sec.~\ref{ssec:symunique}).

\subsection{Types of systems}\label{ssec:noLTtypes}

\begin{theorem}\label{thm:factors}
Consider an OPT satisfying the framework with a retrodiction rule satisfying (R0) and (R2)--(R4). For every system $A$, including composites, each simple summand of $\cA_A$ is isomorphic to $\Herm_n(\R)$, $\Herm_n(\C)$, or $\Herm_n(\Hq)$ for some $n\ge1$. That is, neither the exceptional algebra $\Herm_3(\Oc)$ nor the spin factors $V_d$ with $d=4$ or $d\ge6$ occur.
\end{theorem}

For $\xi=\sum_i\lambda_ic_i\in\cA_+$ (Fact~\ref{fact:EJA}(i)) we call $\supp\xi:=\sum_{\lambda_i\ne0}c_i$ its \emph{support}, and we write $\cA(\xi):=\cA(\supp\xi)$ (Fact~\ref{fact:EJA}(vi)), with $\cA(0):=\{0\}$. For nonzero $\xi$, with $e:=\supp\xi$ and the smallest and largest nonzero eigenvalues $\lambda,\lambda'$ of $\xi$, we have $\lambda e\le\xi\le\lambda'e$. Hence the positive cone of $\cA(\xi)$, i.e., the face $\{a\in\cA_+:\langle1-e,a\rangle=0\}$, consists of the $a\in\cA_+$ with $a\le t\xi$ for some $t\ge0$, and elements of $\cA_+$ bounded by positive multiples of each other have the same support. If $\xi,\zeta\in\cA_+$ satisfy $\langle\xi,\zeta\rangle=0$, then $\langle\supp\xi,\zeta\rangle=0$, so $\zeta\in\cA(1-\supp\xi)$; that is, $\supp\zeta\le1-\supp\xi$.

The proof rests on the following lemma, in which discarding a system yields a Jordan embedding.

\begin{lemma}\label{lem:discard}
Let $A,B$ be systems, $\xi\in\cA_{A,+}$ nonzero, and $\eta$ a state of $B$. Discarding $B$ and preparing $\eta$ restrict to linear maps
\[
  T:\cA_{AB}(\xi\boxtimes\eta)\to\cA_A(\xi),\quad T\omega:=\omega_A,\qquad F:\cA_A(\xi)\to\cA_{AB}(\xi\boxtimes\eta),\quad Fa:=a\boxtimes\eta.
\]
With respect to the trace inner products, the transpose $T^*:\cA_A(\xi)\to\cA_{AB}(\xi\boxtimes\eta)$ is an injective Jordan homomorphism that maps the unit to the unit, and $T^*f=\supp(f\boxtimes\eta)$ for every idempotent $f\in\cA_A(\xi)$. The same holds with the roles of $A$ and $B$ exchanged.
\end{lemma}
\begin{proof}
The maps $T$ and $F$ are positive, and $T(\xi\boxtimes\eta)=\xi$ and $F\xi=\xi\boxtimes\eta$. By the description of the positive cones above, they restrict as stated, and $TF=\id$. Let $e:=\supp\xi$ and $\Pi:=\supp(\xi\boxtimes\eta)$. Since $e$ and $\xi$ are bounded by positive multiples of each other, so are $Fe$ and $\xi\boxtimes\eta$, and hence $\supp(Fe)=\Pi$. Since the positive cones are self-dual, $T^*$ is positive, and $T^*e=\Pi$ since $T$ preserves the trace. Let $f\in\cA_A(\xi)$ be an idempotent and $h:=T^*f$, so that $0\le h\le\Pi$, and let $\Pi_\lambda$ be the spectral projection of $h$ for the eigenvalue $\lambda$. Since
\[
  \langle\Pi-h,Ff\rangle=\langle e-f,TFf\rangle=\langle e-f,f\rangle=0,\qquad\langle h,F(e-f)\rangle=\langle f,e-f\rangle=0,
\]
we have $\supp(Ff)\le\Pi_1$ and $\supp(F(e-f))\le\Pi_0$. As $Fe=Ff+F(e-f)$, this gives $\Pi\le\supp(Ff)+\supp(F(e-f))\le\Pi_1+\Pi_0\le\Pi$, so $h=\Pi_1=\supp(Ff)$. Thus $T^*$ maps idempotents to idempotents. For orthogonal idempotents $f,f'$, $T^*f+T^*f'=T^*(f+f')$ is an idempotent, so $T^*f\circ T^*f'=0$. Writing $a=\sum_i\lambda_ic_i$ with a Jordan frame, we get $T^*(a^2)=(T^*a)^2$, so $T^*$ is a Jordan homomorphism by polarization. It is injective since $F^*T^*=(TF)^*=\id$. The argument does not depend on the order of $A$ and $B$.
\end{proof}

A Jordan subalgebra $\cB$ of $\Herm_N(\C)$ is called \emph{reversible} if $a_1a_2\cdots a_k+a_k\cdots a_2a_1\in\cB$ for all $a_1,\dots,a_k\in\cB$. An EJA is called \emph{reversible} if it admits an injective Jordan homomorphism into some $\Herm_N(\C)$ whose image is reversible, and \emph{universally reversible} if the image of every Jordan homomorphism into complex Hermitian matrices is reversible \cite[Definition~3.4]{Barnum2020}. The intersection of two reversible subalgebras is reversible. We use the following known facts \cite[discussion following Definition~3.4, and Corollary~A.7]{Barnum2020}: every EJA whose simple summands all have rank at least $4$ is universally reversible, and a simple EJA is reversible if and only if it is isomorphic to $\Herm_n(\R)$, $\Herm_n(\C)$, or $\Herm_n(\Hq)$.

\begin{proof}[Proof of Theorem~\ref{thm:factors}]
Let $\cA_{A,k}$ be a simple summand of $\cA_A$ with unit $e$ and rank $r$. If $r=1$, then $\cA_{A,k}\cong\R\cong\Herm_1(\R)$. Let $r\ge2$ and $\mu:=e/r$, a state. For $n=1,2,3$ let $\cA^{(n)}:=\cA_{A^n}(\mu^{\boxtimes n})$, where $A^n$ is the composite of $n$ copies of $A$; thus $\cA^{(1)}=\cA_{A,k}$.

First we show that every simple summand of $\cA^{(2)}$ and $\cA^{(3)}$ has rank at least $4$. Let $n=2,3$. For primitive idempotents $c_1,\dots,c_n$ of $\cA_{A,k}$, $c_1\boxtimes\cdots\boxtimes c_n\le r^n\mu^{\boxtimes n}$, so $\Pi(c_1,\dots,c_n):=\supp(c_1\boxtimes\cdots\boxtimes c_n)$ is an idempotent of $\cA^{(n)}$. Fix all entries but $c_i$. Lemma~\ref{lem:discard} with $\xi:=\mu$ in the $i$th copy and $\eta$ the product of the other entries gives $\Pi(c_1,\dots,c_n)=T^*c_i$ with a linear map $T^*$ into $\cA^{(n)}$ that does not depend on $c_i$; for the middle copy of $A^3$ we apply the lemma first to the first two copies and then to $AA$ and the third copy. Moreover, $T^*e$ is the support of the product with $\mu$ in the $i$th copy. In each simple summand $D$ of $\cA^{(n)}$, the trace of the component of $\Pi(c_1,\dots,c_n)$ is an integer, its rank, and it is continuous in each $c_i$. Since the set of primitive idempotents of $\cA_{A,k}$ is connected (Fact~\ref{fact:EJA}(iv)), it is a constant $m_D$. Summing over a Jordan frame of $\cA_{A,k}$ in each copy in turn expresses $\supp(\mu^{\boxtimes n})$, the unit of $\cA^{(n)}$, as a sum of $r^n$ such idempotents. Hence the rank of $D$ is $r^nm_D\ge4$.

Next, for $n=2,3$ let $T_{\rm L},T_{\rm R}:\cA^{(n)}\to\cA^{(n-1)}$ discard the leftmost and the rightmost copy, respectively, and let $F_{\rm L}:\cA^{(n-1)}\to\cA^{(n)}$ prepare $\mu$ on the left. By Lemma~\ref{lem:discard} with $\xi:=\mu^{\boxtimes(n-1)}$ and $\eta:=\mu$, $T_{\rm L}^*$ and $T_{\rm R}^*$ are injective Jordan homomorphisms. In $\cA^{(3)}$,
\[
  T_{\rm L}^*\cA^{(2)}\cap T_{\rm R}^*\cA^{(2)}=T_{\rm L}^*T_{\rm R}^*\cA_{A,k}.
\]
Indeed, $T_{\rm L}T_{\rm R}=T_{\rm R}T_{\rm L}$ since both leave the middle copy, so the right-hand side lies in both images. Conversely, if $T_{\rm L}^*a=T_{\rm R}^*b$ with $a,b\in\cA^{(2)}$, then applying $F_{\rm L}^*$ and using $T_{\rm L}F_{\rm L}=\id$ and $T_{\rm R}F_{\rm L}=F_{\rm L}T_{\rm R}$ gives $a=F_{\rm L}^*T_{\rm R}^*b=T_{\rm R}^*F_{\rm L}^*b\in T_{\rm R}^*\cA_{A,k}$, so $T_{\rm L}^*a\in T_{\rm L}^*T_{\rm R}^*\cA_{A,k}$.

Finally, every simple summand of $\cA^{(3)}$ has rank at least $4$, so by Table~\ref{tab:simple} it is $\Herm_n(\K)$ with $n\ge4$ and $\K=\R,\C,\Hq$, a Jordan subalgebra of complex Hermitian matrices. Hence $\cA^{(3)}$ is a Jordan subalgebra of some $\Herm_N(\C)$ with the same unit. Every simple summand of $\cA^{(2)}$ also has rank at least $4$, so $\cA^{(2)}$ is universally reversible, and $T_{\rm L}^*\cA^{(2)}$ and $T_{\rm R}^*\cA^{(2)}$ are reversible subalgebras of $\Herm_N(\C)$. Hence their intersection $T_{\rm L}^*T_{\rm R}^*\cA_{A,k}$ is reversible, and so is $\cA_{A,k}$, which is isomorphic to it. Thus $\cA_{A,k}$ is isomorphic to $\Herm_r(\R)$, $\Herm_r(\C)$, or $\Herm_r(\Hq)$.
\end{proof}

\subsection{Retrodiction rule}\label{ssec:noLTrule}

Theorem~\ref{thm:stage1}(c) fixes, without (LT), the retrodiction rule to the form of the Petz map up to Jordan automorphisms $\Psi_\rho$. If the rule depends continuously on the prior and also satisfies (R1), then $\Psi_\rho$ is the identity. Unlike in the proof of Theorem~\ref{thm:petz}, product effects need not determine the states of composites here, so we use continuity instead.

\begin{proposition}\label{prop:EJApetz}
Consider an OPT satisfying the framework with a retrodiction rule satisfying (R0)--(R4), and use the notation of Theorem~\ref{thm:stage1}. Suppose that $\rho\mapsto R_\rho(M)$ is continuous on interior states for each binary measurement $M$. Then $\Psi_\rho=\id$ for every system and every interior state $\rho$, and for $(\rho,T)\in\Dom$ and $\sigma=T\rho$, the linear map defined by $R_\rho(T)$ is
\[
  R_\rho(T)=Q_{\rho^{1/2}}\,T^*\,Q_{\sigma^{1/2}}^{-1}.
\]
\end{proposition}
\begin{proof}
Fix a system $A$ and write $\cA:=\cA_A$. First, $\rho\mapsto\Psi_\rho$ is continuous. Since $J_\rho$ is determined by retrodicting binary measurements (Proposition~\ref{prop:J}) and effects span $V^*$, $\rho\mapsto J_\rho$ is continuous by assumption. Since $\rho\mapsto Q_{\rho^{1/2}}^{-1}$ is also continuous on interior states, so is $\Psi_\rho=Q_{\rho^{1/2}}^{-1}J_\rho$.

Second, $\Psi_\mu=\id$ for $\mu:=1/\tr1$. For an interior state $\eta$ and $0<s\le1$, $\rho_s:=(1-s)\mu+s\eta$ is an interior state, and $\Psi_{\rho_s}$ fixes $1$ and $\rho_s$ by Proposition~\ref{prop:polar}, hence also $\eta$ by linearity. Letting $s\to0$ gives $\Psi_\mu(\eta)=\eta$. Since interior states span $\cA$, $\Psi_\mu=\id$. So far (R1) has not been used.

Third, $\Psi_\rho^2=\id$. Lemma~\ref{lem:symmetric} gives $J_\rho^*=J_\rho$. By Proposition~\ref{prop:polar}, $\Psi_\rho^2=S_\rho=J_\rho(J_\rho^*)^{-1}=\id$.

Hence $\Psi_\rho$ is diagonalizable with eigenvalues $\pm1$, and its trace, an integer depending continuously on $\rho$, is constant on the convex set of interior states. It equals $\dim\cA$ at $\rho=\mu$, so $\Psi_\rho=\id$ for all $\rho$. The last formula follows from Theorem~\ref{thm:stage1}(c).
\end{proof}

In quantum theory $Q_{\rho^{1/2}}a=\rho^{1/2}a\rho^{1/2}$, so the formula is nothing but the Petz map. Without (LT), however, a process is not determined by its linear map, so what is fixed is the action of the rule on the state space of each system. Whether the formula gives a process depends on the composites and processes of the theory. Without (R1), $\Psi_\rho=\id$ does not follow in general, as the rotated Petz maps of quantum theory show. In quantum theories with a symmetry, continuity is unnecessary (Corollary~\ref{cor:symunique}).

\subsection{Quantum theories with a symmetry}\label{ssec:noLTexamples}

We give theories that violate (LT) and satisfy (R0)--(R4) with the Petz map. They are quantum theories restricted by a symmetry: a group acts on every system, it acts on a composite through both components, and the processes are the CPTP maps compatible with the action. For unitary actions and the usual swaps, these are the twirled quantum theories of Centeno et al.~\cite{Centeno2025}. We also allow symmetries that reverse products and swaps other than the usual one, so that InvQM and fermionic quantum theory are covered. Throughout this and the next subsection, $\tr$ denotes the trace on the ambient von Neumann algebra. Its restriction to the invariant EJA need not coincide with the Jordan trace of Fact~\ref{fact:EJA}(i).

\begin{definition}[Quantum theory with a symmetry]\label{def:QTsym}
Let $G$ be a group. A \emph{quantum theory with symmetry $G$} is defined as follows.
\begin{itemize}[nosep]
  \item Each system $A$ is a finite-dimensional von Neumann algebra $\M_A$ with an action $g\mapsto\theta^A_g$ of $G$ by complex-linear $*$-automorphisms and $*$-anti-automorphisms. For each $g\in G$, $\theta^A_g$ is a $*$-automorphism for all systems $A$ or a $*$-anti-automorphism for all systems $A$. The systems include the classical systems $(\C^X,\id)$ with the trivial action and are closed under composites. The state space is $(\M_A)^G_{\rm sa}:=\{a\in\M_{A,{\rm sa}}:\theta^A_g(a)=a\ \text{for all}\ g\in G\}$, the state cone is $(\M_A)^G_{\rm sa}\cap\M_{A,+}$, and the unit effect is $\tr$. Effects are the maps $\rho\mapsto\tr(e\rho)$ with $e\in(\M_A)^G_{\rm sa}$ and $0\le e\le1$.
  \item The processes $A\to A'$ are exactly the \emph{covariant} CPTP maps, i.e., the CPTP maps $T$ with $T\theta^A_g=\theta^{A'}_gT$ for all $g\in G$.
  \item The composite system $AB$ is $\M_A\otimes\M_B$ with the action $\theta^A_g\otimes\theta^B_g$. Parallel composition $\boxtimes$ forms a symmetric monoidal category, $T\boxtimes\id_B=T\otimes\id_B$ for every process $T$, and products of states and of effects are ordinary tensor products. Unless stated otherwise, $\boxtimes$ is the tensor product and the swaps are those of quantum theory.
\end{itemize}
\end{definition}

We call elements $a$ with $\theta^A_g(a)=a$ for all $g$ \emph{invariant}, and the action \emph{trivial} if $\theta^A_g=\id$ for all $g$. Quantum theory and its full subcategories containing all classical systems and closed under tensor products are the quantum theories with the trivial group. Unitary representations $g\mapsto U^A_g$ of $G$ with $U^{AB}_g=U^A_g\otimes U^B_g$, trivial on the classical systems, give quantum theories with symmetry $G$ by $\theta^A_g:=\Ad_{U^A_g}$.

\begin{proposition}\label{prop:QTsym}
Every quantum theory with a symmetry satisfies the framework and Postulate~\ref{ax:retro} with $R_\rho:=R^{\rm P}_\rho$. The states of $A$ are the invariant density matrices, the EJA of $A$ is $(\M_A)^G_{\rm sa}$, and distinct covariant CPTP maps are distinct processes. If the action on $A$ is nontrivial, then (LT) fails for $AA$.
\end{proposition}
\begin{proof}
Write $\M:=\M_A$ and $\theta_g:=\theta^A_g$. Composing a $*$-anti-automorphism with the transposition of each block gives a $*$-automorphism, and $*$-automorphisms permute blocks of equal size, so $\tr\circ\theta_g=\tr$. Since $\theta_g$ preserves or reverses products, $\tr(\theta_g(a)\theta_g(b))=\tr(ab)$, i.e., $\theta_g$ is orthogonal for the trace inner product on $\M_{\rm sa}$, and its adjoint is $\theta_{g^{-1}}$. Since $\theta_g(a\circ b)=\theta_g(a)\circ\theta_g(b)$, $\M^G_{\rm sa}$ is a Jordan subalgebra closed under functional calculus, so it is an EJA with positive cone $\M^G_{\rm sa}\cap\M_+$.

Framework: covariant CPTP maps are closed under composition and mixing. A covariant CPTP map from the trivial system is an invariant density matrix, and a CPTP map $\rho\mapsto\sum_x\tr(e_x\rho)\delta_x$ to a classical system is covariant if and only if every $e_x$ is invariant, since the adjoint of $\theta_g$ is $\theta_{g^{-1}}$. Hence the states and effects are as stated, and the only effect taking the value $1$ on all states is $\tr$, which gives causality. Rewritings of classical records are covariant, and $(\C^X\otimes\M)^G_{\rm sa}=\bigoplus_{x\in X}\M^G_{\rm sa}$ gives item~\ref{ax:classLT}.

Distinct processes: for an orthonormal basis $(b_i)_i$ of $\M_{\rm sa}$ for the trace inner product, let $\Gamma_A:=\sum_ib_i\otimes b_i\in\M\otimes\M$. This element does not depend on the basis, so the orthogonality of $\theta_g$ gives $(\theta_g\otimes\theta_g)\Gamma_A=\sum_i\theta_g(b_i)\otimes\theta_g(b_i)=\Gamma_A$, i.e., $\Gamma_A$ is invariant. Suppose that covariant CPTP maps $T,T':A\to A'$ give the same probabilities in every experiment. Then $T\boxtimes\id_A=T\otimes\id_A$ and $T'\otimes\id_A$ agree on the invariant self-adjoint elements of $\M\otimes\M$, since these are spanned by the states of $AA$ and the invariant self-adjoint elements of the output are separated by the effects. Applying them to $\Gamma_A$ gives $\sum_i(T-T')(b_i)\otimes b_i=0$, so $T=T'$ on every $b_i$ and hence on $\M$.

Retrodiction: an interior state $\rho$ is positive definite, since the projection onto its kernel is an invariant effect vanishing on $\rho$. For $\sigma=T\rho$, the elements $\rho^{1/2}$ and $\sigma^{-1/2}$ are invariant, and $T^\dagger$ is covariant since the adjoint of $\theta_g$ is $\theta_{g^{-1}}$. Since $\theta_g(a_1a_2a_3)$ equals $\theta_g(a_1)\theta_g(a_2)\theta_g(a_3)$ or $\theta_g(a_3)\theta_g(a_2)\theta_g(a_1)$, $R^{\rm P}_\rho(T)$ is covariant, so it is a process. Inverses of covariant maps are covariant, so reversible processes are reversible CPTP maps. Hence (R0), (R1), (R2), and (R4) follow from the corresponding identities between CPTP maps in quantum theory (Proposition~\ref{prop:QTretro}). For (R3), products of states are ordinary tensor products and $T\boxtimes\id_B=T\otimes\id_B$, so (R3) holds for $T\boxtimes\id_B$ by Proposition~\ref{prop:QTretro}. For $S:B\to B'$, the naturality of the swaps $\mathcal W$ gives $\id_A\boxtimes S=\mathcal W_{B',A}(S\boxtimes\id_A)\mathcal W_{A,B}$, and the swaps exchange products of states, so (R2) and (R4) give (R3) for $\id_A\boxtimes S$. Finally, $T\boxtimes S=(T\boxtimes\id_{B'})(\id_A\boxtimes S)$ and (R2) give (R3) in general.

(LT): if the action is nontrivial, the orthogonal complement of $\M^G_{\rm sa}$ in $\M_{\rm sa}$ is nonzero, and it is invariant under every $\theta_g$. For an orthonormal basis $(b'_j)_j$ of it, $\Gamma_A^\perp:=\sum_jb'_j\otimes b'_j\ne0$ is invariant as above. Since $\tr b'_j=\tr(1\,b'_j)=0$, the elements $(1\pm t\Gamma_A^\perp)/(\tr1)^2$ with $0<t\le\|\Gamma_A^\perp\|^{-1}$ are distinct invariant density matrices of $AA$. For invariant $e,f$, $\tr\bigl((e\otimes f)\Gamma_A^\perp\bigr)=\sum_j\tr(eb'_j)\tr(fb'_j)=0$, so all products of effects take the same values on the two states.
\end{proof}

\begin{definition}[InvQM]\label{def:InvQM}
The theory $\mathbf{InvQM}$ of Barnum, Graydon, and Wilce \cite{Barnum2020} is the quantum theory with symmetry $\mathbb Z_2=\{1,s\}$ whose systems are all the finite-dimensional von Neumann algebras with an action of $\mathbb Z_2$ in which $\theta_s$ is a $*$-anti-automorphism.
\end{definition}

A $*$-anti-automorphism equal to the identity forces the algebra to be commutative, so the classical systems are exactly the systems of $\mathbf{InvQM}$ with the trivial action. The systems in which $\theta_s$ maps each block onto itself form a full subcategory, which we call \emph{real and quaternionic quantum theory}, and the systems in which $\theta_s$ is the transposition of each block form \emph{real quantum theory} \cite{Hardy2012}.

\begin{proposition}\label{prop:InvQM}
$\mathbf{InvQM}$ and every full subcategory of it that contains all classical systems and is closed under composites are quantum theories with symmetry $\mathbb Z_2$. Hence they satisfy the framework and Postulate~\ref{ax:retro} with $R_\rho:=R^{\rm P}_\rho$. Each such theory violates (LT) if and only if it contains a system on which the action is nontrivial.
\end{proposition}
\begin{proof}
We first verify Definition~\ref{def:QTsym} for $\mathbf{InvQM}$. The tensor product of two involutive $*$-anti-automorphisms is again an involutive $*$-anti-automorphism. Tensor products of covariant CPTP maps are covariant, as are the usual swaps. The ordinary tensor product therefore gives the required parallel composition.

Every full subcategory as above inherits the parallel composition and swaps and contains all covariant CPTP maps between its systems. Thus Definition~\ref{def:QTsym} applies to each such subcategory. By Proposition~\ref{prop:QTsym}, a nontrivial action on $A$ implies that (LT) fails for $AA$. Conversely, if the action is trivial on every system, all systems are classical and (LT) holds.
\end{proof}

Proposition~\ref{prop:InvQM} applies to both full subcategories described above. Indeed, if $\theta_s$ and $\theta'_s$ each preserve every block, so does $\theta_s\otimes\theta'_s$. If both act by transposition on each block, so does their tensor product.

To see which EJAs occur in $\mathbf{InvQM}$, let $J:=\left(\begin{smallmatrix}0&1_n\\-1_n&0\end{smallmatrix}\right)$ and consider the systems
\[
  (M_n(\C),\,a\mapsto a^{\rm T}),\qquad(M_n(\C)\oplus M_n(\C),\,(a,b)\mapsto(b^{\rm T},a^{\rm T})),\qquad(M_{2n}(\C),\,a\mapsto Ja^{\rm T}J^{-1}),
\]
with the indicated actions of $\theta_s$. The invariant self-adjoint elements of the three systems are the real symmetric matrices, the pairs $(a,a^{\rm T})$ with $a\in\Herm_n(\C)$, and the matrices with $J\bar aJ^{-1}=a$, i.e., the quaternionic Hermitian matrices. Thus their EJAs are $\Herm_n(\R)$, $\Herm_n(\C)$, and $\Herm_n(\Hq)$, respectively. Taking direct sums realizes every finite direct sum of these algebras.

By Proposition~\ref{prop:InvQM}, Theorem~\ref{thm:factors} cannot be strengthened, and in particular neither real nor quaternionic systems can be ruled out without (LT).

The second example is fermionic quantum theory, i.e., fermionic modes with the parity superselection rule, which violates (LT) \cite{DAriano2014}. Let $\mathcal F_n:=(\C^2)^{\otimes n}$ be the Fock space of $n$ modes, with orthonormal basis $|x\rangle$ ($x\in\{0,1\}^n$) and parity $P_n|x\rangle:=(-1)^{|x|}|x\rangle$, where $|x|:=\sum_ix_i$.

\begin{definition}[Fermionic quantum theory]\label{def:fermion}
\emph{Fermionic quantum theory} is the quantum theory with symmetry $\mathbb Z_2=\{1,s\}$ defined as follows.
\begin{itemize}[nosep]
  \item Systems are the pairs $(X,n)$ of a finite set $X$ and an integer $n\ge0$. The system $(X,n)$ is $\M:=\C^X\otimes B(\mathcal F_n)$ with the parity $P:=1\otimes P_n$ and the action $\theta_s:=\Ad_P$.
  \item The composite of $(X,n)$ and $(Y,m)$ is $(X\times Y,n+m)$, with $\mathcal F_{n+m}=\mathcal F_n\otimes\mathcal F_m$ and hence $P_{AB}=P_A\otimes P_B$.
  \item The swap $\mathcal W_{A,B}:=\Ad_{W_{A,B}}$ exchanges the classical labels and acts on the modes by $W_{A,B}|x,y\rangle:=(-1)^{|x||y|}|y,x\rangle$. The parallel composition of $T:A\to A'$ and $S:B\to B'$ is
  \[
    T\boxtimes S:=(T\otimes\id_{B'})\,\mathcal W_{B',A}\,(S\otimes\id_A)\,\mathcal W_{A,B}.
  \]
\end{itemize}
\end{definition}

The classical system $X$ is $(X,0)$. The parity action on $(X,n)$ is nontrivial exactly when $n\ge1$. A covariant CPTP map $T$ has Kraus operators of definite parity $k\in\{0,1\}$, i.e., with $P'K=(-1)^kKP$. Indeed, replacing each Kraus operator $K$ by $(K\pm P'KP)/2$ gives the average of $T$ and $\Ad_{P'}T\Ad_P$, which is $T$. For a Kraus operator $L$ of $S$ of parity $\ell$, the signs of the two swaps on $|x,y\rangle$ multiply to $(-1)^{|x||y|+|x|(|y|+\ell)}=(-1)^{\ell|x|}$, so $T\boxtimes S$ has the Kraus operators $KP_A^\ell\otimes L$. This is the Jordan--Wigner representation of operators on the second set of modes.

\begin{proposition}\label{prop:fermion}
Fermionic quantum theory and every full subcategory of it that contains all classical systems and is closed under composites are quantum theories with symmetry $\mathbb Z_2$. Hence they satisfy the framework and Postulate~\ref{ax:retro} with $R_\rho:=R^{\rm P}_\rho$. Each such theory violates (LT) if and only if it contains a system on which the action is nontrivial.
\end{proposition}
\begin{proof}
We first verify Definition~\ref{def:QTsym} for fermionic quantum theory. The swaps preserve the total parity, so $T\boxtimes S$ is covariant. For Kraus operators $K,K'$ of $T,T'$ and $L,L'$ of $S,S'$ of parities $k,k',\ell,\ell'$, and a Kraus operator $H$ of parity $h$,
\begin{gather*}
  (K'P_{A'}^{\ell'}\otimes L')(KP_A^\ell\otimes L)=(-1)^{k\ell'}K'KP_A^{\ell+\ell'}\otimes L'L,\\
  W_{A',B'}(KP_A^\ell\otimes L)=(-1)^{k\ell}(LP_B^k\otimes K)W_{A,B},
\end{gather*}
and both bracketings of three factors give $KP_A^{\ell+h}\otimes LP_B^h\otimes H$. The signs drop out of $\Ad$, so composition is compatible with $\boxtimes$, $\boxtimes$ is associative, and the swaps are natural; $W_{B,A}W_{A,B}=1$ and the hexagon identities follow from the additivity of the exponent of the sign in each argument. Hence $\boxtimes$ forms a symmetric monoidal category. Since the identity has the even Kraus operator $1$, $T\boxtimes\id=T\otimes\id$. The Kraus form gives $T\boxtimes S=T\otimes S_0+(T\Ad_{P_A})\otimes S_1$, where $S_\ell$ is the sum of the terms of $S$ of parity $\ell$. If $T$ is a preparation, then $P_A=1$, and if $T$ is a measurement, then $T\Ad_{P_A}=T$ since its effects commute with $P_A$. In both cases $T\boxtimes S=T\otimes S$, so products of states and of effects are ordinary tensor products.

Every full subcategory as above inherits the parallel composition and swaps and contains all covariant CPTP maps between its systems. Thus Definition~\ref{def:QTsym} applies to each such subcategory. By Proposition~\ref{prop:QTsym}, a nontrivial action on $A$ implies that (LT) fails for $AA$. Conversely, if the action is trivial on every system, all systems are classical and (LT) holds.
\end{proof}

Each system of fermionic quantum theory, taken alone, is a system of quantum theory with a superselection rule, but its composites are not those of quantum theory.

\subsection{Uniqueness of the Petz map}\label{ssec:symunique}

Proposition~\ref{prop:EJApetz} assumes continuity and fixes only the action of the rule on states. In quantum theories with a symmetry neither restriction is needed. We follow Stage IV (Sec.~\ref{ssec:stage4}) and write out only what differs.

By Proposition~\ref{prop:QTsym}, $V_A=(\M_A)^G_{\rm sa}$ and $C_A=V_A\cap\M_{A,+}$, and we identify effects with elements of $V_A$ via the trace of $\M_A$. The cone $C_A$ is self-dual for this inner product: $\tr(ab)\ge0$ for $a,b\in C_A$, and if $a\in V_A$ has a negative eigenvalue, its spectral projection $\Pi$ for the negative eigenvalues is invariant and $\tr(a\Pi)<0$. With this identification, $J_\rho$ maps $C_A$ onto itself and $1$ to $\rho$ (Propositions~\ref{prop:J} and~\ref{prop:norestriction}(a)), and so does $Q_{\rho^{1/2}}a=\rho^{1/2}a\rho^{1/2}$. Hence $\Psi_\rho:=Q_{\rho^{1/2}}^{-1}J_\rho$ is an automorphism of $C_A$ fixing $1$, i.e., a Jordan automorphism of $V_A$ (Sec.~\ref{ssec:EJA}), and $\Psi_\rho Q_a\Psi_\rho^{-1}=Q_{\Psi_\rho(a)}$. Since $T^\dagger$ is covariant, $T^*$ is the restriction of $T^\dagger$, and Proposition~\ref{prop:RJ} gives
\begin{equation}
  R_\rho(T)=Q_{\rho^{1/2}}\Psi_\rho\,T^\dagger \Psi_\sigma^{-1}Q_{\sigma^{1/2}}^{-1}\quad\text{on }V_{A'},\qquad\sigma=T\rho,\label{eq:symRJ}
\end{equation}
for $T:A\to A'$, in place of Eq.~\eqref{eq:KRJ}.

The following lemma replaces Lemmas~\ref{lem:Jproduct}(a) and~\ref{lem:commutant}.

\begin{lemma}\label{lem:symLambda}
In a quantum theory with a symmetry, suppose that the retrodiction rule satisfies (R0) and (R2)--(R4).
\begin{enumerate}[label=(\alph*),nosep]
  \item $J_{\rho\otimes\sigma}(a\otimes b)=J_\rho(a)\otimes J_\sigma(b)$ for interior states $\rho,\sigma$ and $a\in V_A$, $b\in V_B$, and $J_q(a)=qa$ for classical systems.
  \item $J_\rho U=UJ_\rho$ for every covariant $*$-automorphism $U$ of $\M_A$ with $U\rho=\rho$.
  \item $J_\rho(a)=\rho a$ for every interior state $\rho$ and every $a\in V_A$ commuting with $\rho$.
\end{enumerate}
\end{lemma}
\begin{proof}
(a) Since products of effects and of states are ordinary tensor products, the proof of Lemma~\ref{lem:Jproduct}(a) gives $J_{\rho\otimes\sigma}(e\otimes f)=J_\rho(e)\otimes J_\sigma(f)$ for effects $e,f$ without (LT), and bilinearity gives the claim. The classical case follows from Lemma~\ref{lem:Jproduct}(b).

(b) $U$ is a reversible process, and $U^*=U^\dagger=U^{-1}$ on $V_A$ since $U$ is covariant and preserves the trace. By (R4) and Proposition~\ref{prop:RJ}, $U^{-1}=R_\rho(U)=J_\rho U^{-1}J_\rho^{-1}$.

(c) The spectral projections of $a$ are invariant and commute with $\rho$, so it suffices to show $J_\rho(e)=\rho e$ for an invariant projection $e$ commuting with $\rho$. Suppose first that $e$ is central in $\M_A$. Let $X:=\{0,1\}$ with the uniform distribution $\mu_X$, and let $U$ be the $*$-automorphism $(a_0,a_1)\mapsto(ea_0+(1-e)a_1,(1-e)a_0+ea_1)$ of $\M_A\otimes\C^X=\M_A\oplus\M_A$. It is covariant since $e$ is invariant and central, and it fixes $\rho\otimes\mu_X$. Since $U(1\otimes\delta_0)=(e,1-e)$ and $J_\rho(1)=\rho$, (a) and (b) give $\tfrac12(J_\rho(e),J_\rho(1-e))=\tfrac12U(\rho,0)=\tfrac12(\rho e,\rho(1-e))$.

Suppose next that $e$ is not central. Let $B:=AA$, $\tau:=1_B/\tr1_B$, and $W:=(1-2e)\otimes1_A$, an invariant self-adjoint unitary of $\M_B$. With $\Gamma_A$ of Proposition~\ref{prop:QTsym}, let $a:=(\Gamma_A-W\Gamma_AW)/2$. Since $\theta_g(WxW)=W\theta_g(x)W$ for every $g\in G$, $a\in V_B$, and $WaW=-a$. Moreover, $a\ne0$: otherwise $W$ commutes with $\Gamma_A$, i.e., $\sum_i[e,b_i]\otimes b_i=0$, so $e$ commutes with every $b_i$ and is central. By (b) for $\Ad_W$, $a':=J_\tau(a)$ satisfies $a'\ne0$ and $Wa'W=-a'$. Now $W':=e\otimes1_B+(1-e)\otimes W$ is an invariant self-adjoint unitary of $\M_A\otimes\M_B$, and $\Ad_{W'}$ fixes $\rho\otimes\tau$ since $e$ commutes with $\rho$. For $x$ commuting with $e$ and $c=a,a'$, $W'(x\otimes c)W'=xe\otimes c+x(1-e)\otimes WcW=x(2e-1)\otimes c$. Hence (a) and (b) give
\[
  J_\rho(2e-1)\otimes a'=J_{\rho\otimes\tau}\bigl(W'(1\otimes a)W'\bigr)=W'(\rho\otimes a')W'=\rho(2e-1)\otimes a',
\]
so $J_\rho(e)=\rho e$.
\end{proof}

Elements of $V_A$ are self-adjoint, so in place of elements of a given ratio we use compressions. For orthogonal invariant projections $\Pi,\Pi'$ of $\M_A$ let
\[
  Q_{\Pi,\Pi'}:=Q_{\Pi+\Pi'}-Q_\Pi-Q_{\Pi'},\qquad Q_{\Pi,\Pi'}a=\Pi a\Pi'+\Pi'a\Pi,
\]
and $V_{\Pi,\Pi'}:=Q_{\Pi,\Pi'}V_A$. Since $\theta_g$ preserves or reverses products, $Q_{\Pi,\Pi'}$ maps $V_A$ into itself, and it is a projection. If $\rho\Pi=\lambda\Pi$ and $\rho\Pi'=\lambda'\Pi'$ for an interior state $\rho$, then Lemma~\ref{lem:symLambda}(c) gives $\Psi_\rho(\Pi)=\Pi$ and $\Psi_\rho(\Pi')=\Pi'$, so $\Psi_\rho$ commutes with $Q_\Pi$, $Q_{\Pi'}$, and $Q_{\Pi,\Pi'}$; and for $a\in V_{\Pi,\Pi'}$, $\Pi a\Pi'$ is zero or has ratio $\lambda/\lambda'$ for $\rho$.

\begin{proposition}\label{prop:symrotated}
Consider a quantum theory with a symmetry, and suppose that its retrodiction rule satisfies (R0) and (R2)--(R4). Write the spectral decomposition of an interior state as $\rho=\sum_\lambda\lambda\Pi_\lambda$. Then there is a group homomorphism $\gamma:(0,\infty)\to U(1)$ such that, with $U_\rho:=\sum_\lambda\gamma(\lambda)\Pi_\lambda$,
\[
  J_\rho(a)=\rho^{1/2}U_\rho aU_\rho^\dagger\rho^{1/2},\qquad R_\rho(T)=\Ad_{U_\rho}\circ R^{\rm P}_\rho(T)\circ\Ad_{U_\sigma}^{-1}
\]
for every system $A$, interior state $\rho$, and $a\in V_A$, and for every $(\rho,T)\in\Dom$, where $\sigma=T\rho$.
\end{proposition}
\begin{proof}
We first show that $\Psi_\rho(a)=U_\rho aU_\rho^\dagger$ on $V_A$. If all $V_{\Pi,\Pi'}$ vanish, every $a\in V_A$ commutes with $\rho$, so Lemma~\ref{lem:symLambda}(c) gives this identity with $\gamma\equiv1$. Otherwise, we adapt the proof of Proposition~\ref{prop:rotated} to the compressions $\Pi a\Pi'$.

Take interior states $\rho$ and $\sigma$ of $A$ and $B$, respectively. Choose pairs of orthogonal invariant projections $\Pi_1,\Pi_2$ and $\Pi_3,\Pi_4$ such that $\rho\Pi_i=\lambda_i\Pi_i$ for $i=1,2$ and $\sigma\Pi_i=\lambda_i\Pi_i$ for $i=3,4$. Suppose $\lambda_1/\lambda_2=\lambda_3/\lambda_4=r$. For nonzero $a\in V_{\Pi_1,\Pi_2}$ and $b\in V_{\Pi_3,\Pi_4}$, the analogue of Eq.~\eqref{eq:Kratio} is
\begin{equation}
  \Pi_1\Psi_\rho(a)\Pi_2\otimes(\Pi_3\Psi_\sigma(b)\Pi_4)^\dagger=\Pi_1a\Pi_2\otimes(\Pi_3b\Pi_4)^\dagger.\label{eq:symratio}
\end{equation}
Indeed, $\tilde\Pi:=\Pi_1\otimes\Pi_4$ and $\tilde\Pi':=\Pi_2\otimes\Pi_3$ correspond to the same eigenvalue of $\omega:=\rho\otimes\sigma$, so $Q_{\tilde\Pi,\tilde\Pi'}(a\otimes b)$ commutes with $\omega$ and is fixed by $\Psi_\omega$ (Lemma~\ref{lem:symLambda}(c)). Since $\Psi_\omega$ commutes with $Q_{\tilde\Pi,\tilde\Pi'}$ and $\Psi_\omega(a\otimes b)=\Psi_\rho(a)\otimes \Psi_\sigma(b)$ (Lemma~\ref{lem:symLambda}(a)), we get $Q_{\tilde\Pi,\tilde\Pi'}\bigl(\Psi_\rho(a)\otimes \Psi_\sigma(b)-a\otimes b\bigr)=0$, and compressing by $\tilde\Pi$ and $\tilde\Pi'$ gives Eq.~\eqref{eq:symratio}. As in the proof of Proposition~\ref{prop:rotated}, there is a common phase $\gamma(r)$ such that
\begin{equation}
  \Pi \Psi_\rho(a)\Pi'=\gamma(r)\,\Pi a\Pi'\label{eq:symg}
\end{equation}
whenever $\Pi a\Pi'$ has ratio $r$ for $\rho$. Every $r>0$ occurs as a ratio: if $V_{\Pi,\Pi'}\ne0$, the interior state $(1+(r-1)\Pi)/\tr(1+(r-1)\Pi)$ has eigenvalues of ratio $r$ on $\Pi$ and $\Pi'$. If $\Pi_1a\Pi_2$ and $\Pi_3b\Pi_4$ have ratios $r_1$ and $r_2$, then $\hat\Pi:=\Pi_1\otimes\Pi_3$ and $\hat\Pi':=\Pi_2\otimes\Pi_4$ give the ratio $r_1r_2$ for $\rho\otimes\sigma$. Since $\Psi_{\rho\otimes\sigma}$ commutes with $Q_{\hat\Pi,\hat\Pi'}$, Eq.~\eqref{eq:symg} and Lemma~\ref{lem:symLambda}(a) give
\[
  \begin{aligned}
  \gamma(r_1r_2)\,\Pi_1a\Pi_2\otimes\Pi_3b\Pi_4&=\hat\Pi \Psi_{\rho\otimes\sigma}\bigl(Q_{\hat\Pi,\hat\Pi'}(a\otimes b)\bigr)\hat\Pi'\\
  &=\Pi_1\Psi_\rho(a)\Pi_2\otimes\Pi_3\Psi_\sigma(b)\Pi_4=\gamma(r_1)\gamma(r_2)\,\Pi_1a\Pi_2\otimes\Pi_3b\Pi_4,
  \end{aligned}
\]
so $\gamma(r_1r_2)=\gamma(r_1)\gamma(r_2)$.

Finally, let $a\in V_A$. Then $\Pi_\lambda \Psi_\rho(a)\Pi_\lambda=\Psi_\rho(\Pi_\lambda a\Pi_\lambda)=\Pi_\lambda a\Pi_\lambda$ by Lemma~\ref{lem:symLambda}(c), and for $\lambda\ne\lambda'$, Eq.~\eqref{eq:symg} for $Q_{\Pi_\lambda,\Pi_{\lambda'}}a$ gives $\Pi_\lambda \Psi_\rho(a)\Pi_{\lambda'}=\gamma(\lambda/\lambda')\Pi_\lambda a\Pi_{\lambda'}$. As in the proof of Proposition~\ref{prop:rotated}, $\Psi_\rho(a)=U_\rho aU_\rho^\dagger$, and Eq.~\eqref{eq:symRJ} shows that $R_\rho(T)$ agrees on $V_{A'}$ with the linear map $\tilde R_\rho(T):=\Ad_{U_\rho}\circ R^{\rm P}_\rho(T)\circ\Ad_{U_\sigma}^{-1}$ of $\M_{A'}$ into $\M_A$.

Without (LT), the agreement on $V_{A'}$ remains to be extended to $\M_{A'}$. Let $\tau:=1_{A'}/\tr1_{A'}$. Since $\gamma$ is a homomorphism, $U_{\rho\otimes\tau}=U_\rho\otimes U_\tau$ and $U_{\sigma\otimes\tau}=U_\sigma\otimes U_\tau$, and $U_\tau$ is a scalar, so $\tilde R_{\rho\otimes\tau}(T\otimes\id_{A'})=\tilde R_\rho(T)\otimes\id_{A'}$. Applying the above to $T\boxtimes\id_{A'}=T\otimes\id_{A'}$ and the prior $\rho\otimes\tau$, and using $R_{\rho\otimes\tau}(T\boxtimes\id_{A'})=R_\rho(T)\boxtimes\id_{A'}$ by (R3) and (R4), we find that $R_\rho(T)\otimes\id_{A'}$ and $\tilde R_\rho(T)\otimes\id_{A'}$ agree on $V_{A'A'}$. Applying them to $\Gamma_{A'}$ of Proposition~\ref{prop:QTsym} gives $R_\rho(T)=\tilde R_\rho(T)$ on $\M_{A'}$, as in the proof of that proposition.
\end{proof}

\begin{corollary}\label{cor:symrotated}
In the setting of Proposition~\ref{prop:symrotated}, if $\rho\mapsto R_\rho(M)$ is continuous on interior states for each binary measurement $M$, then there is a real number $t$ such that, for all $(\rho,T)\in\Dom$,
\[
  R_\rho(T)(a)=\rho^{1/2+it}\,T^\dagger\!\left(\sigma^{-1/2-it}a\,\sigma^{-1/2+it}\right)\rho^{1/2-it}.
\]
\end{corollary}
\begin{proof}
If all $V_{\Pi,\Pi'}$ vanish, we may take $\gamma\equiv1$, and the claim holds with $t=0$. Otherwise the proof of Corollary~\ref{cor:rotated} applies, with the interior states $(1+(r-1)\Pi)/\tr(1+(r-1)\Pi)$ and Eq.~\eqref{eq:symg} in place of diagonal interior states.
\end{proof}

\begin{corollary}\label{cor:symunique}
In a quantum theory with a symmetry, every retrodiction rule satisfying (R0)--(R4) is the Petz map, i.e., $R_\rho(T)=R^{\rm P}_\rho(T)$ for $(\rho,T)\in\Dom$. If some $\theta_g$ is a $*$-anti-automorphism, the same holds under (R0) and (R2)--(R4) alone.
\end{corollary}
\begin{proof}
If all $V_{\Pi,\Pi'}$ vanish, Proposition~\ref{prop:symrotated} gives the claim with $\gamma\equiv1$. Otherwise, for any $r>0$ choose a nonzero $\Pi a\Pi'$ of ratio $r$ as in Eq.~\eqref{eq:symg}.

Under (R1), Lemma~\ref{lem:symmetric} gives $J_\rho^*=J_\rho$. By Proposition~\ref{prop:symrotated}, $\Psi_\rho=\Ad_{U_\rho}|_{V_A}$ is orthogonal for the trace inner product and commutes with $Q_{\rho^{1/2}}$. Thus $Q_{\rho^{1/2}}\Psi_\rho=J_\rho=J_\rho^*=Q_{\rho^{1/2}}\Psi_\rho^{-1}$, so $\Psi_\rho^2=\id$. Applying Eq.~\eqref{eq:symg} twice on $V_{\Pi,\Pi'}$ gives $\gamma(r)^2=1$.

If some $\theta_g$ is a $*$-anti-automorphism, applying it to Eq.~\eqref{eq:symg} gives $\Pi'\Psi_\rho(a)\Pi=\gamma(r)\Pi'a\Pi$, whereas taking adjoints gives the same identity with $\overline{\gamma(r)}$. Thus $\gamma(r)$ is real and $\gamma(r)^2=1$ without (R1).

In both cases $\gamma(r)=\gamma(\sqrt r)^2=1$, so Proposition~\ref{prop:symrotated} gives the Petz map.
\end{proof}

For the trivial group we recover the results of Sec.~\ref{ssec:stage4}. More generally, if every $\theta_g$ is a $*$-automorphism, each group homomorphism $\gamma$ in Proposition~\ref{prop:symrotated} defines a rule satisfying (R0) and (R2)--(R4). Indeed, $U_\rho$ is invariant, so $\Ad_{U_\rho}$ is a reversible process and the argument following Theorem~\ref{thm:petz} applies. For (R3), $U_{\rho\otimes\tau}=U_\rho\otimes U_\tau$ gives the result for $T\boxtimes\id$, and the swap argument in Proposition~\ref{prop:QTsym} gives the general case. Thus (R1) cannot be dropped in general.

A $*$-anti-automorphism reverses the rotation according to $\theta_g\circ\Ad_{U_\rho}=\Ad_{U_\rho^\dagger}\circ\theta_g$. Such a symmetry and (R1) therefore exclude the same phases. In particular, (R1) is unnecessary in $\mathbf{InvQM}$ and its full subcategories containing all classical systems and closed under tensor products. This covers both real quantum theory and the theory of real and quaternionic systems.

\end{document}